\pdfoutput=1 % to make arXiv happy

\RequirePackage{fixltx2e}
\documentclass[11pt]{article}
\usepackage[utf8]{inputenc}
\usepackage[T1]{fontenc}
\usepackage{amsmath, amsfonts, amsthm, amssymb, amscd, aliascnt}
\usepackage{a4wide}
\usepackage[normalem]{ulem}     

\usepackage[mathcal]{euscript} % changes \mathcal
\usepackage{mathrsfs} % provides \mathscr
\usepackage{accents, verbatim}
\DeclareMathAlphabet\mathbfcal{OMS}{cmsy}{b}{n}  
\input{epsf}
\usepackage{pdfpages, enumerate, graphicx, xcolor, array, booktabs, microtype}
\usepackage{fancyhdr}
\usepackage[nottoc]{tocbibind} 

\usepackage[pdfusetitle]{hyperref}
\hypersetup{linktoc = all}
\hypersetup{hidelinks}
\hypersetup{bookmarksnumbered}

\numberwithin{equation}{section}
\numberwithin{table}{section}
\numberwithin{figure}{section}

\AtBeginDocument{\DeclareSymbolFont{largesymbols}{OMX}{cmex}{m}{n}} % fixes lmodern widehat in subscript cf https://tex.stackexchange.com/a/219357

\usepackage{needspace,multirow,accents,comment,xparse}

\usepackage{amsmath}
\def\over{\csname @@over\endcsname} % suppresses amsmath's warning about \over
\makeatletter
\let\oldaligned\aligned
\def\@alignedenvir{aligned}
\def\aligned{\ifx\@currenvir\@alignedenvir\expandafter\@firstoftwo\fi\oldaligned\relax}
\makeatother

\usepackage{tikz}
\usetikzlibrary{shadings}

\newcommand{\refwithname}[2]{\hyperref[#2]{#1~\ref*{#2}}}

\newcommand{\defref}{\refwithname{Definition}}

\theoremstyle{plain}
\newtheorem{theorem}{Theorem}[section]
\newcommand{\mynewtheorem}[2]{
  \newaliascnt{#1}{theorem}
  \newtheorem{#1}[#1]{#2}
  \aliascntresetthe{#1}
  \expandafter\providecommand\csname #1autorefname\endcsname{#2}
}
\mynewtheorem{definition}{Definition}
\mynewtheorem{proposition}{Proposition}
\mynewtheorem{maintheorem}{Main Theorem}
\mynewtheorem{theoremdefinition}{Theorem and Definition}

\mynewtheorem{propositiondefinition}{Proposition and Definition}

\mynewtheorem{lemma}{Lemma}
\mynewtheorem{corollary}{Corollary}
\mynewtheorem{remark}{Remark}
\mynewtheorem{claim}{Claim}
\mynewtheorem{conjecture}{Conjecture}
\mynewtheorem{definitionproposition}{Definition and Proposition}

\newcommand{\Dcalhat}{\widehat{\Dcal}}
\newcommand \canve {\ve^\textnormal{can}}
\providecommand{\coloneqq}{\mathrel{\mathop:}\mathrel{\mkern-1.2mu}=}

\newcommand{\abs}[2][]{\mathopen{#1\lvert}#2\mathclose{#1\rvert}}
\newcommand \vol {{\mathbf{vol}}}
\newcommand \la 	\langle
\newcommand \ra 	\rangle

\newcommand \Vcal 	{\mathcal V}
  
\newcommand \Dcal 	{\mathcal D}

\newcommand \ebf 	{\mathbf e}
\newcommand \bei 	{\begin{itemize}}
\newcommand \eei 	{\end{itemize}}
\newcommand \del	 \partial
\newcommand \auth [1]	{\textnormal{\textsc{#1}}}

\newcommand \Lcal 	{\mathcal L}
\newcommand \Mcal 	{\mathcal M}

\newcommand \RR 	{\mathbb R}
\newcommand \CC 	{\mathbb C}

\newcommand \eps 	\epsilon  
\newcommand \be 	{\begin{equation}\mathopen{}} % avoids an issue with hyperref+amsmath
\newcommand \ee 	{\end{equation}} 
\newcommand \bel [1]	{\be \label{#1}\mathopen{}} % see above
\newcommand \tmax  {t_{\textnormal{max}}}
\newcommand \taumax  {\tau_{\textnormal{max}}}

\newcommand \Wcal    {\mathcal W} 
\newcommand \kappah {\widehat \kappa}
\newcommand \Ocal {\mathcal O}

\newcommand \Nbf 	{\mathbf N}

\newcommand \ubf     {\mathbf u}
\newcommand \unotbf     {u}
\newcommand \vbf     {\mathbf v}
\newcommand \vnotbf     {v}
\newcommand \wbf     {\mathbf w}

\newcommand \Ucal 	{\mathcal U}
\newcommand \Jcal   {\mathcal J}

\newcommand \Span 	{\mathop{\textnormal{Span}}}
\newcommand{\Lie}{\mathcal L}	
\newcommand{\id} {\textnormal{id}}
\newcommand \diag {{\bf diag}}
\newcommand  \detbf {{\bf det}}
\newcommand \bse {\begin{subequations}}
\newcommand \ese {\end{subequations}}

\DeclareMathOperator \Tr {\bf Tr} 
\newcommand \vatot {{\va_{\textnormal{tot}}}} % braces around so e^\vatot works
\newcommand \vbtot {\vb_{\textnormal{tot}}} % no braces so \vbtot^2 works
\newcommand \vL      {L}
\newcommand \vK {K}

\newcommand \STabLe {\texorpdfstring{\ensuremath{\vS\vT\va\vb\vL\ve}}{STabLe}}

\newcommand \vS    {S}
\newcommand \vT      {T}
\newcommand \va   {a}
\newcommand \vb  {b}
\newcommand \ve    {\mathbf e}
\newcommand \ehat {\widehat{\ve} \hskip.03cm}

\makeatletter
\providecommand\clap[1]{\hbox to 0pt{\hss#1\hss}}
\providecommand\mathclap[1]{\mathpalette\mathclap@aux{#1}}
\newcommand\mathclap@aux[2]{\clap{$#1#2$}}
\providecommand\mathllap[1]{\mathpalette\mathllap@aux{#1}}
\newcommand\mathllap@aux[2]{\llap{$#1#2$}}
\providecommand\mathrlap[1]{\mathpalette\mathrlap@aux{#1}}
\newcommand\mathrlap@aux[2]{\rlap{$#1#2$}}
\makeatother

\newcommand \dom {{\bf dom}}
\newlength{\dotstrianglelength}
\newcommand{\dotstriangle}[2][]{\mbox{%
    \llap{${\cdots}$#1}%
    \llap{\smash{\lower11pt\hbox{$\ddots$#1}}}%
    \setbox0\hbox{$#2$}%
    \setlength\dotstrianglelength{\wd0}%
    \copy0\relax
    \hspace*{-.5\dotstrianglelength}%
    \hbox to 0pt{\hss\smash{\lower11pt\hbox{$\vdots$}}\hss}%
    \hspace*{.5\dotstrianglelength}%
  }}
\newcommand \Vol {\operatorname{\bf Vol}}
\renewcommand \ker {\operatorname{\bf ker}}
\renewcommand \dim {\operatorname{dim}}
\newcommand \im {\operatorname{\bf im}}
\newcommand \Xnew {X_{\textnormal{\textbf{new}}}}
\newcommand \Ynew {Y_{\textnormal{\textbf{new}}}}
\newcommand \smallsum {\mathop{\textstyle\sum}\nolimits}

\begin{document}

\title{%
\bf Regular singularities in Lorentzian geometry\\
\bf enjoy a hierarchy generically}

\author{Bruno Le Floch\texorpdfstring{$^{1}$}{} and Philippe G. LeFloch\texorpdfstring{$^2$}{}}

\date{December 2026}

\maketitle

%-------------------------------------------------------------------------------------------------------------------------------------------

\footnotetext[1]{Laboratoire de Physique Théorique et Hautes Énergies \& 
Centre National de la Recherche Scientifique, 
Sorbonne Universit\'e, 
4 Place Jussieu, 75252 Paris, France. Email: {\tt bruno@le-floch.fr}.}
\footnotetext[2]{Laboratoire Jacques-Louis Lions \& Centre National de la Recherche Scientifique, 
Sorbonne Universit\'e, 
4 Place Jussieu, 75252 Paris, France. Email: {\tt contact@philippelefloch.org}.
}

%-------------------------------------------------------------------------------------------------------------------------------------------

\begin{abstract}
We tackle the problem of classifying gravitational singularities in general relativity, and consider a general flow of Riemannian metrics (for instance, an Einstein flow) describing the foliation of a Lorentzian manifold in the vicinity of a so-called \textsl{crushing singularity hypersurface}. Our main contribution is to identify a class of (suitably defined) \textsl{generic} and \textsl{stable} singularity hypersurfaces. We propose the notion of a \textsl{crush tensor}, defined by rescaling (with respect to their volume form) the extrinsic curvature of the slices and then taking a limit toward the singularity. The class of \textsl{regular singularities} is defined by requiring that the crush tensor is algebraically regular at each point. They are called \textsl{blending singularities} if, moreover, the crush tensor enjoys a \textsl{non-integrability} condition; for instance, in dimension three our condition is equivalent to the existence of a contact structure. In the proposed framework, our contribution is twofold. First, we establish an \textsl{asymptotic hierarchy theorem}, which reveals an ``ordering'' near the singularity hypersurfaces in suitably constructed \textsl{generic frames.} Second, we introduce the \textsl{notion of \STabLe\ variables} consisting of the shear $S$, torsion $T$, metric exponent $a$, metric velocity $b$, lapse $L$, frame components $\ebf$ associated with the flow under consideration.  This formulation is primarily motivated by Belinski, Khalatnikov, and Lifshitz's conjecture for the Einstein field equations.  Our equivalence theorem establishes a correspondence between the asymptotic hierarchy expressed in the standard (metric, extrinsic curvature) tensorial variables and in the \STabLe\ variables.
\end{abstract}

{
\small
 
\setcounter{secnumdepth}{2} 
\setcounter{tocdepth}{2}
\tableofcontents

}

%================================================================================

\section{Introduction}
\label{sec:regsing}

\subsection{Main purpose and motivations}
\label{sec-notion-regular}

\subsubsection{Outlook on this paper.}

We are interested in the local geometry of Lorentzian manifolds and, assuming that a crushing singularity is forming in timelike directions, we investigate the nature of this singularity. Specifically, we study the vicinity of a crushing singularity hypersurface, understood as the ``limit'' of a smooth foliation by spacelike hypersurfaces. In typical applications, an oscillatory and chaotic behavior may arise as the singularity is approached. Our purpose is to develop a robust geometric framework capable of capturing the relevant ``limiting'' structure on the singularity.

We introduce and analyze the notion of a \textsl{regular singularity}. In short, our main results assert that the vicinity of a regular crushing singularity exhibits an \textsl{asymptotic hierarchy}, which distinguishes among spatial directions. This structure is encoded via an orthonormal frame constructed from any \textsl{suitably generic} frame. Importantly, we uncover an equivalent characterization of regular singularities in terms of \STabLe\ variables ---a notion introduced by the authors to study cosmological singularities~\cite{LeFlochLeFloch-billiard-BKL,LeFlochLeFloch-fraction-BKL,LeFlochLeFloch-overview-BKL,LeFlochLeFloch-stable-BKL}. Our theory provides a quantitative translation between the tensorial and frame-based perspectives on regular singularities. 

In addition, we introduce and study the subclass of \textsl{blending singularities}, defined as singularities whose crush tensor is regular and satisfies a \textsl{non-integrability} condition; for instance, in dimension three, our condition is equivalent to the condition for a contact structure. Notably, nilpotent blending singularities (a class associated with Einstein's vacuum equations in spatial dimensions $n \leq 9$) are proven to admit a \textsl{canonical frame}.

In short, our main contributions concern the asymptotic hierarchy properties of a suitably generic and stable class of singular Lorentzian manifolds, analyzed from two complementary perspectives: tensorial and frame-based. The proofs rely on representation and genericity properties of regular matrices, together with an asymptotic hierarchy property satisfied by matrix flows.

%-----------------------------

\subsubsection{Singularities in geometric flows.} 

In developing the proposed framework, we are motivated by its potential application to the study of a conjecture proposed in the 70's by Belinski, Khalatnikov, and Lifshitz's conjecture. Indeed, our results are relevant to understanding the nature of singularities in solutions to the Einstein equations of general relativity. In view of the geodesic incompleteness theorems established by Penrose and Hawking \cite{HawkingEllis,HawkingPenrose} and while incompleteness may have different origins, one might loosely expect some kind of ``singularities'' to form in solutions to the Einstein equations, at least under certain genericity conditions~\cite{Penrose-1965,Penrose-1969}. In this context, Belinski, Khalatnikov, and Lifshitz (BKL) made a conjecture~\cite{Belinsky-Khalatnikov:1973,BKL:1970} on the expected oscillatory and chaotic nature of gravitational singularities. 

Our study provides a rigorous description of the asymptotic structure of singularities which is compatible with the BKL conjecture. The present paper focuses on the Lorentzian geometry and we do not impose the Einstein equations nor seek specific conditions leading to singularities. On the other hand, companion papers provide a proof of the BKL conjecture~\cite{LeFlochLeFloch-fraction-BKL} (overviewed in~\cite{LeFlochLeFloch-overview-BKL}) based on global estimates on particles in Lorentzian polygonal billiards~\cite{LeFlochLeFloch-billiard-BKL} and an application of our framework to the Einstein equations~\cite{LeFlochLeFloch-stable-BKL}.

In contrast with the challenges posed by the Einstein flow which is of hyperbolic and elliptic type (for instance, overviewed in~Lott~\cite{Lott:2018,Lott:2020-b} along with references cited therein), the nature and partial classification of geometric singularities in parabolic flows such as the mean curvature flow or the Ricci flow are much better understood thanks to various monotonicity properties; cf.~for instance Brendle and Huisken~\cite{BrendleHuisken:2018} and Colding and Minicozzi~\cite{ColdingMinicozzi}. 

%---------------------------------------------------------------------------------------------------------------------------------------- 

\subsection{Two descriptions of regular singularities}

\subsubsection{Structure in the vicinity of singularities.}
 
The metric is expected to be singular in the vicinity of the singularity hypersurface and is not defined on the singularity. One essential task is to identify the ``structure'' that remains finite on the singularity. Our study begins with the notion of a \textsl{tensorial flow} 
\be
 t \in [t_0, \tmax) \mapsto (\Mcal, g_t, K_t, L_t),
\ee
representing the foliated Lorentzian geometry. Here, $g_t$ is the induced metric on the leaves (pulled-back to a reference manifold denoted by $\Mcal$), $L_t$ is the so-called lapse function, and $K_t$ is the extrinsic curvature\footnote{A shift vector field could also be introduced for the identification between the hypersurfaces and the reference manifold, but this would obscure the main results in this paper and, in addition, would require differentiability conditions in space.} of the slices, namely $\vK_t=-(\del_t g_t)/(2\vL_t)$. Our notion of a \textsl{regular singularity} is expressed first in this tensorial presentation (cf.~\autoref{def:reg-sing}, below). Observe that the time evolution is \textsl{not} specified since we consider a general geometric flow and we do not explicitly impose Einstein's field equations or assume a choice of matter model. In this context, we find it convenient to introduce the notion of a \textsl{regular crush manifold} $(\Mcal, \kappa)$, in which $\kappa$ is a geometric object defined on the singularity hypersurface~$\Mcal$ (cf.~\autoref{def-crush-def}, below). While our first definitions in terms of a tensorial flow are frame-independent hence natural from a geometric standpoint, the description is not convenient for the purpose of geometric analysis and for understanding the (oscillatory and chaotic) nature of gravitational singularities. 

Hence, we also advocate the use of a second definition of regular singularities in terms of a \textit{frame-dependent} notion of \textsl{\STabLe\ variables} and \textsl{\STabLe\ flow}, that is, 
\bel{equa-133}
t \in [t_0, \tmax)\mapsto (\vS, \vT, \va, \vb, \vL, \ve)(t, \cdot) = (\vS_i{}^j, \vT^k{}_{ij}, \va^i, \vb^i, \vL, \ve_i)(t, \cdot), 
\ee
which we will describe in Section~\ref{section-2-2}, below. By definition, the so-called shear and torsion variables $\vS_i{}^j$ and $\vT^k{}_{ij}$ have a finite limit on the singularity while the metric exponents and velocities $\va^i$ and $\vb^i$ are oscillatory and typically exhibit a chaotic behavior; on the other hand, the lapse function $\vL$ and the reference frame $\ve_i$ ($i=1, \ldots, n$) also have a well-defined behavior on the singularity. 

The \STabLe\ variables provide a convenient approach to exhibit the asymptotic behavior. That is, the \STabLe\ version of the flow provides an alternative to the existing formulations of the Einstein equations (such as those in~\cite{Choquet-book,Rendall-book,WainwrightEllis,Wald}). For further results, we refer the reader to presentations of the Einstein equations derived in~\cite{LeFlochLeFloch-stable-BKL}. 

%-------------------------------------------- 

\subsubsection{Crush tensor.}  

The notion of `regular singularity' will be formalized in Definitions~\ref{def:reg-sing} and~\ref{definition-regular-sing-flow}, below, and is briefly presented here. First, let us introduce the crush tensor of the flow, as we call it. Full definitions are provided in \autoref{sec:regsing-2}, below. 

Let us consider the $(1,1)$-tensor density~$\vK^\sharp \vol_g$, which describes the extrinsic curvature of the leaves, and is referred to here as the \textsl{rescaled Weingarten density}. In our \STabLe\ variables, the expression of its components in a suitable frame~$\ve=(\ve_j)$ (defined later in this paper) reads 
\bel{evatotvKij-bis}
\vK^\sharp\,\vol_g = \sum_{1\leq i,j\leq n} \bigl( e^{-\vatot} \vK_i^j \ve_j\otimes\ve^{*i}\bigr)\,\vol_{\ve},
\qquad \quad 
e^{-\vatot} \vK_i^j =\begin{cases}
\  \frac{1}{2} \vS_i{}^j, & i<j,\\[.6ex]
\  \vb^i, & i=j,\\[.2ex]
\  \frac{1}{2} e^{2\va^j-2\va^i} \vS_j{}^i, & i>j, 
\end{cases}
\ee
where $\vol_{\ve} = \ve^{*1}\wedge\dots\wedge\ve^{*n}$ denotes the volume form associated with the coframe~$\ve^*$, dual to~$\ve$, and we defined $\vatot \coloneqq \smallsum_i \va^i$. In our definition, we require that the frame~$\ve$ converges to a limit frame defined \textsl{on the singularity}, the velocities~$\vb^i$ have limits that are ordered, and all of the exponential factors $e^{2\va^j-2\va^k}$ ($j<k$) tend to zero as $t\to\tmax$. Under these conditions, the rescaled Weingarten density \eqref{evatotvKij-bis} admits a finite limit, which we denote by
\be
\kappa \coloneqq \lim_{t\to\tmax} \vK^\sharp_t \, \vol_{g_t},
\ee
and is referred to as the singularity tensor or \textsl{crush tensor}. (It is actually a tensor density.) As $\vK^\sharp_t$ is symmetric with respect to the positive-definite quadratic form~$g_t$, it has real eigenvalues at each time; hence the  density~$\kappa$ also has real eigenvalues.

%-------------------------------------------- 

\subsubsection{Regular matrices as a genericity condition.}

\begin{figure}
\centering
\begin{tikzpicture}
    % Combining tex.stackexchange.com/a/171172 and tex.stackexchange.com/a/544118
    \def\1{1.3} % semi-major axis
    \def\2{.2} % semi-minor axis
    \def\TH{10} % angle
    \pgfmathsetmacro{\XT}{\1*cos(\TH)} % x pos of tangent points
    \pgfmathsetmacro{\YT}{\2*cos(\TH)*cot(\TH)} % y pos of tangent points
    \pgfmathsetmacro{\YC}{\2/sin(\TH)} % y pos of centers
    \draw[semithick,dashed](0,0) --(0,\YC-\2);
    \filldraw[left color=gray!50!black, right color=gray!50!black, middle color=gray!50, shading=axis, fill opacity=0.5]
    (0,0) -- (\XT,\YT) arc (-\TH:\TH+180:\1 and \2) -- cycle;
    \filldraw[top color=gray!80, bottom color=gray!50, shading=axis, fill opacity=.7] (0,\YC) circle (\1 and \2);
    \draw (\XT,\YT) arc (-\TH:\TH-180:\1 and \2);
    \filldraw[left color=gray!50!black, right color=gray!50!black, middle color=gray!50, shading=axis, fill opacity=0.5]
    (0,0) -- (\XT,-\YT) arc (\TH:-\TH-180:\1 and \2) -- cycle;
    \draw[dashed] (\XT,-\YT) arc (\TH:180-\TH:\1 and \2);
    \draw[semithick,->] (0,\YC-\2) -- (0,\YC+\2+.3) node [right] {$\beta-\gamma$};
    \draw[semithick,->] (0,0) -- (.8,.3) node [right] {$\beta+\gamma$};
    \draw[semithick,->] (0,0) -- (1.2,-.3) node [right] {$\alpha-\delta$};
    \draw[densely dotted,-{stealth}] (-2,1) node [left]{\begin{tabular}{@{}c@{}}\\Matrices with multiplicities\\$(\beta-\gamma)^2=(\alpha-\delta)^2+(\beta+\gamma)^2$\end{tabular}} -- (-\XT/\YT-.05,1);
    \draw[densely dotted,-{stealth}] (-2,0) node [left]{\begin{tabular}{@{}c@{}}\\Non-regular matrices\\($\alpha=\delta$, \ $\beta=\gamma=0$)\end{tabular}} -- (-.05,0);
\end{tikzpicture}
\caption{\label{fig:reg-mat}Space of $2\times 2$ matrices {$\bigl(\protect\begin{smallmatrix}\alpha& \beta\protect\\\gamma& \delta \protect\end{smallmatrix}\bigr)$} with real eigenvalues (closed exterior of the cones). The trace $(\alpha+\delta)$ is suppressed in this three-dimensional plot, and the center $(0,0,0)$ represents the multiples of the identity matrix, that is, the set of non-regular matrices (in this particular example).}
\end{figure}
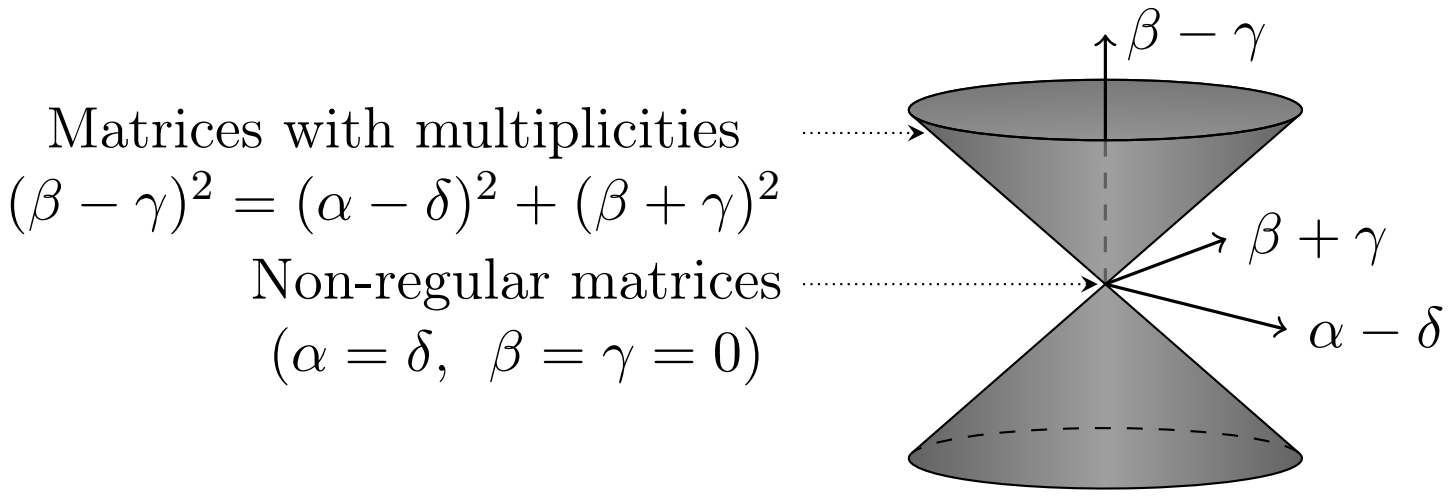

In the limit frame, a regular crush tensor $\kappa$~is a triangular matrix with {\sl ordered diagonal} entries and {\sl non-vanishing} entries `just above' the main diagonal. In~\autoref{prop:regular-matrices}, below, we will review several frame-independent characterizations of \textsl{regular matrices}; for instance, their minimal polynomial has degree~$n$. Importantly, this is a \textsl{genericity condition}: the set of regular matrices is an open and dense subset of all $n\times n$ matrices with real eigenvalues, and its complement has codimension~$3$ (cf.~\autoref{prop:gen-reg-mat}, below). For comparison, the smaller set consisting of regular diagonalizable matrices (characterized by having pairwise distinct eigenvalues) has a larger complement, of codimension~$1$. We depict this schematically in \autoref{fig:reg-mat} when $n=2$.

When the crush tensor of a crushing singularity has pairwise distinct eigenvalues (at each point), the Lorentzian manifold is an asymptotically Kasner spacetime, in which metric components scale as powers of the (proper) time to the singularity.  Such spacetimes arise as solutions of the Einstein vacuum field equations in spatial dimension $n\geq 10$, or in presence of specific matter fields, and have been proven to be stable. Our interest in the wider class of \emph{regular} crush tensor is motivated by the crucially important setting of vacuum spacetimes in $n\leq 9$ spatial dimensions, for which eigenvalues of $\kappa$ are expected to all vanish.

In turn, the problem of studying the class of manifolds $(\Mcal, \kappa)$ endowed with a crush tensor arises as an interesting issue.  While the question of the existence of an asymptotic structure for general flows is entirely out of the scope of this paper, we focus here on the derivation of some remarkable properties enjoyed by such a structure. Indeed, our main contribution is a proof of the existence of an asymptotic hierarchy (cf.~\autoref{thm:reg-sing-equiv}, below) and we contribute to the classification of crushing singularities.

%-------------------------------------------------------------------------------------------------------------------------------------------
%-------------------------------------------------------------------------------------------------------------------------------------------
 
\subsection{Blending singularities as generic and stable singularities} 
\label{section-12}

\subsubsection{Oscillatory and chaotic singularities.} 

Let us further explain our motivations originating in the theory of general relativity. The \STabLe\ flow defined by the authors in \cite{LeFlochLeFloch-fraction-BKL} allows one to pose the initial value problem associated with the Einstein equations. This formulation is motivated by pioneering work by Damour in collaboration with Henneaux, Nicolai, and de Buyl \cite{Damour-s,Damour-de-Buyl,DamourHenneauxNicolai} concerning cosmological singularities, namely an interpretation of the Einstein equations as a Lorentzian Kac-Moody billiard. The study of cosmological singularities in the physics literature goes back to works by Misner~\cite{Misner:1969,Misner:1994} and Belinski, Khalatnikov, and Lifshitz~\cite{Belinsky-Khalatnikov:1973,BKL:1970}, who conjectured that gravitational singularities are generally oscillatory and chaotic. According to this conjecture, an observer will experience successive phases during which the spacetime can be approximated locally by a Kasner solution~\cite{Kasner:1925} and, in proper time toward the singularity, the passage from one Kasner phase to another occurs faster and faster as the singularity is approached (cf.~\cite{Belinski-Henneaux:2017} for a review). For instance, the class of Mixmaster spacetimes (which are spatially homogeneous solutions to the Einstein equations) was proposed by Misner~\cite{Misner:1969,Misner:1994} as an example of such oscillatory dynamics and was later analyzed by many authors; cf.~\cite{Beguin,Rendall:1997,Ringstrom:2000,Ringstrom:2001} and the references therein. 

%-------------------------------------------- 

\subsubsection{Asymptotic hierarchy of the \STabLe\ flow.}

In order to set up the geometric stage for the analysis of the Einstein equations and to encompass a suitably generic class of spacetimes with chaotic oscillations, we will construct a so-called Iwasawa frame, namely~$\ve= (\ve_j)$ in our notation. The crucial intuition behind this choice is that the metric then features a \textsl{hidden hierarchy} between its components, which is made explicit by the Iwasawa frame. Specifically, in the vicinity of a crushing singularity, the metric exponents~$\va^i  \coloneqq -\frac{1}{2}\log\bigl(g(\ve_i,\ve_i)\bigr)$ are \textsl{ordered and well-separated,} in the sense that the \STabLe\ flow \eqref{equa-133}-\eqref{evatotvKij-bis} enjoys the \textsl{asymptotic hierarchy}
\bel{hierarchy-va}
\va^i - \va^{i-1} \to +\infty, \qquad t\to +\infty. 
\ee
One of our main results in the present paper is that this hierarchy arises via 
a \textsl{frame-independent} approach from an assumption on the (rescaled) extrinsic curvature. This motivates our definition of \textsl{regular singularities,} which includes both oscillatory and non-oscillatory regimes, and for which the hierarchy~\eqref{hierarchy-va} holds in a (generic) Iwasawa frame. Interestingly, our regularity condition takes a simple form in \STabLe\ variables, and is essentially equivalent to  the requirement that the (dominant) shear scalars $\vS_{i-1}{}^i$ have \textsl{non-vanishing limits} on the singularity. 

Specifically, for spacetimes satisfying Einstein's vacuum equations, the hierarchy~\eqref{hierarchy-va} is made manifest by studying the relevant potential $\Ucal(\va)$ arising in Einstein's evolution and constraint equations. This potential turns out to include the so-called \textsl{dominant potential} 
\bel{equa-potential}
\Ucal_{\dom}(\va) = \frac{1}{4} (\vT^1{}_{(n-1)\,n})^2 e^{2\va^{n-1}+2\va^n-2\va^1-2\vatot}
+ \frac{1}{4} \sum_{2\leq i\leq n} (\vS_{i-1}{}^i)^2 e^{2\va^{i-1}-2\va^i}, 
\ee 
which is expected to decay when approaching a gravitational singularity. Under the condition that all dominant shear scalars~$\vS_{i-1}{}^i$ are nowhere vanishing on the singularity, the corresponding exponential factors must decay and, in turn, \eqref{hierarchy-va} holds. We refer to~\cite{LeFlochLeFloch-billiard-BKL} for an analysis of the dynamics for the potential~$\Ucal_{\dom}$, \cite{LeFlochLeFloch-fraction-BKL}~for a proof of the BKL conjecture, overviewed in~\cite{LeFlochLeFloch-overview-BKL}, and \cite{LeFlochLeFloch-stable-BKL} for further details on the equations.

We emphasize that, in the present paper and in contrast with the earlier work~\cite{Damour-s,Damour-de-Buyl,DamourHenneauxNicolai}, our exploration of the notion of regular singularities relies \textsl{solely on techniques of Lorentzian geometry}, through the relation between the extrinsic curvature and the time derivative of the metric.
We are however \textsl{motivated by applications} to Einstein equations, which is why both the dominant shear scalars~$\vS_{i-1}{}^i$ and the dominant torsion scalar~$\vT^1{}_{(n-1)\,n}$ will be of interest.

%-------------------------------------------- 

\subsubsection{The class of blending singularities.} 

From this perspective, in view of \eqref{equa-potential} it is natural to also add as a genericity condition that the \textsl{dominant torsion scalar}~$\vT^1{}_{(n-1)\,n}$ remains non-vanishing on the singularity, so that the corresponding exponential factor in \eqref{equa-potential} can also be expected to decay. Geometrically, this translates to a `non-integrability' condition, which we refer to as the \textsl{blending condition} and consists of a genericity property for the \textsl{commutator of the two most contracting directions.} This notion leads us to define the class of \textsl{spacetimes with blending singularities} (cf.~Definition~\ref{prop:sing-blending}). For instance, in dimension $n=3$, the blending condition is equivalent to the condition for a contact structure.  
 
In contrast, the vanishing of any of the dominant torsion or shear scalars at some locus on the singularity hypersurface is expected to yield ``spikes'', where metric exponents have a qualitatively different behavior, as observed  in~\cite{BergerMoncrief:1993,Garfinkle:2004a,RendallWeaver}. These spikes are expected to correspond to non-generic features in perturbations around reference solutions. Our proposal in the present, therefore, is to single out a (slightly restricted yet) suitably generic class of spacetimes for which the gravitational potential is ``non-degenerate''.  We also prove, under a further condition, namely the \textsl{nilpotency condition}\footnote{relevant to Einstein's vacuum equations in spatial dimensions $n\leq 9$}, that blending singularities can be endowed with a \textsl{canonically-defined frame}; cf.~\autoref{thm:canonical-frame} below. 

%-------------------------------------------------------------------------------------------------------------------------------------------

\subsection{Outline of this paper}
\label{sec-outline}
      
This paper investigates the nature of geometric singularities in Lorentzian manifolds and establishes two main results (asymptotic hierarchy, canonical frame). It can be decomposed in three main parts, as follows. 

\bei 

\item {\bf Generic geometry near crushing singularities.}
In \autoref{sec:regsing-2} we present our notion of regular singularities, with a tensorial characterization (\autoref{def:reg-sing}) and a frame characterization (\autoref{definition-regular-sing-flow}). We then state our \textsl{asymptotic hierarchy theorem} (Theorem~\ref{thm:reg-sing-equiv}) which, in addition, also shows that the descriptions in terms of a tensorial flow or a \STabLe\ flow are \textsl{equivalent}---modulo the choice of a `locally generic' frame.  The proof of these results is presented in Section~\ref{sec-proof-equival} and relies on preliminary results established in Sections~\ref{sec-charac-singul} and~\ref{sec:proof-flow-sym}. 
In \autoref{sec:blending-canonical} we introduce further terminology (blending, nilpotent, etc.) concerning the structure of a regular singularity. We then state and prove our second main result concerning the existence of a \textsl{canonical frame} (\autoref{thm:canonical-frame}) available on any blending singularity.

\item {\bf Technical elements of proof.}
In \autoref{sec-charac-singul} we review basic notions concerning regular matrices and establish several genericity properties of regular matrices with real coefficients. Cf.~Propositions~\ref{prop:gen-reg-mat} to \ref{prop-real-spectr} which deal with various classes of matrices (regular matrices, matrices with given eigenvalues, matrices with a real spectrum). 
 In~\autoref{sec:proof-flow-sym} we introduce and analyze a general  flow of positive-definite matrices. For such a flow, we exhibit the key structure and asymptotic behavior of interest (\autoref{thm:rrflow}). In particular, we prove convergence properties concerning the \textsl{dominant matrix element} and \textsl{dominant projection}, as we call them, which are natural notions arising in the analysis of the asymptotics of matrix flows. 

\item {\bf Derivation of the hierarchy property.}
In Section~\ref{sec-proof-equival}, we are finally in a position to complete the proof of the hierarchy property (stated earlier in Theorem~\ref{thm:reg-sing-equiv}) by applying the technique in~\autoref{thm:rrflow} to a tensorial flow and using an induction argument on the spatial dimension~$n$.

\eei

%================================================================================

\section{Regular singularities and their asymptotic hierarchy}  
\label{sec:regsing-2}

\subsection{Proposed notions in tensorial variables}  
\label{sec-proposed-tensorial}

\subsubsection{Flows under consideration.} 

We are going to introduce the notion of a regular singularity for flows of Riemannian metrics associated with a spacelike foliation of a Lorentzian manifold~$\Mcal^{(n+1)}$. Throughout, the differentiability properties of the flow are mostly irrelevant, as we are only interested in pointwise properties of the geometric objects under consideration. Importantly,  we deal with arbitrary Lorentzian manifolds without reference to any evolution equations and, in particular, we do not impose any restriction on the Ricci curvature (that is, the matter content in the context of general relativity). 

Identifying slices along the integral curves of their normal vector field (i.e.~using a vanishing shift vector) defines a diffeomorphism $\Mcal\times I\simeq\Mcal^{(n+1)}$, where $\Mcal$ is diffeomorphic to the spacelike leaves of the foliation and $I$ is an interval labeling the leaves. The pull-back $g^{(n+1)}$ on $\Mcal\times I$ of the Lorentzian metric on~$\Mcal^{(n+1)}$ can be decomposed in terms of the lapse function $L_t>0$ describing (the inverse of) the infinitesimal distance between nearby slices, and a Riemannian metric~$g_t$ on each slice\footnote{We leave implicit the obvious identifications of horizontal tensor fields on~$\Mcal\times I$ with $t$-dependent tensor fields on~$\Mcal$.}, namely 
\be
g^{(n+1)} = - \vL_t^2 \, dt^2 + g_t \qquad \text{on $\Mcal\times I$.}
\ee
Another tensor field of crucial importance is the extrinsic curvature of the slices $\vK_t$, defined as 
\bel{eq-def-K} 
\vK_t \coloneqq -\frac{1}{2\vL_t} \del_t g_t.
\ee 
We are then led to consider the flow $t \in I \mapsto (\Mcal, g_t, K_t, L_t)$ consisting of the induced Riemannian metric, the extrinsic curvature, and the lapse function. We also denote by $\vol_{g_t}$ the volume form associated with the metric $g_t$.

%-------------------------------------------
 
\begin{definition}
\label{def:reg-sing}
A {\bf tensorial flow} is a quadruple $(\Mcal, g_t, K_t, \vL_t)$ (for $t\in I=[t_0,\tmax)$) consisting of the reference manifold, metric, extrinsic curvature, and lapse, respectively with $\vL_t>0$ and $\vK_t = - (\del_t g_t) / (2\vL_t)$, which together describe a Lorentzian manifold foliated by spacelike hypersurfaces. Such a tensorial flow is said to have a {\bf regular singularity} at $t=\tmax$ if, in the limit $t\to\tmax$, the following conditions hold. 
\bei 
  
\item The trace $H_t \coloneqq \Tr( \vK^\sharp_t )$ (which represents the mean curvature of the slices\footnote{For instance, $H_t$ could be chosen to be a function of time only and assumed to be monotone, so that in turn $H_t$ could be chosen to coincide with $ \pm t$.}) 
 tends to $+\infty$ (at each point of $\Mcal$). 
  
\item The extrinsic curvature $\vK_t$ on $\Mcal$, rescaled to a $(1,1)$-tensor density $\vK^\sharp_t \, \vol_{g_t}$ using the metric and its volume form, admits a limit (at each spatial point of $\Mcal$), denoted by
\be
\kappa \coloneqq \lim_{t\to\tmax} \vK^\sharp_t \, \vol_{g_t}. 
\ee

\item The tensor field $\kappa$ is (algebraically) regular on $\Mcal$ in the sense that (at each point of $\Mcal$) the linear map $\omega^{-1}\kappa$ has a \uline{minimal polynomial of (maximal) degree~$n$} for some spatial volume form~$\omega$. The notation $\omega^{-1} \kappa$ refers to the Radon–Nikodym derivative of the volume form $\kappa$ with respect to $\omega$.
\eei 
\end{definition}

In the following, we will also refer to the structure in~\autoref{def:reg-sing} as defining a {\sl foliated manifold with a regular singularity.} 

\begin{remark} We simply write ``regular'' rather than ``algebraically regular'' or ``$\mathfrak{gl}$-regular'' (in reference to the space $\mathfrak{gl}(n)$ of matrices). However, this terminology requires emphasis in applications of this notion when (in time and/or space) differentiation and regularity (or lack of regularity) are understood in terms of derivatives would be important. 
 \end{remark} 

%-------------------------------------------- 

\subsubsection{Asymptotic behavior on singularities.}

Observe that the conditions in~\autoref{def:reg-sing} by themselves do not imply that the singularity is reached in finite proper time. On the other hand, the following observation is immediate, where we use the terminology  ``crushing singularity'' (used, for instance, in~\cite{Rendall:1995}) when the volume of the slices converges to zero. 

\begin{proposition}[Regular singularities are crushing]
\label{rem:crushing}
Given a tensorial flow $t \mapsto (\Mcal, g_t, K_t, L_t)$ of  compact spatial slices, admitting a regular singularity at some time $t=\tmax$, the total volume of the spatial slices tends to zero at the singularity:
\be
 \lim_{t\to\tmax} \Vol(\Mcal_t) = 0, 
 \quad \qquad \Vol(\Mcal_t)  \coloneqq \int_{\Mcal} \vol_{g_t}, 
\ee
so that the flow contains a crushing singularity in the sense of~\cite{Rendall:1995}.
\end{proposition}

\begin{proof} On a regular singularity, the densitized mean curvature $H_t \vol_{g_t} = (\Tr\vK_t^\sharp) \,\vol_{g_t}$ tends to the finite limit $\Tr\kappa$ (which defines a possibly degenerate volume form on the singularity). The volume form $\vol_{g_t}=(H_t\,\vol_{g_t})/H_t$ must then tend to zero since $H_t \to+\infty$ (as $t\to\tmax$) at each point of $\Mcal$. Consequently, for spatially compact spacetimes the total volume tends to zero. 
\end{proof}

%------------------------------------------ 

We also propose the following notion, which makes sense on the singularity itself. Cf.~also the discussion of the eigenvalues at the beginning of \autoref{sect-23}. 

 \begin{definition}
\label{def-crush-def}
A {\bf crush manifold} $(\Mcal, \kappa)$, by definition, consists of a manifold $\Mcal$ endowed with a tensor field $\kappa$ with real eigenvalues, referred to as a {\bf crush tensor.} It is said to be {\bf regular} if $\kappa$ is an (algebraically) regular matrix. 
\end{definition}

As an illustration, it is useful to briefly consider the application to general relativity. When the Einstein equations (which we do not impose in the present paper) are assumed, further conditions may be derived on the crush tensor by analyzing an asymptotic version of the Einstein constraints~\cite{LeFlochLeFloch-stable-BKL}. For instance, vacuum spacetimes, at least formally, also enjoy the conditions 
\be
\Tr(\kappa^2) = \bigl( \Tr \kappa \bigr)^2,
\qquad
\kappa_1 \leq \kappa_2 \leq \cdots \leq \kappa_n ,
\qquad
0 \leq \Tr(\kappa) + \kappa_1 - \kappa_{n-1} - \kappa_n, 
\ee
in which either all of the inequalities hold as strict inequalities or else all of the inequalities are saturated (which then implies that all of the eigenvalues~$\kappa_j$ vanish). The trace condition follows from the Hamiltonian constraint, while the inequalities arise by requiring (the shear and torsion contributions in) the gravitational potential to remain bounded. In dimensions $n +1 \leq 9$ these conditions are equivalent to saying that $\kappa$ is nilpotent.   

\begin{remark} 
Interestingly, all of our notions can easily be extended to the setting where solely a congruence of timelike curves is prescribed (rather than a foliation). If $U$ denotes the unit (unique, modulo orientation) timelike vector that is tangent to the congruence, we can set
\be
\mathbf{g} = g^{(n+1)} + U^\flat \otimes U^\flat , \qquad \mathbf{\vK} = - \frac{1}{2} \Lie_U g ,
\ee
where the notation $U^\flat = g^{(n+1)}(U,\bullet)$ is used. Throughout the present paper, we could proceed with these tensor fields (orthogonal to~$U$) on~$\Mcal^{(n+1)}$ instead of the tensor fields $(g_t,\vK_t)$ on $\Mcal$ parametrized by $t\in I$. This standpoint also allows for local versions of our study of singularities. However, for simplicity in the presentation we describe the foliation setting with a flow defined over an interval $I=[t_0,\tmax) \subset \RR$,
\end{remark}

%---------------------------------------------------------------------------------------------------------------------------------------

\subsection{Proposed notions in \STabLe\ variables}
\label{section-2-2}

\subsubsection{Construction of the Iwasawa frame.}

Starting from a tensorial flow with a regular singularity, the fact that $\vK^\sharp\,\vol_g$ has an everywhere-regular limit is surprisingly constraining for  the extrinsic curvature but \textsl{also for the metric.} Indeed, we are going to establish (in \autoref{thm:reg-sing-equiv}, below) that in any suitably \textsl{generic} reference frame~$\ehat = (\ehat_i)$, the flow obeys various additional properties, which are most conveniently stated in terms of its \STabLe\ variables defined next, in \autoref{definition-regular-sing-flow}. Conversely, it is easy to check that the conditions satisfied by the \STabLe\ flow are also sufficient to ensure that the flow describes a Lorentzian manifold with a regular singularity hypersurface. 

Based on a given frame, we seek a suitable frame in which the metric is \textsl{diagonal} and its entries are naturally \textsl{ordered.} Interestingly, Damour, Henneaux, Nicolai, and de Buyl~\cite{Damour-s,Damour-de-Buyl,DamourHenneauxNicolai} in their study of the Einstein equations relied on a \textsl{coordinate-dependent} Iwasawa decomposition of the metric, in which the frame is suitably triangular (with respect to a given frame). Motivated by their construction, in the present paper we propose a \textsl{coordinate-independent} formulation of such a decomposition\footnote{Our construction throughout this paper is local in nature, so that this restriction need not genuinely restrict the topology of the manifold.} which \textsl{solely requires a parallelization} of~$\Mcal$, namely a (time-independent) reference frame (namely~$\ehat$ in our notation). 

Hence, to any given flow $(\Mcal, g_t, K_t, L_t)$ (with $t \in I$) and an arbitrary reference frame denoted by~$\ehat$, we associate a new flow, as follows. We apply the Gram--Schmidt algorithm to the given frame $\ehat$ at each point of the spacetime (and so at each time $t \in I$), and we construct a frame, denoted by $\ve$, which is orthogonal (but not necessarily orthonormal) with respect to the metric~$g_t$. Then, the dual co-frame associated with the reference frame $\ehat$ is denoted by~$\ehat^*$, while we write $\ve^* = (\ve^{*i})$ for the dual to~$\ve = (\ve_i)$. (Throughout, we generally use a standard font for vectors, but we use boldface for elements of a basis.)  

Based in this construction, we thus introduce the following definition. 

\begin{definition} 
Consider a manifold\footnote{or, more generally, a manifold-with-boundary} $\Mcal$ endowed with a reference frame~$\ehat$. Given a tensorial flow $(\Mcal, g_t, K_t, L_t)$ (with $t \in I$),  the {\bf Iwasawa frame}~$\ve_i$ is the unique frame satisfying\footnote{For clarity in the notation, we do not use Einstein's summation convention and write all of the sums explicitly, which are always over $1, \ldots, n$ unless specified differently.}, for some metric exponents denoted by~$\va^i$, 
\bel{Iwa-first-main}
\aligned
& g = \smallsum_i e^{-2 \, \va^i} \ve^{*i} \ve^{*i}, 
\\
& \ve_i - \ehat_i \in \Span\bigl\{\ehat_k \bigm| 1\leq k\leq i-1\bigr\},
\quad
&&
\ve^{*i} - \ehat^{*i} \in \Span\bigl\{\ehat^{*k} \bigm| i+1\leq k\leq n\bigr\}.
\endaligned
\ee
\end{definition}

Clearly, from \eqref{Iwa-first-main} we have $\ve_1=\ehat_1$ and $\ve^{*n}=\ehat^{*n}$. The proposed decomposition is nothing but an LDU decomposition ($L$ being lower triangular, $D$ diagonal, and $U$ upper-triangular) of the matrix $\big( g(\ehat_i,\ehat_j)\big)_{1 \leq i, j \leq n}$. Recall that, in numerical analysis, computing the LDU decomposition is known to provide a more `stable' decomposition in comparison to a standard diagonalization.  

\begin{remark}
\label{rem-flag}
Instead of a reference frame~$\ehat$, it is sufficient to provide the anti-symmetric tensors $\ehat_1\wedge\cdots\wedge\ehat_i$ for all~$i$, in other words to provide an \textsl{equivalence class of frames}~$\ubf$ with the same values of $\ubf_1\wedge\cdots\wedge\ubf_i$ ($i=1,\ldots,n$). Such an equivalence class can be thought of as a \textsl{complete flag} equipped with a volume form on each subspace. The Iwasawa frame is the unique frame (within this equivalence class) that is orthogonal with respect to the metric~$g$ and satisfies the span conditions in \eqref{Iwa-first-main}.
\end{remark}

%-------------------------------------------- 
  
\subsubsection{Components of the extrinsic curvature.}

Generally speaking, we decompose the extrinsic curvature in a frame by introducing its symmetric and anti-symmetric parts, that is, the $n^2$ scalars~$\zeta^i{}_j$ and the $n(n+1)/2$ independent scalars $p_{ij}=p_{ji}$ such that 
\bel{equa-24p-zeta}
\aligned
\vL \, \vK_{ij}
& = p_{ij} + \zeta_{(ij)}, 
\endaligned
\ee
in which $\zeta_{ij}=g_{ik}\zeta^k{}_j$ and $2 \, \zeta_{(ij)} \coloneqq \zeta_{ij}+\zeta_{ji}$. Then the traces of $\vK$ and $\vK \circ \vK$, respectively, read 
\be
H = \Tr(\vK) = \frac{1}{\vL} (p_i^i + \zeta^i{}_i), \qquad
\Tr(\vK  \circ \vK) 
= \frac{1}{\vL^2} \, \Bigl( p_i^j p_j^i + 2 \, p_i^j \zeta^i{}_j
+ \zeta^i{}_j (\zeta_i{}^j + \zeta^j{}_i)/2 \Bigr).
\ee
Specifically, by construction, our Iwasava gauge above picks up the frame~$\ve$ in such a way that each diagonal component~$\zeta^i{}_i$ vanishes ---as follows from differentiating the defining relation $\la e^{*i}, e_j \ra= \delta_i^j$---, while $g_{ij}$ and $p_{ij}$~are diagonal. In other words, we have 
\be
p_{ij} \text{ is diagonal,} \qquad \zeta^i{}_i = 0. 
\ee
Hence, the diagonal components of $\vK$ involve~$p$ only, and its off-diagonal components involve~$\zeta$ only. 

Observe in passing that our algebraic decomposition of the extrinsic curvature in a frame can also be viewed as a decomposition of the time derivatives of the frame and the metric, namely from the relations 
\bel{defzetap}
\del_t \ve_j = 
\zeta^i{}_j \ve_i,  
\qquad \del_t g_{ij} = -2 \, p_{ij}, 
\ee
we find  
\be
\aligned
2\vL \, \vK_{ij}
& = - (\del_t g)(\ve_i,\ve_j)
\\
& = - \del_t \big( g(\ve_i,\ve_j) \big) + g(\del_t\ve_i,\ve_j) + g(\del_t\ve_i,\ve_j)
\\
& = 2 \, p_{ij} + 2 \, \zeta_{(ij)}, 
\endaligned
\ee
in agreement with \eqref{equa-24p-zeta}. Here, the Lie derivative of the form $dt$ preserves the tangent space of the time slices, that is, $\Lie_{\del_t}(dt)=0$.

%-------------------------------------------- 

\subsubsection{The proposed set of variables.} 

In addition to working in the Iwasawa frame and in order to exhibit the relevant structure near the singularity, it is necessary to suitably \textsl{normalize} the set of flow unknowns. We thus arrive at the main set of variables for our \STabLe\ standpoint, and finally introduce the shear scalars, torsion scalars, metric exponents, metric velocities, respectively, by
\bel{redef-NbS}
\aligned
\vS_i{}^j & \coloneqq e^{-\vatot} \vL^{-1} \, e^{2 \, \va^j-2 \, \va^i} \zeta^i{}_j  \quad 
&& (i<j), 
\qquad\qquad 
& \vT^i{}_{jk} & \coloneqq \ve^{*i}\bigl([\ve_j,\ve_k]\bigr) \quad 
&& (1\leq i,j,k\leq n), 
\\
\va^i & \coloneqq -\frac{1}{2}\log\bigl(g(\ve_i,\ve_i)\bigr)  \quad 
&& (1 \leq i \leq n), 
\qquad
& \vb^i & \coloneqq \Nbf(\va^i) \quad 
&& (1\leq i,j,k\leq n), 
\endaligned
\ee
supplemented with the lapse function $L_t$, in which 
\bel{redef-NbS-suite} 
\aligned
& \Nbf \coloneqq e^{-\vatot} \vL^{-1} \del_t,  
\qquad 
& \vatot \coloneqq \smallsum_i \va^i,
\qquad
\vbtot\coloneqq \smallsum_i \vb^i =\Nbf(\vatot). 
\endaligned
\ee 

\begin{definition}
\label{definition-normal-flow}
Consider a manifold $\Mcal$ endowed with a reference frame~$\ehat$. The {\bf \STabLe\ flow} associated with a tensorial flow $(\Mcal, g_t, K_t, L_t)$ (with $t \in I$), by definition, is the flow in \STabLe\ variables 
\be
t \in I \mapsto (\Mcal, \vS_t, \vT_t, \va_t, \vb_t, \vL_t, \ve_t)
\ee 
defined by the normalized variables $\vS_i{}^j, \vT^i{}_{jk}, \va^i, \vb^i, \vL, \ve_i$ in \eqref{redef-NbS}, consisting of the shear and torsion scalars of the associated Iwasawa frame, the associated metric exponents and velocities, the lapse function, and the frame~$\ve_i$ itself, respectively.
\end{definition}

With the notation \eqref{redef-NbS}, the mean curvature of the slices reads
\be 
H_t = - {1 \over 2L} \smallsum_i e^{2\va^i}  \del_t e^{-2\va^i} 
= {1 \over L}  \del_t \vatot =  e^{\vatot} \vbtot.  
\ee

%-------------------------------------------- 

\subsubsection{Second formulation.}

Next, we rely on the proposed \STabLe\ variables and recast \autoref{def:reg-sing}, as follows. 

\begin{definition}
\label{definition-regular-sing-flow}
A \STabLe\  flow $t \in I=[t_0, \tmax)\mapsto (\vS_i{}^j, \vT^k{}_{ij}, \va^i, \vb^i, \vL, \ve_i)(t, \cdot)$ is said to exhibit the {\bf hierarchy of a regular singularity} at $t=\tmax$ if, in the limit $t\to\tmax$ at any given point in $\Mcal$,
\bei

\item the mean curvature $H_t =e^{\vatot} \vbtot$ tends to~$+\infty$,  

\item the frame~$\ve_i$ admits a finite limit that is also a frame,

\item all metric exponentials $e^{2\va^i-2\va^j}$ with $i<j$ tend to zero,

\item all shear scalars~$\vS_i{}^j$ and all metric velocities~$\vb^i$ admit finite limits,

\item and the limits of the dominant shear scalars~$\vS_{i-1}{}^i$ are \uline{nowhere-vanishing.}

\eei
\end{definition}

We can also refer to the structure in \autoref{definition-regular-sing-flow} as defining the {\sl \STabLe\ representation of the foliated Lorentzian manifold} associated with this flow. The above definition immediately implies several features. 

\bei 

\item In \autoref{definition-regular-sing-flow}, no condition is directly required on the torsion scalars~$\vT^i{}_{jk}$. However, they are determined by commutators of the frame~$\ve$ and therefore (for spacetimes with sufficient differentiability) also converge to the torsion scalars of the limit frame. 

\item Importantly, it follows from the ordering on the metric exponentials in \autoref{definition-regular-sing-flow} that the metric velocities $\vb^i$ on the singularity enjoy the \textsl{ordering property} 
\be
\lim_{t\to\tmax}\vb^i\leq\lim_{t\to\tmax}\vb^j, 
\qquad i<j.
\ee
Indeed, if $\vb^i-\vb^j=e^{-\vatot}\vL^{-1}\del_t(\va^i-\va^j)$ had a positive limit for some $i<j$, then $e^{2\va^i-2\va^j}$ would be strictly increasing for all sufficiently large times, and could not converge to zero.

\item Furthermore, from the relation $\vbtot=H\,e^{-\vatot}>0$ and since $\vbtot$ has a finite limit (hence is uniformly bounded) and $H$ tends to infinity,  it follows that on the singularity
\be
e^{-\vatot} = \vbtot /H \to 0 \quad \text{ as } t \to \tmax, 
\ee
which is nothing but the aforementioned \textsl{crushing property} (cf.~\autoref{rem:crushing}). 
 
\eei

\begin{remark} 
The lapse function remains unconstrained in the present setup, while additional equations for the lapse (and, possibly, a shift vector) are imposed in the application to the Einstein equations. For instance, in a CMC-spatially harmonic formulation, the lapse function and the shift vector satisfy nonlinear elliptic equations, while the mean curvature is constant on each slice. As already mentioned, studying this issue is not required for our purpose in the present paper. 
\end{remark}

%-------------------------------------------------------------------------------------------------------------------------------------------

\subsection{Locally generic frames} 
\label{sect-23} 

\subsubsection{Eigenvalues of a crush density.}

Our objective now is to establish that, given a Lorentzian manifold with a regular singularity hypersurface (n the sense of~\autoref{def:reg-sing}), there exists a frame~$\ebf$ in which the flow exhibits the hierarchy of a regular singularity (in the sense of~\autoref{definition-regular-sing-flow}). This will be proven under a \textsl{genericity condition} on the reference frame~$\ehat$, on which we have constructed the frame $\ebf$ of the \STabLe\  flow. 

To proceed, we consider a regular crush tensor $\kappa$ and first  discuss first some basic features. In our presentation, we find it convenient to fix an auxiliary (non-degenerate) volume form~$\omega$ on the regular crush manifold~$(\Mcal, \kappa)$, having the same orientation as the one of~$\vol_g$. However, in the end, all results are easily checked to be {\sl $\omega$-independent}. The $(1,1)$-tensor $\omega^{-1}\kappa$ defines a linear map on vector fields and we can thus consider its characteristic polynomial, its eigenspaces, etc. More invariantly, the $(1,1)$-tensor density~$\kappa$ defines a linear map on vector densities (which increases the density weight by~$1$), and can be treated as a \textsl{linear map whose coefficients are volume forms} (which may be degenerate). For instance, composing $\kappa$ with itself iteratively defines the powers $\kappa^m$, which are maps on vector densities which increase the density weight by~$m$. Consequently, we can introduce the {\bf volume-form eigenvalues} of~$\kappa$, that is, multiplying the eigenvalues of the linear map~$\omega^{-1}\kappa$ by~$\omega$ gives (possibly degenerate) volume forms~$\kappa_i$, which are $\omega$-independent. Since $\vK^\sharp$ is symmetric with respect to the Riemannian metric~$g$, its eigenvalues are real, so the volume-form eigenvalues of $\vK^\sharp \vol_g$ are real-valued, and passing to the limit we learn that all eigenvalues~$\kappa_i$ of the crush tensor are real-valued. (Consistently, this condition was thus included in~\autoref{def-crush-def}.) We can thus order them (up to a choice in the sign of~$\omega$) and, by convention,
\bel{kappa-reality}
\omega^{-1} \kappa_1 \leq \omega^{-1} \kappa_2 \leq \dots \leq \omega^{-1} \kappa_n.
\ee
 
%-------------------------------------------- 

\subsubsection{Primary decomposition.} 

Cayley--Hamilton theorem states that $\prod_{1\leq i\leq n}(\kappa-\kappa_i)$ vanishes, and it is natural to consider kernels of lower-degree polynomials that involve only some of these factors. Since $\kappa$ is regular by assumption, we can prove (as we will explain in the text around \autoref{def:stable-triangular}, below) that $\kappa$~has a \textsl{stable triangular form in a suitable frame,} namely it has $\kappa_i$ on the diagonal and non-zero entries `just above' the diagonal. For further details and properties, we refer to Section~\ref{sec-charac-singul} devoted to the study of regular matrices. Since $\kappa$ is regular, it is not difficult to check (cf.~\autoref{sec-charac-singul}, especially \autoref{prop:regular-matrices}) that the following family of kernels~$\Vcal_\kappa^m \subset T\Mcal$ associated with $\kappa$ 
\bel{equa-spacesV} 
\Vcal_\kappa^m \coloneqq \ker \hskip-.3cm \prod_{n-m+1\leq j\leq n} \Bigl( \omega^{-1} (\kappa-\kappa_j) \Bigr), 
\qquad
0\leq m\leq n, 
\ee 
is a \textsl{nested family} with dimensions varying from $0$ to $n$, that is, 
\bel{complete-flag}
0 = \Vcal_\kappa^0 \subsetneq \Vcal_\kappa^1 \subsetneq \dots \subsetneq \Vcal_\kappa^{n-1} \subsetneq \Vcal_\kappa^n = T\Mcal,
\qquad
\quad
\dim \Vcal_\kappa^m=m.
\ee
In view of this property we introduce the following terminology. 

\begin{definition}
\label{def-primary-flag}
The decomposition \eqref{equa-spacesV}  is called\footnote{What we call an ordered flag is sometimes called a complete ordered flag.} the {\bf primary ordered flag} of a regular crush tensor $\kappa$. 
\end{definition}

The decomposition is easily checked to be independent upon the choice of the reference density~$\omega$. Two extreme cases of regular $\kappa$ can be singled out.
\bei

\item For a diagonalizable~$\kappa$ (which is also assumed to be regular and, therefore, has pairwise distinct $\kappa_i$), these vector spaces are simply direct sums of eigenspaces.

\item For a nilpotent~$\kappa$, this is the well-known complete flag $\ker\kappa^{n-m}$ associated with a regular nilpotent matrix.

\eei 

%-------------------------------------------- 

\subsubsection{Secondary decomposition.} 

Going further, we can also consider kernels of a different collection of polynomials in which one of the factors in \eqref{equa-spacesV} is skipped. Namely, skipping the factor $\omega^{-1} (\kappa-\kappa_{n-m+1})$, while adding the factor $\omega^{-1} (\kappa-\kappa_{n-m})$, we define 
\bel{secondary-kernels}
\Wcal_\kappa^m \coloneqq \ker \, \biggl( \omega^{-1} (\kappa-\kappa_{n-m})
\prod_{n-m+2\leq j\leq n} \Bigl( \omega^{-1} (\kappa-\kappa_j) \Bigr) \biggr), \qquad
1\leq m\leq n-1,
\ee 
with the convention that the product above is suppressed when $m=1$, namely $\Wcal_\kappa^1 = \ker(\omega^{-1} (\kappa-\kappa_{n-1}))$. Once more, these kernels do not depend on~$\omega$. Because of how polynomials in~\eqref{equa-spacesV}  and~\eqref{secondary-kernels} divide each other, it is clear that 
\bel{equa-inclusions-VW} 
\Vcal_\kappa^{m-1}\subset \Wcal_\kappa^m\subset \Vcal_\kappa^{m+1}.
\ee 

\bei 

\item In the special case of two equal eigenvalues $\kappa_{n-m}=\kappa_{n-m+1}$ we simply have $\Wcal_\kappa^m=\Vcal_\kappa^m$ and then, in view of~\eqref{complete-flag} the inclusions \eqref{equa-inclusions-VW} are strict. Interestingly, this conclusion also hold even when $\kappa_{n-m}\neq\kappa_{n-m+1}$, as we  show next. 

\item Indeed, assume that $\kappa_{n-m}\neq\kappa_{n-m+1}$ for some integer $m$. On the one hand, consider some arbitrary $\vnotbf\in \Vcal_\kappa^m\setminus \Vcal_\kappa^{m-1}$, that is, such that
\be
\wbf \coloneqq \prod_{n-m+2\leq j\leq n} \Bigl( \omega^{-1} (\kappa-\kappa_j) \Bigr) \vnotbf \neq 0, 
\quad
\qquad
\omega^{-1} (\kappa-\kappa_{n-m+1}) \wbf = 0.
\ee
Then, $\omega^{-1}(\kappa-\kappa_{n-m}) \wbf = \omega^{-1} (\kappa_{n-m+1}-\kappa_{n-m})\wbf\neq 0$ so that $\vnotbf\in \Vcal_\kappa^{m+1}\setminus \Wcal_\kappa^m$ and the inclusion $\Wcal_\kappa^m\subsetneq\Vcal_\kappa^{m+1}$ is strict. On the other hand, consider some arbitrary $\vnotbf'\in \Vcal_\kappa^{m+1}\setminus \Vcal_\kappa^m$, namely a vector such that
\be
\wbf' \coloneqq \prod_{n-m+1\leq j\leq n} \Bigl( \omega^{-1} (\kappa-\kappa_j) \Bigr) \vnotbf' \neq 0, 
\quad 
\qquad
\omega^{-1} (\kappa-\kappa_{n-m}) \wbf' = 0.
\ee
Then $\omega^{-1} (\kappa-\kappa_{n-m+1})\vnotbf'\in \Wcal_\kappa^m\setminus \Vcal_\kappa^{m-1}$ and, therefore, the inclusion $\Vcal_\kappa^{m-1}\subset \Wcal_\kappa^m$ is also strict. 
\eei 
\noindent Altogether, we have \textsl{strict inclusions for any~$\kappa_i$} and this determines the dimension of~$\Wcal_\kappa^m$:
\be
\Vcal_\kappa^{m-1} \subsetneq \Wcal_\kappa^m \subsetneq \Vcal_\kappa^{m+1}, \qquad
\dim \Wcal_\kappa^m = m, \qquad
1\leq m\leq n-1.
\ee
In view of this property we propose the following terminology. 

\begin{definition}
The decomposition \eqref{secondary-kernels} is called the {\bf secondary ordered flag} of a regular crush tensor $\kappa$. 
\end{definition}

%-------------------------------------------- 

\subsubsection{Notion of genericity.} 

Relying on the notions of primary and secondary ordered flags, we are now in a position to introduce our genericity condition, which will be applied to ensure that a regular singularity enjoys a hierarchy.

\begin{definition}
\label{def:stable-frame}
 Given a regular crush manifold~$(\Mcal, \kappa)$, that is, a manifold equipped with a regular $(1,1)$-tensor density~$\kappa$ with real eigenvalues, a frame $\ehat$ on~$\Mcal$ is said to be a {\bf $\kappa$-locally generic frame\footnote{In view of the conclusion in \autoref{thm:reg-sing-equiv} later on, we may informally also use the terminology  `stable frame'.}} if, at each point of $\Mcal$, the following pairs of ($i$-dimensional and $(n-i)$-dimensional) subspaces of the tangent space $T\Mcal$ are in direct sum:
\bel{ehat-generic-condition} 
  \aligned
  \Span \big\{ \ehat_1,\dots,\ehat_i \big\} \oplus \Vcal_\kappa^{n-i} & = T\Mcal, \qquad 0\leq i\leq n,\\
  \Span \big\{ \ehat_1,\dots,\ehat_i  \big\} \oplus \Wcal_\kappa^{n-i} & = T\Mcal, \qquad 1\leq i\leq n-1,
\endaligned
\ee
in which the cases $i=0$ and $i=n$ are trivial decompositions.
\end{definition}

Two main observations are in order. 

\bei 

\item By considering successive values of~$i$, it becomes clear that~\eqref{ehat-generic-condition} is a genericity condition on the possible choice of the vector~$\ehat_i$ at each point. Indeed, the direct sums $\Span\{\ehat_1,\dots,\ehat_{i-1}\} \oplus \Vcal_\kappa^{n-i}$ and $\Span\{\ehat_1,\dots,\ehat_{i-1}\} \oplus \Wcal_\kappa^{n-i}$ each have dimension $i-1+n-i=n-1$, hence are hyperplanes, so that, in order to guarantee \eqref{ehat-generic-condition}, the vector~$\ehat_i$ must simply be chosen \textsl{outside} these two hyperplanes.

\item Interestingly, the genericity condition on each~$\ehat_i$ is analogous to that of a (continuous) nowhere-vanishing section~$\sigma$ of a line bundle $V\to \Mcal$. Namely, at each point $p\in \Mcal$ the condition $\sigma(p)\neq 0$ is generic, and small perturbations of any such global section respects the nowhere-vanishing condition; yet, such a section~$\sigma$ exists \textsl{globally} only under some topological restriction (specifically, the condition that the line bundle is trivial).
 
\eei

In addition, we emphasize that our notions are purely local. 

\bei  
\item Our choice of a locally generic frame $\ehat$~is subject to a pointwise genericity condition but could fail to exist \textsl{globally.} Consequently, without further topological assumptions, one may not be able describe a regular singularity hypersurface \textsl{globally} by a \STabLe\  flow enjoying a hierarchy. 

\item However, this possible lack of global description is a not a genuine restriction in our theory since global definitions over $\Mcal$ are stated only for convenience in the presentation, and all of our definitions (and results) can be reformulated locally, namely by applying them to a manifold-with-boundary.

\item Moreover, our next focus on blending singularities (in \autoref{sec:blending-canonical}, below) will lead us to consider spacetimes that {\sl do admit} a global generic frame and, in fact, a canonical frame (in~\autoref{thm:canonical-frame}, below).

\eei

%-------------------------------------------------------------------------------------------------------------------------------------------

\subsection{Existence of the asymptotic hierarchy in generic frames}
\label{sect-23-24} 

\subsubsection{Main statement of this paper.} 

We are ready to state one of our main results, which establishes a remarkable hierarchy property. We rely on the notation introduced earlier and relate the notions of tensorial flow denoted by
 \[
\big( \Mcal^{(n+1)},g^{(n+1)} \big) \simeq \big( \Mcal, g_t, K_t, L_t \big),
\qquad  t \in I=[t_0,\tmax), 
\] 
and \STabLe\ flow denoted by 
\[
t \in I=[t_0, \tmax)\mapsto \big( \vS_t, \vT_t, \va_t, \vb_t, \vL_t, \ve_t \big) 
= \big( \vS_i{}^j, \vT^k{}_{ij}, \va^i, \vb^i, \vL, \ve_i \big)(t, \cdot)  
\] 
Recall that the frame $\ve$ is defined from a reference frame $\ehat$ and is characterized by the conditions~\eqref{Iwa-first-main}. 

\begin{theorem}[Asymptotic hierarchy near regular singularities in locally generic frames]
\label{thm:reg-sing-equiv}
{\bf 1.} Consider a foliated Lorentzian manifold described by a tensorial flow $\big( \Mcal, g_t, K_t, L_t \big)$ admitting a regular singularity at $t=\tmax$ (cf.~\autoref{def:reg-sing}) with crush tensor $\kappa$ and consider any $\kappa$-locally generic reference frame~$\ehat$ prescribed on the associated regular crush manifold $(\Mcal, \kappa)$ (cf.~\autoref{def:stable-frame}). \bei 

\item Then the corresponding \STabLe\  flow $\big( \vS_t, \vT_t, \va_t, \vb_t, \vL_t, \ve_t \big)$ (cf.~\autoref{definition-normal-flow}) exhibits the hierarchy of a regular singularity (cf.~\autoref{definition-regular-sing-flow}).

\item Moreover, the (regular) crush tensor is recovered from the limits of the \STabLe\ variables (denoted by a subscript $\infty$), as follows:  
\bel{kappa-Sinfty}
\kappa = \biggl( \sum_{1\leq i\leq n} \vb_\infty^i \ve_{\infty \, i}\otimes\ve_\infty^{* \, i} 
+ \frac{1}{2} \sum_{1\leq i<j\leq n} \vS_{\infty \, i}{}^j \ve_{\infty \, j}\otimes\ve_\infty^{* \, i} \biggr) \, \vol_{\ve_\infty}.
\ee
\eei

\vskip.15cm

{\bf 2.} Conversely, given any \STabLe\ flow exhibiting the hierarchy of a regular singularity, the associated tensorial flow has a regular singularity. In addition, the limit~$\ve_\infty$ of the frame on the singularity is $\kappa$-locally generic (cf.~\autoref{def:stable-frame}) with respect to the crush tensor~\eqref{kappa-Sinfty}.
\end{theorem}

We emphasize that \textsl{without} the genericity condition on~$\ehat$ the Iwasawa frame~$\ve$ may fail to converge altogether. Our statement in \autoref{thm:reg-sing-equiv} treats each spatial point independently, hence do not require any differentiability assumptions on the flow. In addition, for the convenience of the reader we also provides one a simpler but enlightening version of our full result. 

\begin{corollary}[The metric hierarchy]
\label{thm:reg-sing-equiv-coro}
Consider a tensorial flow $( \Mcal, g_t, K_t, L_t)$ (with $t \in I=[t_0,\tmax)$), 
admitting a regular singularity at $t=\tmax$ with crush tensor $\kappa$. Then, in any $\kappa$-locally generic frame~$\ehat$, this flow enjoys the metric hierarchy 
\bel{equa-minors} 
\lim_{t \to \tmax} {\Dcalhat_{i-2} \Dcalhat_i \over \Dcalhat_{i-1}^2} = 0 \quad  (2\leq i\leq n), 
\qquad\quad 
\Dcalhat_k \coloneqq \detbf \Bigl( (g(\ehat_i,\ehat_j))_{1\leq i,j\leq k} \Big) \quad (1\leq k\leq n), 
\ee
expressed in terms of the principal minors $\Dcalhat_k$.
\end{corollary}

%-------------------------------------------------------------------------

\subsubsection{Organization of the proof.}

On the one hand, given a \STabLe\  flow enjoying a hierarchy, the expression of the rescaled Weingarten density $\vK^\sharp\,\vol_g$ in~\eqref{evatotvKij-bis} is immediately seen (in view of the conditions in \autoref{definition-regular-sing-flow}) to converge to a limit~$\kappa$ that is \textsl{triangular} in the limit frame, with \textsl{ordered eigenvalues}~$\vb^i$, and with \textsl{non-zero entries}~$\vS_{j-1}{}^j\vol_{\ve}$ `just above' the diagonal.  Thanks to a standard characterization of regular matrices (cf.~\autoref{prop:regular-triangular} below), the singularity hypersurface is thus regular in the sense of \autoref{def:reg-sing}. This easily establishes the converse statement in~\autoref{thm:reg-sing-equiv}.

On the other hand, the proof of the direct statement is the subject of~\autoref{sec-proof-equival} and is rather involved. It will be presented in \autoref{sec-proof-equival}, after developing several techniques concerning regular matrices (cf.~\autoref{sec-charac-singul}) and general flows of matrices (cf.~\autoref{sec:proof-flow-sym}). Indeed, our analysis of the \STabLe\  flow relies on properties enjoyed by flows of symmetric positive-definite matrices (that is, the comopnents of the metric $g$~in the frame~$\ehat$), whose logarithmic derivative (that is, the rescaled Weingarten density $\vK^\sharp\vol_g$) converges to a regular matrix. Especially we must prove the convergence of the Iwasawa frame~$\ve$ as well as the hierarchy property $e^{2\va^{i-1}-2\va^i}\to 0$ (for all $2\leq i\leq n$). 

Furthermore, by construction, the matrix $\ehat^{*i}(\ve_j)$ describing the change of basis from the reference frame to the Iwasawa frame is triangular with $1$~on the diagonal. As a result, the leading principal minors of $g$ in the frames $\ehat$ and $\ve$ coincide, and we have 
\be
e^{-2\va^1-2\va^2-\,{\cdots}\,-2\va^k} = \Dcalhat_k  \quad (1\leq k\leq n),
\qquad \quad 
e^{2\,\va^{i-1}-2\,\va^i}= {\Dcalhat_{i-2} \Dcalhat_i \over \Dcalhat_{i-1}^2} \quad (2\leq i\leq n), 
\ee
The hierarchy can thus be recast purely as a statement about the tensorial flow~$(\Mcal,g_t,\vK_t,\vL_t)$ and the locally generic frame~$\ehat$, namely \eqref{equa-minors}. 

%==================================================================================

\section{Structures on regular singularities of Lorentzian manifolds}
\label{sec:blending-canonical}

\subsection{Classes of regular singularities}  
\label{sec-classes-regular}

\subsubsection{Typical classes arising in general relativity.} 

We pursue our (partial) classification of regular singularities by first discussing two subclasses of interest and, most importantly, by building up our analysis towards the notion of a blending singularity. On the one hand, the definition of a regular singularity hypersurface (and of a locally generic frame for setting up a \STabLe\ flow) does not rely on either Einstein's constraint nor Einstein's evolution equations, and allows us to encompass both vacuum and non-vacuum spacetimes. On the other hand, in pursuing a classification, it is useful to keep in mind the following heuristic behavior expected in vacuum solutions (say) to the Einstein equations: the billiard formulation~\cite{DamourHenneauxNicolai} suggests two typical behaviors, depending upon the spatial dimension~$n$. In our terminology, the crush tensor~$\kappa$ on the singularity is expected to be as follows: 
\bei 

\item In spatial dimensions $n\leq 9$, the singularity is nilpotent at every point.  

\item In spatial dimensions $n\geq 10$, the singularity is diagonalizable at every point (and then may also be called `Kasner singularity').  

\eei 
\noindent This motivates us to single out these two possible behaviors in the course of our general investigation. Recall that, thanks to~\autoref{thm:reg-sing-equiv}, we are able to formulate the notion of a blending singularity in two ways, namely either with a tensorial flow or with a \STabLe\  flow in a generic frame.

\begin{definition} 
\label{prop:sing-nilpdiag-def}
Consider a foliated Lorentzian manifold with a regular singularity with crush tensor $\kappa$ endowed with a $\kappa$-locally generic reference frame~$\ehat$, and consider also the corresponding \STabLe\  flow (which, by \autoref{thm:reg-sing-equiv}, enjoys a hierarchy). A point~$p$ on such a regular singularity is called
\bei
\item a {\bf nilpotent point} if, at that point, $\kappa$ is nilpotent;  

\item a {\bf diagonalizable point} if, at that point, $\kappa$ is diagonalizable. 

\eei
\noindent Moreover, the singularity is called a {\bf nilpotent/diagonalizable singularity} if all points are nilpotent/diagonalizable points, respectively. 
\end{definition}

\begin{proposition} 
\label{prop:sing-nilpdiag}
In the context of \autoref{prop:sing-nilpdiag-def}, a point~$p$ on such a regular singularity is 
\bei
\item a {\bf nilpotent point} if, at that point, \underline{all metric velocities~$\vb^i$ tend to zero}; 

\item a {\bf diagonalizable point} if, at that point, \underline{the limits of all~$\vb^i$ are pairwise distinct.}

\eei

\end{proposition}

We emphasize that nilpotent and diagonalizable matrices are only two particular (extreme) possibilities\footnote{namely, matrices whose Jordan form has the smallest and largest number of Jordan blocks, respectively} for~$\kappa$, and other behaviors are possible (and might be relevant for certain matter models of general relativity). We prove below the equivalence between our criteria based on~$\kappa$ and criteria based on the velocities~$\vb^i$, as stated in \autoref{prop:sing-nilpdiag}. But let us first introduce the notion of blending, as follows. 

%-----------------------------------------------------------------------------------------------------------------------------------
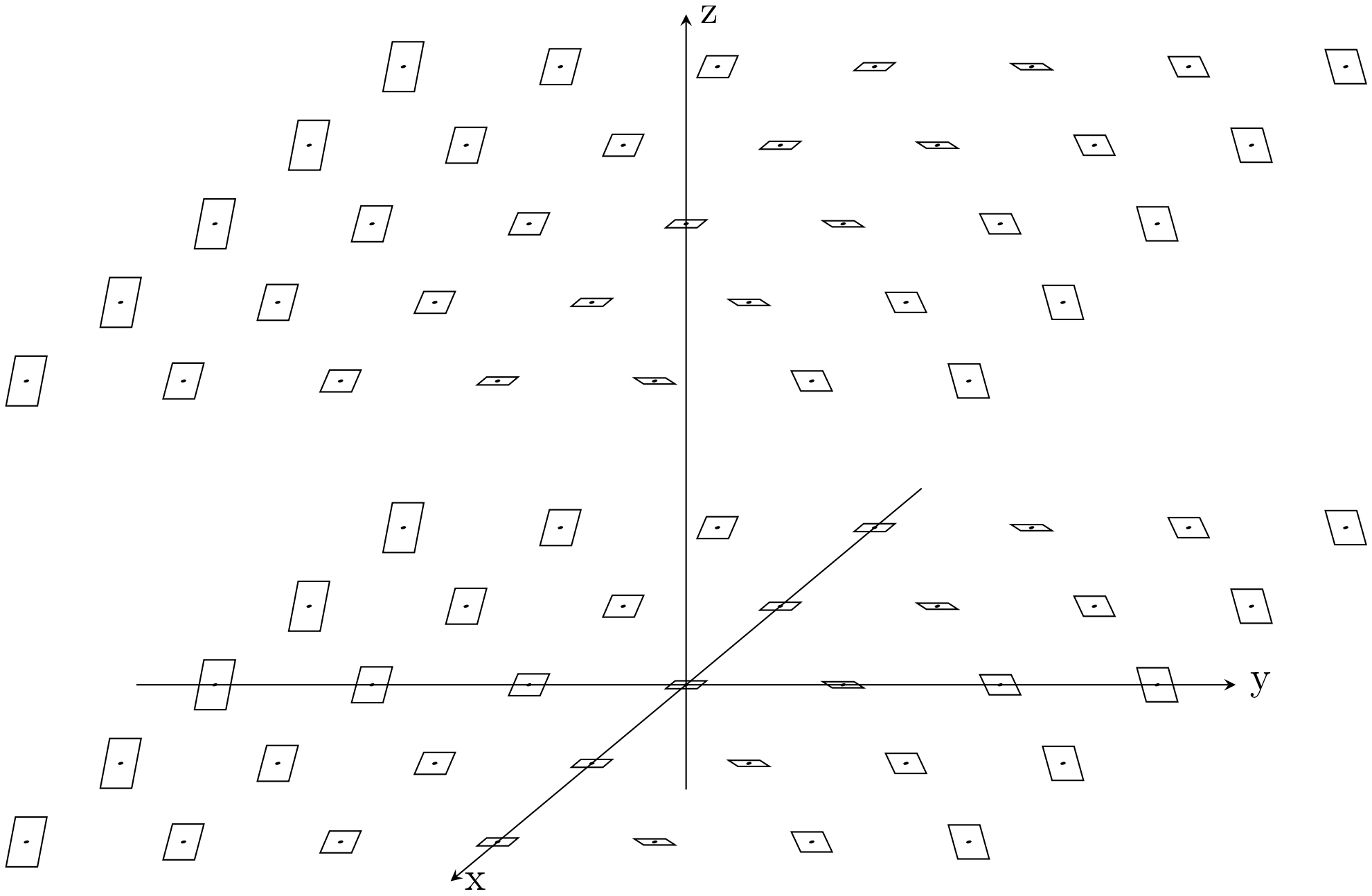
\begin{figure}\centering
\caption{\label{fig-blending}Standard contact structure $\ker(dz-ydx)$ on~$\RR^3$, illustrating the complete non-integrability of blending singularities.}
\begin{tikzpicture}[x={(-.9cm,-.75cm)},y={(1.5cm,0cm)},z={(0cm,2cm)}]
  \draw[-{stealth}](-2.5,0,0) --(2.5,0,0) node [right]{x};
  \draw[-{stealth}](0,-3.5,0) --(0,3.5,0) node [right]{y};
  \draw[-{stealth}](0,0,-.5) --(0,0,3.2) node [right]{z};
  \foreach\x in {-2,...,2} {
    \foreach\y in {-3,...,3} {
      \foreach\z in {0,2.2} {
        \draw (\x,\y,\z) circle (.01);
        \draw (\x+.05,\y+.1,\z+.05*\y/1.5) --++(0,-.2,0) --++(-.10,0,-.10*\y/1.5) --++(0,.2,0) --cycle;
      }
    }
  }
\end{tikzpicture} 
\end{figure}
%-----------------------------------------------------------------------------------------------------------------------------------

\subsubsection{A non-integrability condition.} 

In order for the chaotic billiard picture outlined in the introduction to fully apply, we should impose that the dominant torsion scalar~$\vT^1{}_{(n-1)\,n}$ be nonvanishing, so that all the dominant billiard walls are present. In terms of the Iwasawa frame, this means that the commutator~$[\ve_{n-1},\ve_n]$ of the two \textsl{most contracting} directions contains a component along the \textsl{least contracting} (and possibly expanding) direction~$\ve_1$. 

\begin{definition} 
\label{prop:sing-blending-def}
Consider a foliated Lorentzian manifold admitting a regular singularity with crush tensor $\kappa$, endowed with a $\kappa$-locally generic reference frame~$\ehat$, Consider also the associated \STabLe\  flow which, by \autoref{thm:reg-sing-equiv}, exhibits the hierarchy of a regular singularity. A point~$p$ on the singularity is called a {\bf blending point} if there exist vector fields $\unotbf,\vnotbf$ defined in a neighborhood $U\ni p$ such that, in terms of the primary ordered flag on the singularity, 
\bel{sigman1}
  \unotbf,\vnotbf\in \Vcal_\kappa^2 \text{ \ in } U, 
  \qquad \quad
  [\unotbf,\vnotbf]\not\in \Vcal_\kappa^{n-1} \text{ \ at } p. 
\ee
Moreover, the singularity  is called  a {\bf blending singularity} if all points are blending points.   
\end{definition}

\begin{proposition}
\label{prop:sing-blending}
In the context of \autoref{prop:sing-blending-def}, a point~$p$ on the singularity is a {\bf blending point}
if the limit of the (so-called dominant) torsion scalar $\vT^1{}_{(n-1)\,n}$ is \underline{non-vanishing}. 
\end{proposition}

In $n\!=\!3$ space dimensions, this is precisely the statement that the plane distribution $\Span\{\ve_2,\ve_3\}$ is non-integrable (and it is then called a contact structure), and we could also use here the terminology `non-integrable point' and `completely non-integrable hypersurface'. For standard material on contact geometry, we refer the reader to~\cite{Eliashberg,Geiges,Martinet}. An illustration of the non-integrability property is provided in Figure~\ref{fig-blending}. 

%-------------------------------------------- 

\subsubsection{Proof of Propositions~\ref{prop:sing-nilpdiag} and~\ref{prop:sing-blending}.}

We are given a regular singularity and a stable description thereof by a \STabLe\  flow, and we wish to establish\footnote{We emphasize that the hierarchy property in \autoref{prop:sing-blending} concerning blending points requires sufficient differentiability on the spacetime in order to ensure that derivatives are under control in the vicinity of the hypersurface, while the other properties are derived in a purely pointwise sense.}
 the equivalence of criteria for various types of points. For brevity we denote the $(t\to\tmax)$-limits of various variables by the subscript~$\infty$, that is, 
\[
(\vS_{\infty i}{}^j, \vT_\infty^i{}_{jk}, \vb_\infty^i, \ve_{\infty i})(\,\cdot\,) \coloneqq \lim_{t\to\tmax} (\vS_i{}^j, \vT^i{}_{jk}, \vb^i, \ve_i)(t,\,\cdot\,).
\]
By construction, the tensorial singularity density~$\kappa$ is upper-triangular and regular, so its (ordered) eigenvalues and the complete flag~\eqref{complete-flag} are easily computed to be
\[
\kappa_i = \vb_\infty^i \vol_{\ve}, \qquad
\Vcal_\kappa^m = \Span\bigl\{\ve_{\infty j}\bigm| n-m<j\leq n\bigr\}, \qquad 0\leq m\leq n,
\]
where we used that the limits $\vb_\infty^i$ are \textsl{ordered} so that $\vb_\infty^{i-1}\leq\vb_\infty^i$ for $2\leq i\leq n$.

First of all, a point~$p$ is diagonalizable in the sense of \autoref{definition-regular-sing-flow} if and only if all $\vb_\infty^i$ are distinct, namely all $\kappa_i$ are distinct, which is equivalent to diagonalizability for a regular matrix, according to a standard result (explained later on, after Proposition~\ref{prop:regular-matrices}). Second, a point~$p$ is nilpotent in the sense of \autoref{definition-regular-sing-flow}, if and only if all $\vb^i$ tend to zero, namely the triangular matrix~$\kappa$ in the limit frame~$\ve_\infty$ is strictly triangular, which is precisely the condition for $\kappa$~to be nilpotent.

%---------------------------- 

Next, consider a blending point~$p$ in the sense that $\vT_\infty^1{}_{(n-1)\,n}\neq 0$ at~$p$; then the vector fields $\ve_{\infty(n-1)}$ and $\ve_{\infty n}$ lie in~$\Vcal_\kappa^2$ in a neighborhood of~$p$ and, on the other hand, at the point~$p$ 
\[
[\ve_{\infty(n-1)},\ve_{\infty n}]
= \sum_{1\leq i\leq n} \vT_\infty^i{}_{(n-1)\,n} \ve_{\infty i}
\not\in \Span \big\{ \ve_{\infty i}\mid 2\leq i\leq n \big\} = \Vcal_\kappa^{n-1}. 
\]
Conversely, consider two vector fields $\unotbf,\vnotbf\in \Vcal_\kappa^2$ such that $[\unotbf,\vnotbf]\not\in \Vcal_\kappa^{n-1}$ at~$p$, and expand the commutator in terms of (constant) components $u^i,v^i$ in the basis $\ve_{\infty i}$:
\bel{calcuvcomm}
\aligned
\unotbf & = u^{n-1} \ve_{\infty(n-1)} + u^n \ve_{\infty n}, 
\\
\vnotbf & = v^{n-1} \ve_{\infty(n-1)} + v^n \ve_{\infty n},
\\
[\unotbf,\vnotbf] & = (u^{n-1} v^n - u^n v^{n-1}) [\ve_{\infty(n-1)},\ve_{\infty n}]
+ ({\dots}) \ve_{\infty(n-1)} + ({\dots}) \ve_{\infty n}
\\
& = (u^{n-1} v^n - u^n v^{n-1}) \vT_\infty^1{}_{(n-1)\,n} \ve_{\infty 1}
+ ({\dots}) \ve_{\infty 2} + \dots + ({\dots}) \ve_{\infty n},
\endaligned
\ee
which is by assumption not in $\Vcal_\kappa^{n-1}$ (at~$p$). So the coefficient of $\ve_{\infty 1}$ must be non-zero and in particular $\vT_\infty^1{}_{(n-1)\,n}\neq 0$, namely the point~$p$ is blending. 

\begin{remark}
\label{rem:sigman1-indep}
The expressions~\eqref{calcuvcomm} actually show a useful property enjoyed by blending points: \underline{any basis} $\wbf_1,\wbf_2$ of~$\Vcal_\kappa^2$ has $[\wbf_1,\wbf_2]\not\in \Vcal_\kappa^{n-1}$. Indeed, consider $\unotbf,\vnotbf$ obeying~\eqref{sigman1} and expand $\unotbf$ and~$\vnotbf$ in the $\wbf_i$~basis. The commutator $[\unotbf,\vnotbf]\not\in \Vcal_\kappa^{n-1}$ is then a linear combination of $[\wbf_1,\wbf_2]$ and~$\wbf_i$, and the latter belongs to $\Vcal_\kappa^2\subset \Vcal_\kappa^{n-1}$.
\end{remark}

%-------------------------------------------- 

\subsubsection{Further terminology.}

Our task is to exhibit the relevant \textsl{asymptotic structure} available \underline{on} a regular singularity. Interestingly, the structure of interest is fully encapsulated in the (regular, by assumption) limit~$\kappa$ of~$\vK^\sharp\vol_g$, which led us to the notion of (regular) crush manifold. From this structure we can uncover more conventional geometric objects and, importantly, in the blending case we can construct a \emph{canonical frame} which is, among other properties, asymptotically orthogonal. We build upon \autoref{def-crush-def} and introduce some additional notions, as follows.  

\begin{definition}
\label{def:chaos-mani}
Consider a crush manifold, namely a crush manifold~$(\Mcal, \kappa)$, that is, by definition, a $(1,1)$ tensor density of weight~$1$ all of whose eigenvalues~$\kappa_i$ are (possibly degenerate) real-valued $n$-forms. 
This crush manifold called
\bei

\item {\bf regular} if $\kappa$ is regular at all points of~$\Mcal$;

\item {\bf diagonalizable} if $\kappa$ is diagonalizable at all points of~$\Mcal$;

\item {\bf nilpotent} if $\kappa$ is nilpotent at all points of~$\Mcal$; 

\item {\bf blending} if~$\Mcal$ is oriented, $\kappa$ is regular and, locally near any point, there exist vector fields $\unotbf, \vnotbf$ such that 
\[
\unotbf, \vnotbf \in \ker\bigl((\kappa-\kappa_{n-1})(\kappa-\kappa_n)\bigr),
\qquad \Bigl( \prod_{i=2}^n (\kappa-\kappa_i)\Bigr) [\unotbf,\vnotbf] \neq 0,
\]
where the eigenvalues of~$\kappa$ are ordered so that $\kappa_1\leq\dots\leq\kappa_n$ (as $n$-forms, relative to the orientation of~$\Mcal$);

\item {\bf homogeneous} if, locally near any point, there exists $n$~linearly independent vector fields $\vbf_i$ ($1\leq i\leq n$) satisfying $\Lie_{\vbf_i}\kappa = 0$.

\eei
\noindent  When $\kappa$ is blending, the crush manifold is called a {\bf blend manifold.} Moreover, a {\bf crusher} is a crush manifold $(\Mcal,\kappa)$ that is homogeneous, while a {\bf blender} is a blend manifold $(\Mcal,\kappa)$ that is homogeneous.
\end{definition}

It is interesting to return to the notion of a foliated Lorentzian manifold admitting a regular singularity hypersurface. In view of  \autoref{def:reg-sing}, such a hypersurface is a regular crush manifold. In view of our terminology, the diagonalizability, nilpotency, and blending conditions for regular singularities and for crush manifolds coincide.  On the other hand, \textsl{homogeneity is more subtle} to translate into the language of a \STabLe\  flow enjoying a hierarchy. We refer to~\cite{LeFlochLeFloch-stable-BKL} for the notions of crusher spacetimes and blender spacetimes, in which all scalar variables in the \STabLe\ description are constant in space. 

%-------------------------------------------------------------------------------------------------------------------------------------------

\subsection{Structures on regular singularities}
\label{sec-structures}

\subsubsection{Regular diagonalizable singularity: a robust description.}

Singularities on which the crush tensor $\kappa$ is everywhere diagonalizable, in our terminology, are called ``generalized Kasner singularities'' in the literature on the Einstein equations. We prefer to adopt a geometric terminology that is not specific to general relativity. Importantly, in comparison to our approach, this class of singularities is studied in a \textsl{different frame}, namely a frame chosen to diagonalize~$\kappa$; in this description, all of the (so-called) `symmetry walls' in the terminology of the gravitational billiard are \textsl{absent.} This is not the approach that we advocate. 
 
Instead, for the general class of regular crush tensors, we observe that a diagonalizable matrix is regular (and vice-versa) precisely when its eigenvalues are pairwise distinct. Hence, in our setup, in a locally generic frame we can enforce the condition of \textsl{non-vanishing shears}~$\vS_{j-1}{}^j$ and, consequently, generalized Kasner singularities fit within our framework provided their `Kasner exponents' are \textsl{distinct.}  Furthermore, we emphasize that the standpoint we propose leads us to a more ``robust'' formulation of the Einstein equations. In principle, we can encompass a class of spacetimes in which metric velocities are not initially close to their asymptotic values.

%-------------------------------------------- 

\subsubsection{Regular diagonalizable singularity: eigenspaces and volume forms.}

Let us further consider the case of a regular diagonalizable singularity, namely such that~$\kappa$ is diagonalizable with distinct eigenvalues everywhere. Then the $n$~eigenspaces $\ker(\kappa-\kappa_i)$ define a decomposition of the tangent bundle, namely
\be
T\Mcal = \bigoplus_{1\leq i\leq n} \ker(\kappa-\kappa_i) \qquad \text{(regular diagonalizable singularity),} 
\ee
into preferred directions on the singularity. Each eigenspace (or Kasner direction) is associated with an eigenvalue~$\kappa_i$, which (roughly speaking, cf.~next paragraph) is a Kasner exponent and, in our formulation, is a volume form on the singularity. 

For such a singularity, there is \textsl{no preferred sign and normalization} for the eigenvectors. In fact, the relation between $\kappa_i$~and the usual Kasner exponents, which are scalars summing to~$1$, is slightly subtle and requires further assumptions on spatial derivatives (and the matter content). Kasner exponents are traditionally defined as asymptotic eigenvalues of the extrinsic curvature of a Gaussian (namely, proper time) foliation, multiplied by the proper time to the singularity.
Heuristically, provided spatial derivatives and matter contributions of the Einstein equations can be neglected in the lapse equation, we expect that $\vL\simeq\vL_\dom=-\del_t(H^{-1})$, so that the proper time $\int\vL\,dt$ to the singularity asymptotes to~$H^{-1}$. Kasner exponents are then (asymptotic) eigenvalues of
\be
\Bigl(\int\vL\,dt\Bigr)^{-1} \vK^\sharp
\simeq H^{-1} \vK^\sharp 
\, \to \, 
\frac{\kappa}{\Tr(\kappa)}, \qquad t\to\tmax,
\qquad \text{(heuristically),}
\ee
\textsl{provided} the trace $\Tr(\kappa)$ is non-vanishing. If the trace vanishes, $H^{-1}\vK^\sharp$ may fail to have a limit. 

We point out that, in contrast, our choice of eigenvalues~$\kappa_i$ is a more ``robust'' analogue to the notion of Kasner exponents, without the normalization that they sum to~$1$. On the other hand, the (technical) cost implied by this new standpoint is that, on the singularity, $\kappa_i$ are defined as volume forms (with arbitrary signs) instead of scalar fields. 

%-------------------------------------------- 

\subsubsection{Regular nilpotent singularities: partially framed flag.}

Next, let us consider the other extreme class of regular singularities, that is, singularities whose~$\kappa$ is (everywhere) regular nilpotent. Since nilpotent matrices have no scalar invariants (all eigenvalues $\kappa_i=0$ vanish) there is no preferred volume form on regular nilpotent singularities. The kernels $\Vcal_\kappa^m=\ker\kappa^m$ for $0\leq m\leq n$ define a complete flag of vector bundles in the tangent bundle $T\Mcal$ and, moreover, enjoy an additional structure that was dubbed \textsl{partially framed flag} by Damour and de Buyl~\cite{Damour-de-Buyl}. In our notation, they consider the equivalence class of frames~$\ve$ in which the matrix of $\omega^{-1}\kappa$ (for some reference volume form~$\omega$) takes the canonical form $\ve^{*i}(\omega^{-1}\kappa)\ve_j=\delta^i_{j+1}$. This equivalence class can equally well be described starting from an arbitrary vector $\ve_1\in\Vcal_\kappa^n\setminus\Vcal_\kappa^{n-1}$ by setting $\ve_j = (\omega^{-1}\kappa)^{j-1}\ve_1$ ($1\leq j\leq n$).

%------------------------------------------------------------------------------------------------------------------------------------

\subsubsection{General regular singularity: further structure.}

We observe that a structure analogous to the one pointed out in the nilpotent case exists more broadly on \textsl{any} regular singularity. Indeed, in~\eqref{complete-flag} we have defined a complete flag $\Vcal_\kappa^m$ (for $0\leq m\leq n$), which captures part of the structure of~$\kappa$. However, the flag carries further structure since $\kappa-\kappa_i$ maps $\Vcal_\kappa^{n-i+1}$ to $\Vcal_\kappa^{n-i}$, up to shifting the density weight by~$1$. Hence, for any volume form~$\omega$ we obtain the collection of maps
\be
T\Mcal = \Vcal_\kappa^n \xrightarrow{\;\omega^{-1}(\kappa-\kappa_1)\;}
\Vcal_\kappa^{n-1} \xrightarrow{\;\omega^{-1}(\kappa-\kappa_2)\;}
\dots \xrightarrow{\;\omega^{-1}(\kappa-\kappa_n)\;} \Vcal_\kappa^0 = 0.
\ee
\textsl{Except} in the nilpotent case, we can make this construction \textsl{canonical} by choosing the volume form $\omega=\Tr(\kappa^2)^{1/2}$ ---with a sign fixed in order to match the orientation of~$\vol_g$. It may also be interesting to decompose the tangent bundle completely according to the different eigenvalues of~$\kappa$, with a partially framed flag within each block of repeated eigenvalues.
 
%-------------------------------------------------------------------------------------------------------------------------------------------

\subsection{Canonical structure on nilpotent blending singularities} 
\label{subsec:canonical-frame-blending}

\subsubsection{A canonical construction.} 

We now pay particular attention on the blending nilpotent singularities, since this is the class encompassing Einstein's vacuum equations. We prove that there exists a canonical frame (denoted by~$\canve$) along which $\kappa$ is regular nilpotent everywhere and is such that $[\unotbf,\vnotbf]\not\in\ker\kappa^{n-1}$ for any basis $\unotbf,\vnotbf\in\ker\kappa^2$ (cf.~\autoref{rem:sigman1-indep}, below). Our construction is local in nature and can be applied to each blending point individually (although, for simplicity in the presentation, we assume here that \textsl{all} points are blending).

\begin{theorem}[Canonical frame on a nilpotent blending singularity] 
\label{thm:canonical-frame}
Any nilpotent blend manifold $(\Mcal, \kappa)$ admits a frame $\canve_i$ ($i=1,\dots,n$) such that
\bel{canonical-frame-conditions-nil}
[\canve_{n-1},\canve_n]=\canve_1, \qquad
  \kappa(\canve_n) = 0, \qquad
  \kappa(\canve_i) = \vol_{\canve}\,\canve_{i+1}, \qquad i=1,\dots,n-1, 
\ee
which is referred to as the {\bf canonical frame}. It is unique in spatial dimensions $n=0,3\bmod{4}$.
In spatial dimensions $n=1,2\bmod{4}$ it is unique only up to a choice of orientation, and a change of orientation maps $\canve_i \mapsto (-1)^i\canve_i$ ($i=1,\dots,n$).
\end{theorem}

\begin{proof} We will prove that the equations~\eqref{canonical-frame-conditions-nil} have a unique solution (up to a sign in certain dimensions). The frame is canonically defined, so constructing it locally is sufficient in order to establish that it exists globally.

\medskip

\noindent {\bf 1. Preliminary construction of a reference frame.} We fix a  nilpotent blend manifold $(\Mcal, \kappa)$ and, first of all, we construct a particular reference frame~$\wbf_i$, as follows. We choose a reference volume form denoted by~$\omega$, together with a (locally defined at least) vector field denoted by~$\unotbf$, the latter being chosen in $\ker\kappa^2$ but not in $\ker\kappa$. In other word, $\vnotbf\coloneqq\omega^{-1}\kappa(\unotbf)$ is a nowhere vanishing element of the kernel~$\ker\kappa$ and, in particular, $\unotbf$ and~$\vnotbf$ are linearly independent and their commutator $[\unotbf,\vnotbf]$ is not annihilated by~$\kappa^{n-1}$.

Then we introduce
\bel{wbfm-def}
\wbf_m \coloneqq (\omega^{-1}\kappa)^{m-1} \bigl( [\unotbf,\vnotbf] \bigr), \qquad m=1,\dots,n.
\ee
In view of $\kappa^n=0$ and with the notation of the primary flag (cf.~\autoref{def-primary-flag}), we see that, by definition, $\wbf_m\in \Vcal_\kappa^{n+1-m}$. On the other hand, from our non-integrability assumption we have 
\be
(\omega^{-1}\kappa)^{n-m}\wbf_m = (\omega^{-1}\kappa)^{n-1}([\unotbf,\vnotbf])\neq 0.
\ee
We deduce that $\wbf_m\in \Vcal_\kappa^{n+1-m}\setminus \Vcal_\kappa^{n-m}$ and, consequently, 
\be
\Vcal_\kappa^{n-m} = \Span\bigl\{\wbf_j \bigm| j=m+1,\dots,n \bigr\}, \qquad m=0,\dots,n,
\ee
so that the vectors $\wbf_j$ are linearly independent and define a frame, and hence a (non-degenerate) volume form. We express this volume form as a nowhere-vanishing multiple of~$\omega$, and we also write $\wbf_{n-1}$ and~$\wbf_n$ in the basis $\unotbf,\vnotbf$ of~$\ker\kappa^2$, that is, 
\bel{wbfalphaomega}
\vol_{\wbf} = \gamma \omega, \qquad
\wbf_{n-1} = \alpha \unotbf +\beta \vnotbf, \qquad
\wbf_n = \alpha \vnotbf. 
\ee
Here, $\alpha$ and $\gamma$ are nowhere vanishing since neither $\vol_{\wbf}$ nor $\wbf_n$~nowhere vanish.

\medskip

\noindent {\bf 2. Construction of the canonical frame.} For the frame~$\canve = (\canve_i)$ which we now seek, the form $\vol_{\canve}$~should be a (non-degenerate) volume form, and $\canve_{n-1}$~should belong to~$\ker\kappa^2$, so that, similarly as we did in~\eqref{wbfalphaomega}, we write
\be
\vol_{\canve} = \rho \omega, \qquad
\canve_{n-1} = \lambda \unotbf + \mu \vnotbf,
\ee
with nowhere vanishing scalar fields $\rho$ and~$\lambda$. We claim that these latter functions can be chosen uniquely (up to a sign in some dimensions) to obey the desired conditions~\eqref{canonical-frame-conditions-nil}. In view of these conditions, from the vector $\canve_{n-1}$ and the form~$\vol_{\canve}$ we can recover the whole frame by applying~$\kappa$ successively (together with a commutator). Namely, by combining~\eqref{canonical-frame-conditions-nil} and~\eqref{wbfalphaomega}, we find successively 
\bel{veps-reconstruction}
\canve_n = \vol_{\canve}^{-1} \kappa(\canve_{n-1}) = \rho^{-1} \lambda \vnotbf
\ee
and, next,
\bel{veps-reconstruction-full}
\aligned
\canve_1 & = [\canve_{n-1},\canve_n]
= \rho^{-1} \lambda^2 \wbf_1
- \rho^{-1}\lambda\vnotbf(\lambda) \unotbf
+ \bigl(\lambda \unotbf(\rho^{-1}\lambda) + \mu\vnotbf(\rho^{-1}\lambda) - \rho^{-1}\lambda v(\mu)\bigr) \vnotbf,
\\
\canve_m & = (\rho^{-1}\omega^{-1} \kappa)^{m-1} \canve_1
= \lambda^2 \rho^{-m} \bigl( \wbf_m - \delta_{m=2} \lambda^{-1}\vnotbf(\lambda)\bigr) \vnotbf, \qquad\qquad\qquad m=2,\ldots,n.
\endaligned
\ee
Two expressions for $\canve_{n-1}$ and $\canve_n$ have been obtained, since the last formula holds for all $m\geq 2$. In fact, the two expressions of~$\canve_n$ are both obtained, as $\vol_{\canve}^{-1} \kappa(\canve_{n-1})$, from the two expressions of~$\canve_{n-1}$, so we only need to compare the latter and we require that 
\be
\lambda \unotbf + \mu \vnotbf
= \lambda^2 \rho^{-n+1} \bigl( \wbf_{n-1} - \delta_{n=3} \lambda^{-1}\vnotbf(\lambda) \vnotbf \bigr).
\ee
A decomposition on the basis $\unotbf,\vnotbf$ yields us equations for $\lambda,\mu$ and, in turn, a unique solution ($\lambda\neq 0$)
\bse\label{canonical-frame-eqs}
\be
\lambda = \rho^{n-1} \alpha^{-1}, \qquad
\mu = \rho^{n-1} \alpha^{-2}\beta - \delta_{n=3} \alpha^{-1} \vnotbf(\rho^2 \alpha^{-1}).
\ee

\medskip

\noindent {\bf 3. Canonical volume firm.} To conclude, we observe that the volume factor~$\rho$ is determined by imposing that $\canve_1\wedge\dots\wedge\canve_n=\vol_{\canve}^{-1}$. We express the vectors $\canve_i$ in the basis of vectors~$\wbf_j$. This gives us a triangular matrix, which makes it easy to compute the wedge product. Writing all quantities under consideration in terms of $\rho,\alpha,\gamma$, we arrive at the expression
\be
\canve_1\wedge\dots\wedge\canve_n
= \prod_{1\leq i\leq n} \bigl(\lambda^2 \rho^{-i}\bigr) \vol_{\wbf}^{-1}
= \gamma^{-1} \alpha^{-2n} \rho^{(n-1)(3n-2)/2} \vol_{\canve}^{-1},
\ee
\ese
which must coincide with $\vol_{\canve}^{-1}$. This identity determines~$\rho$ uniquely, up to a sign when the exponent is even, that is, when $n=1,2\bmod{4}$. In these dimensions, by requiring that $\vol_{\canve}$ is positive relative to a given orientation we also determine the sign of~$\rho$, while changing the orientation (i.e.~the sign of~$\rho$) maps $\canve_i \mapsto (-1)^i\canve_i$, thanks to~\eqref{veps-reconstruction-full}.
\end{proof}

%-------------------------------------------- 

\subsubsection{Homogeneous singularities.}

Along a blending singularity hypersurface described by a \STabLe\  flow, the shear and torsion functions $\vS,\vT$ need not be spatially constant. We end our description of structures on regular singularities by considering the class of \textsl{homogeneous} blending singularities. As stated in \autoref{def:chaos-mani}, this purely local criterion requires that $\Lie_{\vbf_i}\kappa=0$ for some frame~$\vbf$ near any point.

\begin{proposition}[Asymptotically constant scalars for homogeneous nilpotent blending singularities]
\label{prop:homog-blending}
A foliated Lorentzian manifold admitting a regular singularity whose crush tensor $\kappa$ is a nilpotent blender (\autoref{def:chaos-mani}) can be described by a \STabLe\  flow exhibiting the hierarchy of a regular singularity (\autoref{definition-regular-sing-flow}) such that, in addition, on the singularity
\bel{equa-constantST} 
\aligned
& \text{the shear scalars~$\vS_i{}^j$ and the torsion scalars~$\vT^i{}_{jk}$}
\\
& \text{all tend to spatially-constant limits.}
\endaligned
\ee
Conversely, given a \STabLe\  flow enjoying the hierarchy of a regular blending singularity (\defref{prop:sing-blending}) such that the property \eqref{equa-constantST}  holds, the foliated Lorentzian manifold described by this flow has a homogeneous blending singularity. 
\end{proposition}

The symmetry group preserving a nilpotent blender crush tensor~$\kappa$ must act freely (hence be at most $n$-dimensional) since $\kappa$ at any given point has no symmetry.  Observe that the homogeneity condition on a blending crush manifold only constrains the \textsl{(limits of the)} frame vectors~$\ve_i$, shear scalars~$\vS_i{}^j$ and torsion scalars~$\vT^i{}_{jk}$, but \textsl{does not constrain} the metric exponents~$\va^i$ and velocities~$\vb^i$.  In \cite{LeFlochLeFloch-stable-BKL} we will further explore the notion of a blender spacetime, which are assumed to be spatially homogeneous ---equivalently, all scalar variables in the \STabLe\ description are functions of time, only.

\begin{proof} {\bf 1.} Contrarily to previous results such as Proposition~\ref{prop:sing-blending}, the translation from the tensorial point of view to the \STabLe\ point of view now can only be done for a reference frame~$\ehat$ that is suitably \textsl{homogeneous.} For this purpose, we use the reference frame $\ehat=\canve$ which is canonically defined  from~$\kappa$ (cf.~\autoref{thm:canonical-frame}), hence is also invariant under $\Lie_{\vbf_i}$ (for $1\leq i\leq n$). In particular, the components of~$\kappa$ in the frame~$\canve$ and the structure coefficients of~$\canve$  are $\Lie_{\vbf_i}$-invariant, namely constant on~$\Mcal$. For the \STabLe\  flow based on the reference frame $\ehat=\canve$, this means that the shear scalars~$\vS_i{}^j$ and the torsion scalars~$\vT^i{}_{jk}$ all tend to spatially-constant limits on the singularity.  Some of these limits are prescribed by the conditions~\eqref{canonical-frame-conditions-nil} (defining the canonical frame):  
\[
\lim_{t\to\tmax} \vS_i{}^j = \delta_i^{j-1}, \qquad 1\leq i<j\leq n;
 \qquad
\qquad
\lim_{t\to\tmax} \vT^i{}_{(n-1)n} = \delta^i_1, \qquad 1\leq i\leq n.
\]

\medskip

\noindent{\bf 2.} Conversely, consider a \STabLe\  flow with a regular singularity that is blending in the sense of \defref{prop:sing-blending}, and assume that the limits (denoted by a superscript~$\infty$) of $\vS,\vT$ on the singularity are constants. We seek vectors $v$ satisfying $\Lcal_{\ve^\infty_i} v = 0$. In components $v=v^k\ve^\infty_k$ this is a collection of (over-determined) differential equations 
\bel{equa--315} 
\ve^\infty_i(v^k)+\sum_{1\leq m\leq n}\vT^{\infty k}{}_{im}v^m=0, \qquad 1\leq i,k\leq n, 
\ee
whose unknowns are some scalar fields~$v^j$ (with $1\leq j\leq n$). These obey the compatibility conditions
\be
\aligned
& \ve^\infty_i(\ve^\infty_j(v^k)) - \ve^\infty_j(\ve^\infty_i(v^k)) - \sum_{1\leq l\leq n} \vT^{\infty l}{}_{ij} \ve^\infty_l(v^k)
\\
&  = \sum_{1\leq l\leq n} \bigl( - \ve^\infty_i(\vT^{\infty k}{}_{jl}v^l) + \ve^\infty_j(\vT^{\infty k}{}_{il}v^l) \bigr)
+ \sum_{1\leq l,m\leq n} \vT^{\infty l}{}_{ij} \vT^{\infty k}{}_{lm} v^m
\\
& = \sum_{1\leq l,m\leq n} \bigl( \vT^{\infty k}{}_{jl} \vT^{\infty l}{}_{im} - \vT^{\infty k}{}_{il} \vT^{\infty l}{}_{jm} + \vT^{\infty k}{}_{lm} \vT^{\infty l}{}_{ij} \bigr) v^m
= 0. 
\endaligned
\ee
Here, we used the Jacobi identity $[\ve^\infty_i,[\ve^\infty_j,\ve^\infty_k]]+[\ve^\infty_j,[\ve^\infty_k,\ve^\infty_i]]+[\ve^\infty_k,[\ve^\infty_i,\ve^\infty_j]]=0$ which provides us with the following identity on derivatives of torsion scalars: 
\bel{Jacobi}
\ve^\infty_{[i} (\vT^{\infty m}{}_{jk]}) = \vT^{\infty m}{}_{p[i} \vT^{\infty p}{}_{jk]}.
\ee
These conditions include no derivatives of~$\vT$ since these scalars are constant.

The equations \eqref{equa--315} can thus be integrated locally near any point $p\in \Mcal$, and we can pick up $n$~solutions $(v_m^k)_{1\leq k\leq n}$ labelled by $1\leq m\leq n$, obtained by integrating from the data~$v^k(p)=\delta^k_m$ ($1\leq k\leq n$) at the point~$p$. The vector fields determined from these components obey
\be
\aligned
\vbf_m 
& \coloneqq \sum_{1\leq k\leq n} v_m^k \ve^\infty_k, \qquad
\hskip3.cm 
\vbf_m(p) = \ve^\infty_m, \qquad \qquad \qquad \qquad \qquad 
&& 1\leq m\leq n,
\\
\Lie_{\ve^\infty_i}(\vbf_m)
& = \sum_{1\leq k\leq n} [\ve^\infty_i, v_m^k \ve^\infty_k]
= \sum_{1\leq k\leq n} \ve^\infty_i(v_m^l) \ve^\infty_l
+ \sum_{1\leq k,l\leq n} \vT^{\infty l}{}_{ik} v_m^k \ve^\infty_l
= 0, \qquad 
&& 1\leq i,m\leq n.
\endaligned
\ee
By anti-symmetry of the Lie derivative, this means that $\Lie_{\vbf_m}$ leaves the frame~$\ve$ invariant. Since the components~$\vS^\infty_i{}^j$ of~$\kappa$ in the basis~$\ve^\infty_i$ are themselves constant we learn that $\Lie_{\vbf_m}\kappa=0$ ($1\leq m\leq n$), namely the blending singularity is homogeneous.
\end{proof}

%====================================================================================

\section{Characterizations and genericity of regular matrices}
\label{sec-charac-singul}

\subsection{Algebraic characterizations}
\label{sec-algebraic}

\subsubsection{Highlights of this section.}

This section provides us with the technical observations that will be required in order to analyze regular singularities. We need properties of regular matrices, their triangular presentation, and their genericity properties which, for the most part, correspond to textbook material. Recall that a crush tensor is a \textsl{real-valued} tensor density and, as discussed near~\eqref{kappa-reality}, its eigenvalues are \textsl{real-valued} volume forms. Our main interest is thus in understanding the class of regular matrices among real matrices with real eigenvalues, while many results in the literature are classically stated in the larger class of complex matrices. 

%-------------------------------------------- 

\subsubsection{Equivalent characterizations of regular matrices.}

We begin with straightforward features of \textsl{regular matrices} understood, by definition, as regular elements of a Lie algebra, namely those whose centralizer (the set of elements that commutes with it) has the minimal dimension. The definition is invariant under similarity, hence gives a notion of regularity for linear endomorphisms (such as $\omega^{-1}\kappa$ for some volume form~$\omega$). The notion is also invariant under rescaling by a non-vanishing factor (hence the choice of~$\omega$ does not affect whether $\omega^{-1}\kappa$ is regular). The proof of the following results is postponed to \autoref{sec-technical}, below. 

\begin{propositiondefinition}\label{prop:regular-matrices}
A (complex-valued) $n\times n$ matrix~$Y$ is {\bf regular} if any of the following equivalent conditions hold.
\bei
\item[(a)] The set of matrices that commute with~$Y$ has dimension~$n$.

\item[(b)] The conjugacy class of~$Y$ has dimension $n^2-n$.

\item[(c)] Blocks of the Jordan normal form of~$Y$ have pairwise distinct eigenvalues.

\item[(d)] The minimal polynomial of~$Y$ has (the maximum possible) degree~$n$.

\item[(e)] The eigenspace $\ker(Y-\lambda)$ has dimension~$1$ for every eigenvalue $\lambda$ of~$Y$.

\eei
 A linear endomorphism $\phi\colon V\to V$ on a finite-dimensional vector space~$V$ is regular if its matrix in any basis is regular.
\end{propositiondefinition}

At this stage, the following two observations are in order. 

\bei 

\item {\it Uniqueness modulo similarity.} Conjugacy classes of regular matrices are in one-to-one correspondence with lists of eigenvalues $\mu_1,\dots,\mu_n$ modulo permutation. Indeed, given two regular matrices with the same list of eigenvalues $\mu_1,\dots,\mu_n$ modulo permutation, their list of eigenvalues $\lambda_a$ with multiplicities~$k_a$ are the same, hence their list of Jordan blocks are the same by characterization (c) in \autoref{prop:regular-matrices}, and the two matrices are similar. The converse is trivial, as there exist regular matrices with any list of eigenvalues (cf.~\eqref{Jordan-normal-form}, below). 

\item {\it Regular diagonalizable matrices.} A diagonalizable matrix~$Y$ is regular if and only if all of its eigenvalues are distinct, as an immediate consequence of the characterization~(c). On the other hand, a regular matrix is diagonalizable if and only if all of its eigenvalues are distinct, as a direct consequence of the Jordan normal decomposition. Instead of a basis that diagonalizes~$Y$, we will often work with a basis in which the matrix is upper-triangular with non-vanishing upper-diagonal entries whose existence is stated below (under much more general circumstances).

\eei 

%-------------------------------------------- 

\subsubsection{Characterization of regular triangular matrices.}

In \autoref{sec:regsing} (and in fact throughout this paper), we worked in a frame in which the crush tensor~$\kappa$ is triangular and its diagonal entries (which are real) are ordered. We relied on a characterization of regularity in this setting, which we are going to now state and investigate \textsl{more generally:} rather than ordering the eigenvalues (which, obviously, requires them to be real), at this stage we only need to require that \underline{equal eigenvalues are collected together along the diagonal.} The proof of the following statement is postponed to \autoref{sec-technical}, below. 

\begin{proposition}[Regular triangular matrices with ordered eigenvalues]
\label{prop:regular-triangular}
Consider an upper-triangular matrix~$Y$ whose diagonal entries are such that repeated entries appear next to each other on the diagonal.  Then, $Y$~is regular if and only if the upper-diagonal entry $Y_{i-1}{}^i\neq 0$ is non-vanishing for each index $2\leq i\leq n$ such that $Y_{i-1}{}^{i-1}=Y_i{}^i$.
\end{proposition}

\begin{remark}
\label{rem:reg-tri-misc}
The upper-diagonal entries that are required to be non-zero by this characterization are precisely those that are equal to~$1$ in the Jordan normal form. The ordering property is crucial: for instance the matrix $\bigl(\begin{smallmatrix}
  1 & 1 & -1\\
  0 & 0 & 1\\
  0 & 0 & 1
\end{smallmatrix}\bigr)$ has non-zero upper-diagonal entries but is not regular since its minimal polynomial is~$x^2-x$.
\end{remark}

%-------------------------------------------- 

\subsubsection{Stable triangular representation of regular matrices.}

We thus identify a generic class of solutions for which the rescaled Weingarten density $\vK^\sharp\vol_g$ tends to a regular limit~$\kappa$. As pointed out after \autoref{prop:regular-matrices}, the singularity tensor density~$\kappa$ is similar to any other regular matrix with the same list of eigenvalues, and in particular to \emph{any triangular matrix} with these eigenvalues and satisfying the non-vanishing conditions of \autoref{prop:regular-triangular}. In a basis where $\kappa$~is triangular, it turns out that off-diagonal components of $\vK^\sharp\vol_g$ decay quickly to their limit, while diagonal components often (but not always) oscillate and their asymptotic behavior is much more involved. The exact characterization of regular triangular matrices in \autoref{prop:regular-triangular} depends on which diagonal entries are equal on the singularity, but because of the oscillations these multiplicities cannot be determined from bounds on the initial data. We thus strengthen the condition to a sufficient (but not necessary) condition that all upper-diagonal components be non-vanishing. To avoid the issue pointed out in \autoref{rem:reg-tri-misc}, we now focus our attention on matrices with real eigenvalues, and we order the eigenvalues. Our analysis leads us to introduce the following notion. 

\begin{definition}
\label{def:stable-triangular}
A {\bf stable triangular representation} of a regular matrix~$Y$ with real eigenvalues is an upper-triangular matrix~$Z$ similar to~$Y$, whose diagonal entries are ordered and whose upper-diagonal entries are all non-vanishing, namely 
\be
Z_1{}^1\geq\dots\geq Z_n{}^n, 
\qquad 
\qquad 
Z_{i-1}{}^i\neq 0, \quad 2\leq i\leq n.
\ee
\end{definition}

%-------------------------------------------------------------------------------------------------------------------------------------------

\subsection{Genericity of regular matrices}
\label{subsec:generic-regular}

\subsubsection{The class of regular matrices.}

One of our interests for regular matrices stems from the fact that regularity is a \textsl{generic condition} for matrices, as we now show. That is, we clarify here in what sense regular matrices are ``more generic'' than diagonalizable matrices with pairwise distinct eigenvalues. Specifically, in \autoref{sec:regsing} we were interested in singularity tensor densities~$\kappa$ which, by construction, have real eigenvalues, so we also explain similar properties when restricted to real matrices with real eigenvalues. While we will not directly use these statements in the present paper, they do help understand that our asymptotic hierarchy and, in a suitable sense, a class of \textsl{generic} singularities. The relevant spaces of matrices with various properties were depicted schematically in \autoref{fig:reg-mat} (on \autopageref{fig:reg-mat}).

\begin{proposition}[Genericity of regular matrices]
\label{prop:gen-reg-mat}
The space of regular complex matrices is a Zariski\footnote{We recall that this topology is generated by complements of algebraic varieties.  It is coarser than the standard topology on~$\CC^{n^2}$, so that the space of regular matrices is also open and dense in the standard topology.} open dense subset of all $n\times n$ complex matrices, and its complement is an algebraic variety of codimension three, at least. The same statements hold for $n\times n$ real matrices: regular matrices form a Zariski open dense subset whose complement has codimension three, at least.
\end{proposition}

\begin{proof} A matrix~$Y$ is regular if and only if its powers $\id,Y,Y^2,\dots,Y^{n-1}$ are linearly independent. These are vectors in the $n^2$ dimensional vector space $M_n(\CC)$ of $n\times n$ matrices, and linear independence is a Zariski-open (hence dense) condition stating that the wedge product of these vectors is non-vanishing. The complement is Zariski closed, namely is a (typically reducible) algebraic variety~$V$. Our task is to show that its codimension is at least~$3$, namely the dimension is at most $n^2-3$. Once this is done for complex matrices, we immediately deduce the same bound for real matrices, as follows. The complex algebraic variety~$V$ is defined by polynomials with real (in fact integer) coefficients, and on general grounds its set~$V_{\RR}$ of real points (namely of non-regular real matrices) is a finite union of manifolds of real dimension $\dim_{\CC}V$ and lower (cf.~the arguments in~\autoref{remark-standard}, below). We can thus focus our attention on the complex setting.

Any \textsl{non-regular} matrix is conjugate to some Jordan normal form~\eqref{Jordan-normal-form} with repeated eigenvalues and, up to permuting the blocks,  we can assume that the first two blocks have the same eigenvalue $\lambda_1=\lambda_2$ so that only $p-1\leq n-1$ eigenvalues remain. The space of these (non-regular) Jordan normal forms is a union over ordered partitions
$n=n_1+\dots+n_p$ (denoted by~$\vec{n}$) of affine subspaces $\Jcal_{\vec{n}}$ of dimension $p-1\leq n-1$, where $\Jcal_{\vec{n}}$ consists of all block-diagonal matrices of the form~\eqref{Jordan-normal-form} with blocks of sizes $n_1,n_2,\dots,n_p$ and with $\lambda_1=\lambda_2$, parametrized by $(\lambda_2,\dots,\lambda_p)\in\CC^{p-1}$. Consider next the algebraic maps ($GL(n,\CC)$ being the group of invertible matrices)
\[
\varphi_{\vec{n}}\colon \Jcal_{\vec{n}} \times GL(n,\CC) \to M_n(\CC),
\qquad (J,P) \mapsto P J P^{-1},
\]
whose image $\im\varphi_{\vec{n}}$ consists of non-regular matrices similar to a matrix in~$\Jcal_{\vec{n}}$. The space of non-regular matrices coincide with the union (over all $\vec{n}$) of all these images so the question boils down to proving that the dimension of each $\im\varphi_{\vec{n}}$ is at most $n^2-3$. For this purpose we consider the tangent space to $\im\varphi_{\vec{n}}$ at a point $\varphi_{\vec{n}}(J,P)$, which is the image of the differential $d\varphi_{\vec{n}}$ at the point $(J,P)$,
\[
d\varphi_{\vec{n}} \colon \Jcal_{\vec{n}} \times M_n(\CC) \to M_n(\CC) , \qquad
(\delta_J,\delta_P) \mapsto P \bigl( [P^{-1} \delta_P, J] + \delta_J \bigr) P^{-1}.
\]
The kernel of this linear map contains at least all pairs $(\delta_J,\delta_P)=(0,PM)$ with $M$ an element of the commutant of~$J$.  We have seen, in the proof of the (a)$\iff$(c) equivalence in \autoref{prop:regular-matrices}, that this commutant has dimension at least $n+2$ for a non-regular~$J$, so the kernel of $d\varphi_{\vec{n}}$ has dimension at least $n+2$. We deduce, as wanted, that
\[
\dim(\im\varphi_{\vec{n}}) = \dim(\im(d\varphi_{\vec{n}}))
\leq \dim(\Jcal_{\vec{n}}\times M_n(\CC)) -(n+2)
= n-1+n^2-(n+2) = n^2-3. \qedhere
\] 
\end{proof}

\begin{proposition}[Genericity of regular matrices with given eigenvalues]
Given a collection of (possibly repeated) eigenvalues $\mu_1,\dots,\mu_n$, the space of {\rm regular} matrices having these eigenvalues (with given multiplicities) is an open dense subset of all $n\times n$ matrices having these eigenvalues (with given multiplicities).
\end{proposition}

\begin{proof} The fact that this intersection is open (for the Zariski or standard topology) inside the algebraic variety of matrices with these eigenvalues is an immediate topological consequence of \autoref{prop:gen-reg-mat}.  There remains to prove that it is dense.  Consider any matrix~$Y$ with eigenvalues $\mu_1,\dots,\mu_n$, and its Jordan normal form~$J$ given in~\eqref{Jordan-normal-form}.  For all sufficiently small $\eps\neq 0$, consider the matrix $J+\eps N$, where $N$ is the (nilpotent) matrix with entries $N_i^j=\delta_i^{j-1}$, $1\leq i,j\leq n$. This matrix is regular by an observation made after Proposition~\ref{prop:regular-matrices} and tends to $J$ as $\eps\to 0$.  Thus $J$ is in the closure of the space of regular matrices with these eigenvalues, and the similar matrix~$Y$ also is.
\end{proof}

\begin{remark}
\label{remark-standard}
Let us check that, in the proof of~\autoref{prop:gen-reg-mat} the set~$V_{\RR}$ of real points is a finite union of manifolds of real dimension $\dim_{\CC}V$ and lower. The argument is standard. Decompose $V$ into its singular locus, which is lower-dimensional and can be treated by an induction on dimension, and its smooth locus.  For any smooth point $Y\in V$ that happens to be real, the tangent space of~$V$ near~$Y$ is defined by linear equations with real coefficients, whose complex and real solutions have the same (complex vs. real) dimension.  Thus, $Y$~is a smooth point of~$V_{\RR}$ and the real dimension of~$V_{\RR}$ at~$Y$ coincides with the complex dimension of~$V$ at~$Y$.  The singular locus leads to lower-dimensional manifolds.  It can be the case that none of the smooth points of~$V$ are real, in which case the inequality $\dim_{\RR}V_{\RR}\leq\dim_{\CC}V$ is strict. 
\end{remark}

%-------------------------------------------- 

\subsubsection{Regular matrices with a real spectrum.}

The following result shows that, as illustrated in \autoref{fig:reg-mat} (on \autopageref{fig:reg-mat}), diagonalizable matrices with $n$~distinct real eigenvalues are dense among all matrices with a real spectrum. Observe, however, that the complement has codimension~$1$, since it is characterized as the zeros of a single polynomial, namely the discriminant of the characteristic polynomial of the matrix. In contrast, \autoref{prop:gen-reg-mat} shows that the complement of the set of regular matrices has codimension~$3$ (at least). This gives a precise sense in which regular matrices are ``more generic'' than diagonalizable matrices with distinct eigenvalues.

\begin{proposition}[Matrices with a real spectrum]
\label{prop-real-spectr} 
Among $n\times n$ matrices with real coefficients, the set of matrices whose eigenvalues are all real is the closure of the set of diagonalizable matrices with $n$~distinct real eigenvalues (which is an open set).
\end{proposition}

\begin{proof} The characteristic polynomial depends polynomially on coefficients of a matrix, so the map $\chi\colon A\mapsto \det(x-A)\in\RR[x]$ is polynomial (hence continuous). Polynomials with $n$ distinct real roots form an open subset of $\RR[x]$, so the pre-image under~$\chi$, namely the set of diagonalizable matrices with distinct real eigenvalues, is open.  We now show successively that its closure is contained in, and contains, the set of matrices with real eigenvalues.

Consider a sequence of matrices $Y_k$, $k=0,1,\dots$, each with $n$~distinct real eigenvalues, such that $Y_k\to Y$ as $k\to+\infty$.  By continuity, the characteristic polynomials $\chi(Y_k)$
converge to~$\chi(Y)$.  Because roots of a polynomial depend continuously (in the quotient topology on~$\CC^n$ modulo permutations) on its coefficients, the roots (modulo permutations) of~$\chi(Y_k)$ tends to those of~$\chi(Y)$, hence $\chi(Y)$ has real roots, namely the limit~$Y$ has real eigenvalues.

Conversely, for any matrix~$Y$ with real eigenvalues we consider its Jordan normal form $Y=PJP^{-1}$, with $J$ a triangular and block-diagonal matrix and $P$ an invertible matrix.  Then the matrices
\[
Y_k \coloneqq P \biggl(J + \frac{1}{k}\diag(1,2,\dots,n)\biggr) \, P^{-1}, 
\qquad k=1,2,\dots,
\]
have real eigenvalues that are distinct (for all sufficiently large~$k$), and they tend to~$Y$.
\end{proof}

%-------------------------------------------------------------------------------------------------------------------------------------------

\subsection{Technical arguments}
\label{sec-technical}

\begin{proof}[Proof of \autoref{prop:regular-matrices}]
(a)$\iff$(b). The commutator with~$Y$ defines a linear map $\varphi_Y\colon A\mapsto[Y,A]$ from the (Lie algebra of) $n\times n$ matrices to the tangent space (at~$Y$) of the conjugacy class of~$Y$. Thus, the codimension of the conjugacy class is equal to the dimension of the kernel of~$\varphi_Y$, namely the dimension of the centralizer.  This concludes the proof of equivalence.

For the rest of this proof we consider the Jordan normal form of~$Y$, namely a block-diagonal matrix~$J$ similar to~$Y$ whose blocks have the form 
\bel{Jordan-normal-form}
J =\begin{pmatrix}
J^{(1)} & 0 & \cdots & 0\\
0 & J^{(2)} & \ddots & \vdots\\[-1ex]
\vdots & \ddots & \ddots & 0\\
0 & \cdots & 0 & J^{(p)}
\end{pmatrix}, \qquad
J^{(a)} =\begin{pmatrix}
\lambda_a & 1 & 0 & \dotstriangle{0}\\
0 & \lambda_a & \ddots & 0\\[-1ex]
\vdots & \ddots & \ddots & 1\\
0 & \cdots & 0 & \lambda_a
\end{pmatrix},
\ee
where we denote by $n_a$ and~$\lambda_a$ ($1\leq a\leq p$) the size and (repeated) eigenvalue of these blocks, respectively. 

\vskip.3cm

(a)$\iff$(c). Let us decompose any matrix~$A$ in blocks $A^{(ab)}$ of size $n_a\times n_b$ according to the same block decomposition as~\eqref{Jordan-normal-form}, that is, 
\[
A =\begin{pmatrix}
A^{(11)} & A^{(12)} & \cdots & A^{(1p)}\\[-1ex]
\vdots & \vdots &  & \vdots\\
A^{(p1)} & A^{(p2)} & \cdots & A^{(pp)}
\end{pmatrix}.
\]
The commutation condition $[A,Y]=0$ is equivalent to $A^{(ab)} J^{(b)} = J^{(a)} A^{(ab)}$ for $1\leq a,b\leq p$. For $a=b$ this states that $A^{(aa)}$ is in the centralizer of the Jordan block~$J^{(a)}$, which is known to consist of polynomials in~$J^{(a)}$, and thus describes a vector space of dimension~$n_a$. For $a\neq b$, this Sylvester equation on~$A^{(ab)}$ has non-zero solutions if and only if $J^{(a)}$ and~$J^{(b)}$ have an eigenvalue in common, namely $\lambda_a=\lambda_b$. Altogether, the centralizer of~$Y$ has dimension $\sum_a n_a=n$ if all Jordan blocks have distinct eigenvalues, and at least $n+2$ if any pair $\lambda_a,\lambda_b$ are equal, since  the Sylvester equations both for $A^{(ab)}$ and for~$A^{(ba)}$ then have solutions.

\vskip.3cm

(c)$\iff$(d). The minimal polynomial of $J^{(a)}$ is $(x-\lambda_a)^{n_a}$. As a block-diagonal matrix, the minimal polynomial of~$J$ is the least common multiple of these factors, which has the maximal degree~$n$ if and only if all $(x-\lambda_a)^{n_a}$ are co-prime, namely all $\lambda_a$~are distinct.

\vskip.3cm

(c)$\iff$(e). The kernel of $J^{(a)}-\lambda_a$ has dimension~$1$.  If all $\lambda_a$ are distinct then all other blocks $J^{(b)}-\lambda_a$, $b\neq a$, are invertible since they have $\lambda_b-\lambda_a\neq 0$ on the diagonal, so altogether $Y-\lambda_a$ has a one-dimensional kernel.  In contrast, if $\lambda_a=\lambda_b$ for some $a\neq b$, then $\ker(Y-\lambda_a)$ includes both the non-trivial kernel of $J^{(a)}-\lambda_a$ and that of $J^{(b)}-\lambda_a$ (or rather, their images under the obvious inclusion maps), hence its dimension is greater than~$1$.
\end{proof}

%-----------------------------------------------

\begin{proof}[Proof of \autoref{prop:regular-triangular}] 
We denote $\mu_i\coloneqq Y_i{}^i$. Assume first that $Y_{k-1}{}^k=0$ for some $2\leq k\leq n$ such that $\mu_{k-1}=\mu_k$. The matrix $Y-\mu_k$ is triangular with vanishing entries in positions $(k-1,k-1)$, $(k-1,k)$ and $(k,k)$. As a result, it maps any vector $v=(v_1,\dots,v_k,0,\dots,0)$ to a vector with components
\[
\bigl((Y-\mu_k) v\bigr)_i = -\mu_k v_i + \sum_{1\leq j\leq n} Y_i^j v_j = -\mu_k v_i + \sum_{i\leq j\leq k} Y_i^j v_j,
\]
which vanishes for $i>k-2$ because of our assumption on~$Y_{k-1}{}^k$.  For such vectors~$v$, the equation $(Y-\mu_k)v=0$ consists of $k-2$ linear conditions on the $k$~components of~$v$, hence has at least a $2$-dimensional set of solutions: the kernel $\ker(Y-\mu_k)$ has dimension at least~$2$ so $Y$~is not regular.

Assume next that upper-diagonal entries $Y_{i-1}{}^i\neq 0$ whenever $\mu_{i-1}=\mu_i$, and consider the eigenvector equation $(Y-\lambda)v=0$ for some eigenvalue~$\lambda$ of~$Y$. Denote by $\mu_p,\mu_{p+1},\dots,\mu_q$ ($1\leq p\leq q\leq n$) the diagonal entries equal to~$\lambda$ (which are consecutive by assumption). The coefficient of $v_i$ in $((Y-\lambda)v)_i$ is $\mu_i-\lambda$, so for indices $i\in\{1,\dots,n\}\setminus\{p,\dots,q\}$ such that $\mu_i\neq\lambda$, the eigenvector equation fixes~$v_i$ as a linear combination of $v_{i+1},\dots,v_n$. In particular, a trivial backward induction shows that $v_i=0$ for $i>q$, while components~$v_i$ for $i<p$ are expressed as linear combinations of $v_p,\dots,v_q$. For indices $p\leq i\leq q$ (such that $\mu_i=\lambda$), the equation reads
\[
0=
\bigl((Y-\lambda) v\bigr)_i = \sum_{i+1\leq j\leq n} Y_i{}^j v_j, \qquad
p\leq i\leq q.
\]
For $i<q$ we have $Y_i{}^{i+1}\neq 0$ (since $\mu_i=\mu_{i+1}=\lambda$) so this equation expresses~$v_{i+1}$ as a linear combination of $v_{i+2},\dots,v_q$ (and the vanishing components $v_{q+1},\dots,v_n$). In particular, the $i=q$ equation is trivial (it only involves the vanishing components $v_{q+1},\dots,v_n$), the $i=q-1$ equation states $v_q=0$, and by a trivial backward induction we get that $v_{p+1},\dots,v_q$ vanish. The only remaining degree of freedom is~$v_p$, which can be chosen arbitrarily, and which then determines $v_1,\dots,v_{p-1}$. In other words the kernel $\ker(Y-\lambda)$ is one-dimensional, for any eigenvalue~$\lambda$, so that $Y$~is regular.
\end{proof}

%====================================================================================

\section{Leading asymptotics for flows of positive-definite matrices}
\label{sec:proof-flow-sym}

\subsection{Main statement and strategy of proof} 
\label{sec-main-prop}

\subsubsection{A class of flows of matrices.}

This section is devoted to the study of flows of positive-definite matrices whose logarithmic time derivative tends to a regular matrix, and our main statement establishes that one particular entry is asymptotically the largest. In this present discussion, it is convenient to denote\footnote{The connection between $t$ and $\tau$ will be described in \eqref{equa-tversustau}.} by $\tau$ our time variable. We thus consider a general flow of symmetric and positive-definite matrices $X=X(\tau)$ whose logarithmic derivative
\bel{Ydef}
Y \coloneqq (\del_\tau X)X^{-1}
\ee
has a regular triangular limit (cf.~\autoref{def:stable-triangular}). \textsl{Based solely on the existence of a regular limit,} we derive a remarkable (partial) hierarchy, namely the component $X_{11}>0$ dominates the other components. We introduce an initial time denoted by $\tau_0$ and, for convenience and without loss of generality, we assume that 
\be
\tau_0 \geq 1.
\ee
In the present section, it is more convenient to denote our time variable by $t$ (rather than $\tau$ in previous sections) for a reason that will become clear in \eqref{eq510}, below. Observe that the smallness assumption \eqref{equa-hypo-eps} below can be guaranteed, for instance, by taking $\eps(\tau)$ to be (fixed, small and) independent of $\tau$; more generally, it can be chosen to be a sufficiently slowly decreasing function. As we will see, it is important that the function $\eps=\eps(\tau)$ should not decay too rapidly, 

%-------------------------------------------- 

\begin{theorem}[Leading asymptotics for a flow of matrices]
\label{thm:rrflow}
Consider a regular upper triangular matrix $Y^\infty$ whose diagonal entries $y_i\coloneqq Y^\infty_i{}^i$ enjoy the 
\bel{equa-ordering--} 
\textbf{ordering property:} \quad y_{i-1}\geq y_i \quad (i=2, \ldots, n). 
\ee
Denote by~$\theta$ the minimum difference between distinct eigenvalues, that is, 
\bel{equa-two-conditions-0}
\theta \coloneqq \min_{i,y_{i-1}\neq y_i} (y_{i-1}-y_i) > 0.
\ee
Let $\eps^\infty \in (0,1]$ be small constant depending upon $Y^\infty$ and $\theta$. Let $\eps: [\tau_0, +\infty) \mapsto \eps(\tau) \in (0,\eps^\infty]$ be a slowly monotonically non-increasing function (decaying possibly, but not necessarily, to zero) in the sense that
\bel{equa-hypo-eps}    
0 \leq - \del_\tau\log\eps(\tau) 
\leq \theta. 
\ee 
Under these conditions, for any flow $[\tau_0,+\infty)\ni\tau\mapsto X(\tau)$ of $r\times r$ symmetric and positive-definite matrices such that $Y=(\del_\tau X)X^{-1}$ tends to $Y^\infty$ and, more precisely,  
\bel{equa-condo1}
\aligned
&
\max_{1\leq i,j\leq r} \, \bigl|Y_i{}^j(\tau) -Y^\infty_i{}^j\bigr| \leq \eps(\tau) \, | Y^\infty|, 
\qquad
 \tau \in [\tau_0, +\infty), 
\endaligned
\ee 
the component~$X_{11}$ is {\bf asymptotically dominant} in the sense that (for all $1\leq i,j\leq r$)
\bel{equa-pas-optimal} 
\aligned
\Bigl| {X_{ij}(\tau) \over X_{11}(\tau)} - \delta_1^i \delta_1^j \Bigr|
& \lesssim \eps(\tau)^{1/(2r+2)}, 
\qquad\quad 
\\
\bigl| \log X_{11}(\tau) - y_1 \tau
\bigr|
&\lesssim \bigl|\log X_{11}(\tau_0) - y_1 \tau_0\bigr|
+ \log{\eps(\tau) \over \eps(\tau_0)}
+ \int_{\tau_0}^\tau \eps(\tau)^{M_1} \, d\tau,  
\endaligned
\ee 
in which the implied constants in $\lesssim$ depend upon $Y^\infty$ and $\theta$. 
\end{theorem}

Some remarks are in order. 

\bei 

\item In the second relation in \eqref{equa-pas-optimal}, for the upper bound on to tend to zero faster then $\tau$, one should not saturate the bound~\eqref{equa-hypo-eps}  but choose the function $(1/\tau)\log \eps(\tau)$ to approach zero. 

\item For convenience, we have stated here a result  concerning only the dominant component of the flow since this is the statement what we will need in the rest of this paper; however, it is possible to proceed by induction and derive a full hierarchy for the matrix flow under consideration, as we will do later on for tensorial flows. 

\item The exponents arising in \eqref{equa-pas-optimal} are not optimal and our proof should provide slightly better exponents, but we will pursue that here since this is not required for the forthcoming applications of \autoref{thm:rrflow}.  

\item   The regularity of $Y^\infty$ implies (by \autoref{prop:regular-triangular}) that $Y^\infty_{i-1}{}^i\neq 0$ whenever $y_{i-1}=y_i$. In order to derive bounds that are uniform in~$Y^\infty$ (namely in $\kappah$ in our application to tensorial flows), it is convenient to impose a non-zero lower bound on all of the coefficients $|Y^\infty_{i-1}{}^i|$ regardless of the specific properties of eigenvalues of~$Y^\infty$.

\eei

%----------------------------------------------------------------------

\subsubsection{Application to the study of tensorial flows.}

In the next two sections, \autoref{thm:rrflow} will be applied to the metric of a tensorial flow in a suitably defined frame in the vicinity of a regular singularity. Indeed, in \autoref{sec-preuve-prop55} we will give a proof of~\autoref{thm:reg-sing-equiv} which connects our two definitions of regular singularities. We will take $X=X(\tau)$ to be the matrix flow of scalar products $g(\vbf_i,\vbf_j)$ for some time-dependent vectors~$\vbf_i$, and the matrix $Y=Y(\tau)$ will then be related to the rescaled Weingarten density, and studied under the assumption that it tends to a regular triangular matrix in a suitable frame. 

%-------------------------------------------- 

\subsubsection{Strategy of proof.}

We prove \autoref{thm:rrflow} by induction on the dimension~$r$ (the case $r=1$ being trivial), based on technical observations stated first in several lemmas. 

\bei 

\item The preliminary statements in~Lemmas~\ref{lem:Xch-bounds-symmetry} and~\ref{lem:p0-dominates} tell us, roughly speaking, that (at any fixed time) \textsl{one of the diagonal entries}~$X_{pp}$ dominates all of the others.
 Importantly, in both Lemma~\ref{lem:Xch-bounds-symmetry} and~\ref{lem:p0-dominates} we will allow for a slightly more general class of $Y^\infty$ and we work under the 
\bel{equa-partial-order} 
\textbf{partial ordering property:} \quad y_i=y_j \text{ (for some } i < j) \text{ implies } y_i=y_{i+1}=\dots=y_j.
\ee 
In this context, we rewrite \eqref{equa-two-conditions-0} as 
\bel{equa-two-conditions-0-rewrite}
\theta \coloneqq \min_{i, j / y_i \neq y_j} |y_{i}-y_j | > 0. 
\ee
Moreover, in Lemmas~\ref{lem:Xch-bounds-symmetry}, we proceed by analyzing the flow at a {\sl fixed time} $\tau_1 \geq \tau_0$, to better distinguish features that rely on a tensorial flow from those that are true for the geometry on a given time slice.

\item Then, by assuming next the ordering property \eqref{equa-ordering--}, the question then boils down to proving that $p=1$. Under the assumptions in \autoref{thm:rrflow} this is done in \autoref{lem:dominant-projection}, below, which states that projecting out the $p$-th direction gives us a matrix denoted by~$\Xnew$ to which the induction hypothesis applies. The $\tau\to+\infty$ asymptotics of $\log \Xnew{}_{11}$ and $\log X_{pp}$ can be compatible {\sl only if $p=1$.} 

\eei

More precisely, we proceed under the conditions \eqref{equa-two-conditions-0}--\eqref{equa-condo1} and, in addition to the (sufficiently small) function~$\eps=\eps(\tau)\in (0,1)$, it is convenient to also fix positive constants $M_0,M_1$ obeying
\bel{equa-constantsM} 
0 < 2^r M_0 \leq M_1 = \frac{1}{2r+2}. 
\ee
Here, $M_0,M_1$ will be used as exponents of~$\eps$ and will give ourselves some ``wiggle room'' in the estimates. In the following we use the symbolic notation $F = \Ocal_Y(1) G$ whenever $|F| \lesssim C \, G$ for a constant $C>0$ depending only on the sup-norm of $Y(\tau)$ for $\tau \in [\tau_0, +\infty)$. On the other hand, when the constant also depend upon $\theta$ (actually, $\theta$ should remain bounded away from zero when $Y^\infty$ is varied) we write $F = \Ocal_{Y, \theta}(1) \, G$.

%----------------------------------------------------------
 
 \subsubsection{Technical lemmas.}
 
We now single out one diagonal element $X_{pp}$, as follows. We emphasize that the upper bound $\eps^{M_0+M_1(i+j-2p)}$ in~\eqref{equa-577} below is small in the case $p=1$ (which is the case of main interest, eventually) but may be large in the case $p>1$, which is possible at this stage of the discussion.

\begin{lemma}[Controlling all entries except top-of-block ones]
\label{lem:Xch-bounds-symmetry}
Fix a time $\tau_1 \geq \tau_0$, together with a regular upper triangular matrix $Y^\infty$ satisfying the partial ordering property \eqref{equa-partial-order}. Consider the matrices $X(\tau_1)$ and $Y(\tau_1) = (\del_\tau X(\tau_1) X(\tau_1)^{-1}$ obeying the condition \eqref{equa-condo1} at $\tau_1$ for some $\eps(\tau_1) \in (0,1]$, that is, 
\bel{equa-condo1-tau1}
\max_{1\leq i,j\leq r} \, \bigl|Y_i{}^j(\tau_1) -Y^\infty_i{}^j\bigr| \leq \eps(\tau_1)  \, | Y^\infty|.  
\ee 
Then the component $X_{pp}$ achieving the maximum in\footnote{Recall that $X$ is symmetric and positive-definite, hence $|X_{ij}|^2 \leq X_{ii} \, X_{jj}$.} 
\bel{equa-577}
X_{pp}(\tau_1) 
= \max_{1\leq i\leq r} \eps(\tau_1)^{M_1(-2i+2p))} X_{ii}(\tau_1) 
= \max_{1\leq i,j\leq r} \eps(\tau_1)^{M_1(-i-j+2p)} | X_{ij}(\tau_1)  |, 
\ee
dominate all entries except `top-of-block entries', in the sense that  
\bel{equa--513b}
{| X_{ij}(\tau_1)| \over X_{pp}(\tau_1)} 
= \Ocal_Y(1) \, \eps(\tau_1)^{M_0+M_1(i+j-2p)}
\qquad   
\text{when either $i\neq j$, or $i=j\geq 2$ with $y_{i-1}=y_i$.} 
\ee 
\end{lemma}

For instance, for a regular nilpotent~$Y^\infty$ (implying $y_1=\dots=y_r=0$), $X_{11}$ is the largest component.

\begin{lemma}[Dominant matrix element]
\label{lem:p0-dominates}
Let $Y^\infty$ be a regular upper triangular matrix satisfying the partial ordering property \eqref{equa-partial-order}. 
Consider an $r\times r$ matrix flow~$\tau \mapsto X(\tau)$ obeying the conditions~\eqref{equa-two-conditions-0}--\eqref{equa-condo1}. Then there exists $p\in\{1,\dots,n\}$ satisfying 
\bel{equa-513} 
\text{$p=1$ \, or \, $y_{p-1} \neq y_p$,}
\ee
such that for all times $\tau   \in [\tau_0,+\infty)$
\bel{equa-conclure} 
{| X_{ij}(\tau)| \over X_{pp}(\tau)}
= 
\Ocal_{Y, \theta}(1) \,  \eps(\tau)^{M_0+M_1(i+j-2p)}
\qquad \qquad
(i,j)\neq (p,p), 
\ee 
and 
\be
\log X_{pp}(\tau) - y_p \tau 
= \log X_{pp}(\tau_0) - y_p \tau_0 
- 2 p_\eps M_1\log{\eps(\tau) \over \eps(\tau_0)}
+ \Ocal_{Y, \theta}(1) \,  \int_{\tau_0}^\tau \eps(\tau')^{M_1} \, d\tau'.
\ee 
\end{lemma}

A consequence of \autoref{lem:Xch-bounds-symmetry} is that the largest entry $X^\eps_{p_\eps p_\eps}=\gamma_\eps$, defined in~\eqref{Xch-pdef}, below, also obeys
\bel{p1dp1dp}
p_\eps = 1 \quad \text{or} \quad y_{p_\eps-1} \neq y_{p_\eps}.
\ee
Consequently, for a (regular) nilpotent~$Y^\infty$ we find $y_1=\dots=y_r=0$ and we simply obtain $\gamma_\eps=X^\eps_{11}$.  The conditions in~\autoref{lem:Xch-bounds-symmetry} then show that all other components are asymptotically negligible compared to~$X^\eps_{11}$ and this essentially completes the proof of \autoref{lem:p0-dominates} in the nilpotent case. The general proof (which is the purpose of the rest of this section) is more involved. We will also need the following projection argument. 

%--------------------------------------------------------------

\begin{lemma}[Dominant projection mapping]
\label{lem:dominant-projection}
Let $Y^\infty$ be a regular upper triangular matrix satisfying the partial ordering property \eqref{equa-partial-order}. Fix a time $\tau_1 \geq \tau_0$, and consider matrices $X(\tau_1)$ and $Y(\tau_1) = (\del_\tau X(\tau_1) X(\tau_1)^{-1}$ obeying the condition \eqref{equa-condo1-tau1} for some $\eps(\tau_1) \in (0,1]$. Let $p\in\{1,\dots,n\}$ obeying the conditions \eqref{equa-513}-\eqref{equa-conclure}. Then the projected components
\bel{equa-proj-matrix} 
\Xnew{}_{ij}(\tau_1) = X_{ij}(\tau_1) - X_{ip}(\tau_1) {X_{jp}(\tau_1) \over X_{pp}(\tau_1)}, 
\qquad i,j \in \big\{1,\dots,p-1,p+1,\dots,r \big\},
\ee
define an $(r-1)\times(r-1)$ matrix $\Xnew(\tau_1)$ satisfying the analogue of \eqref{equa-condo1-tau1}, namely 
\bel{equa-condo1-tau1-smaller}
\max_{1\leq i,j\leq r} \, \bigl|Y_i{}^j(\tau_1) - \Ynew^\infty{} _i{}^j\bigr| 
= \Ocal_{Y, \theta}(1) \, \eps(\tau_1) \, | \Ynew^\infty|. 
\ee  
Here, the diagonal elements of the limit $\Ynew^\infty$
are a subset of those of~$Y^\infty$ and, more precisely, 
\be
\aligned
\Ynew^\infty{}_i{}^i & = y_i, 
\qquad 
&& i\neq p,
\\ 
\Ynew^\infty{}_{i-1}{}^i & =Y^\infty_{i-1}{}^i, 
\qquad 
&& i=2,\dots,p-1,p+2,\ldots,r.
\endaligned
\ee 
Here, the implied constants in $\lesssim$ depend on $Y^\infty$ and $\theta$. 
\end{lemma}

The proofs of the above three lemmas are given in Sections~\ref{sec:proof-p0-dominates-00} to~\ref{sec:proof-dominant-projection}, respectively. 

%-------------------------------------------- 

\subsubsection{Proof of \autoref{thm:rrflow}.}

Once we establish the results above, provided all the assumptions in \autoref{thm:rrflow} hold the index $p$~in these propositions is \textsl{automatically known to be $p=1$.} Indeed, in short, the uniform bound on $X_{11}/X_{pp}$ in \autoref{lem:p0-dominates} can only be compatible with the $\tau\to+\infty$ limit $X_{pp}/X_{11}\to \delta_1^p$ of \autoref{thm:rrflow} if that limit is non-vanishing, namely $p=1$. In turn, the statements in Lemmas~\ref{lem:Xch-bounds-symmetry} to~\ref{lem:dominant-projection} simplify correspondingly. 

Indeed, we proceed by induction on $r\geq 2$. The base case $r=1$ is trivial. Let us assume that \autoref{thm:rrflow} holds for $(r-1)\times(r-1)$ matrices so that, in particular, it can be applied to the projection matrix~$\Xnew$ defined in~\autoref{lem:dominant-projection}. Let us first obtain a contradiction if $p\geq 2$. Namely, thanks to~\autoref{lem:p0-dominates} we know the asymptotics of~$X_{pp}$ while, by the induction hypothesis, we know the asymptotics of the top-left component of~$\Xnew$ ---which for $p\geq 2$ is~$\Xnew{}_{11}$. Hence, we find 
\[
\aligned
\log X_{pp} - y_p \tau 
& = \Ocal_Y(1) \,  \tau \, \eps(\tau)^{M_1}, 
\\ 
\log \Xnew{}_{11} - y_1 \tau 
& = \Ocal_Y(1) \, \tau \, \eps(\tau)^{1/(2r+2)}. 
\endaligned
\] 
Since $y_{p-1}>y_p$ as stated in \autoref{lem:p0-dominates}, we have $y_p<y_{p-1}\leq y_1$, hence $\Xnew{}_{11}/X_{pp} \simeq e^{(y_1 - y_p) \tau}$ grow exponentially to infinity. This contradicts the fact that 
\[
\Xnew{}_{11}/X_{pp}=X_{11}/X_{pp}-X_{1p}^2/X_{pp}^2\leq X_{11}/X_{pp} 
\leq \Ocal_Y(1)\eps^{M_0+M_1(2-2r)}
\leq \Ocal_Y(1)\eps^{M_0} e^{2 \theta (r-1)M_1 \tau},
\]
thanks to~\autoref{lem:p0-dominates}, is already known to grow at a slower rate in time  \textsl{provided} $\theta$ is sufficiently small so that $2 \theta (r-1)M_1< y_1 - y_p$. We deduce that $p=1$. Since now $p=1$, \autoref{lem:p0-dominates} tells us that $|X_{ij}|/X_{11}= \Ocal_Y(1)\eps^{M_0+M_1(i+j-2)} \leq \Ocal_Y(1)\eps^{1/(2r+2)}$ for all $(i,j)\neq(1,1)$. This concludes the proof of~\autoref{thm:rrflow}.

%-------------------------------------------------------------------------------------------------------------------------------------------

\subsection{Controlling all entries except top-of-block ones}
\label{sec:proof-p0-dominates-00}

\subsubsection{Largest entry of a suitably rescaled matrix.}

This section provides a proof of \autoref{lem:Xch-bounds-symmetry}. We start from the inequality \eqref{equa-condo1} which controls the smallness of $\bigl|Y_i{}^j(\tau_1) - Y^\infty_i{}^j\bigr|$.  To begin with, we slightly modify the matrix~$X(\tau_1)$ by rescaling the underlying basis vectors, that is, we introduce\footnote{This is only done for technical reasons in the proof in order to give us some ``room'' in our estimates.} 
 the matrix $X^\eps(\tau_1)$ with components 
\bel{A--2}
X^\eps_{jk}(\tau_1) \coloneqq \eps(\tau_1)^{-M_1(j+k)} X_{jk}(\tau_1), \qquad 1\leq j,k\leq r.
\ee  
Since $X^\eps(\tau_1)  = D^\eps(\tau_1)  X(\tau_1)  D^\eps(\tau_1) $ for a suitable invertible diagonal matrix~$D^\eps$, we see that $X^\eps(\tau_1)$ is symmetric and positive-definite just like~$X(\tau_1)$ and, for instance, we still have $|X^\eps_{ij}(\tau_1) |^2\leq X^\eps_{ii}(\tau_1) X^\eps_{jj}(\tau_1)$. We denote the maximum entry (which must lie on the diagonal) by
\bse\label{Xch-pdef}
\be 
\gamma_\eps(\tau_1) \coloneqq \max_{1\leq i\leq r} X^\eps_{ii}(\tau_1)
 = \max_{1\leq i,j\leq r} \bigl| X^\eps_{ij}(\tau_1) \bigr|.
\ee
This maximum is reached for some time-dependent index (or several ones in which case we select the smallest index, and we thus introduce $p_\eps=p_\eps(\tau)\in\{1,\dots,r\}$ by
\bel{A1-def-p} 
p_\eps(\tau_1) \coloneqq \min\bigl\{ i \bigm| X^\eps_{ii}(\tau_1) = \gamma_\eps(\tau_1) \bigr\}. 
\ee
\ese

%-------------------------------------------- 

\subsubsection{Properties based on symmetry.}

For simplicity in the notation, we do not specific the time $\tau_1$ in the following argument. First of all, we use the symmetry of $YX=\del_\tau X$ and, specifically, we consider the identity between the $jk$ and $kj$ entries:
\[
0 = \sum_{1\leq i\leq r} \bigl(Y_j{}^i X_{ik} - Y_k{}^i X_{ij}\bigr), \qquad 1\leq j,k\leq r.
\]
Splitting $Y=Y^\infty+(Y-Y^\infty)$ and bounding the components of $Y-Y^\infty$ by~$\eps$ (thanks to \eqref{equa-condo1}) gives us 
\bel{YX-symm-expanded}
\sum_{1\leq i\leq r} \eps^{(i+k)M_1} Y^\infty_j{}^i X^\eps_{ik} - \sum_{1\leq i\leq r} \eps^{(i+j)M_1} Y^\infty_k{}^i X^\eps_{ij}
= \Ocal_Y(1) \eps^{1+\min(j,k)M_1} \gamma_\eps.
\ee
Since $Y^\infty$~is triangular, both sums above reduce to $i\geq j$ and $i\geq k$, respectively, and the smallest power of~$\eps$ is $\eps^{(j+k)M_1}$.  Dividing out by this power and recalling that the diagonal elements of $Y^\infty$ are denoted by $y_j$, we find
\be 
(y_j-y_k) \, X^\eps_{jk} 
=  \Ocal_Y(1) \bigl(\eps^{M_1} + \eps^{1-\max(j,k)M_1} \bigr) \, \gamma_\eps. 
\ee
This shows ($M_1$ having been chosen to positive and sufficiently small for our purpose) that a component $X^\eps_{jk}$ is small (in comparison to the largest component of size $\gamma_\eps$) whenever $y_j$ and $y_k$ are \textsl{distinct.} In other words, the matrix $X^\eps$~is close to being a \textsl{block-diagonal} matrix since its entry $X^\eps_{jk}=X^\eps_{kj}$ can be close to the largest entry only when $y_j=y_k$. We state our conclusion as follows.

\begin{claim}[Almost block-diagonal structure]
\label{lem:Xch-block-property}
For all $1\leq j,k\leq r$, one has 
\[
X^\eps_{jk} = \Ocal_Y(1) \eps^{M_1} \max_{1\leq l,m\leq r} | X^\eps_{lm}|
\quad \text{ when } y_j \neq y_k.
\]
\end{claim}

%--------------------------------------------------------------------

Next, we return to the identity~\eqref{YX-symm-expanded}, specifically in the case where $j,k$ belong to the \textsl{same block,} namely when $y_j=y_k$. Then the first terms in each sum of \eqref{YX-symm-expanded} cancel out, and the leading power is now~$\eps^{(j+k+1)M_1}$.  Dividing out~\eqref{YX-symm-expanded} and bounding almost all terms coarsely give us the relation 
\bel{YXch-block}
Y^\infty_j{}^{j+1} X^\eps_{(j+1)k} - Y^\infty_k{}^{k+1} X^\eps_{(k+1)j}
= \Ocal_Y(1) \eps^{M_1}\gamma_\eps  
\quad \text{ when } y_j = y_k,
\ee
with the convention $X^\eps_{(r+1)i}=0$ (corresponding to the fact that for $j=r$ or $k=r$ one of the sums in~\eqref{YX-symm-expanded} then is actually empty). More precisely, let us consider a \textsl{maximal} block of repeated eigenvalues $y_l=y_{l+1}=\dots=y_m$ for $1\leq l<m\leq r$ so that, in particular, either $m=r$ or $y_{m+1} \neq y_m$. Let us show by a (backward) induction on~$k$ that
\bel{Xch-block-bound}
X^\eps_{kk} = \Ocal_Y(1) \eps^{M_1/2^{m-k}} \, \gamma_\eps, 
\qquad l+1\leq k\leq m.
\ee

To this end, we apply~\eqref{YXch-block} with $j=k-1$ and solve for~$X^\eps_{kk}$ using that $Y^\infty_{k-1}{}^k$ is non-vanishing (since $k-1$ and~$k$ belong to the same block while $Y^\infty$ is regular):
\bel{equa-510-X} 
X^\eps_{kk}
= (Y^\infty_{k-1}{}^k)^{-1} \Bigl( Y^\infty_k{}^{k+1} X^\eps_{(k+1)(k-1)} 
+  \Ocal_Y(1) \eps^{M_1}\gamma_\eps \Bigr).
\ee
To begin the induction (for $k=m$), this expression has the desired scaling since $X^\eps_{(m+1)(m-1)}$ corresponds to $y_{m-1}\neq y_{m+1}$, hence is 
$\Ocal_Y(1) \eps^{M_1}\gamma_\eps$ by our block-diagonal property in~\autoref{lem:Xch-block-property}. On the other hand, in the induction step (for $l+1\leq k\leq m-1$) the main term in the right-hand side of~\eqref{equa-510-X} enjoys the inequality 
\[
|X^\eps_{(k-1)(k+1)}| 
\leq \bigl(X^\eps_{(k-1)(k-1)} X^\eps_{(k+1)(k+1)}\bigr)^{1/2} 
= \gamma_\eps^{1/2} \Ocal_Y(1) \bigl(\eps^{M_1/2^{m-k-1}}\gamma_\eps\bigr)^{1/2} 
=  \Ocal_Y(1) \eps^{M_1/2^{m-k}}\gamma_\eps, 
\]
where we applied a coarse bound of $X^\eps_{(k-1)(k-1)}$ together with the bound on $X^\eps_{(k+1)(k+1)}$ coming from the induction hypothesis. In view of ~\eqref{equa-510-X}, this establishes~\eqref{Xch-block-bound}. 

Consequently, bounding $|X^\eps_{lk}|^2\leq \gamma_\eps X^\eps_{kk}$ for $l+1\leq k\leq m$ and combining this later conclusion with~\autoref{lem:Xch-block-property}, we altogether obtain bounds on all entries $X^\eps_{ij}$, \textsl{except} the ``top-of-block'' diagonal entries~$X^\eps_{ll}$, namely those with $l=1$ or $y_{l-1}>y_l$.  In summary, weakening the bounds to some lower-bound exponent $M_0\leq M_1/2^r$ gives us ($1\leq j,k\leq r$) 
\[
X^\eps_{ij} = \Ocal_Y(1) \eps^{M_0}\gamma_\eps \quad \text{ except `top-of-block entries'} 
\]
and, more explicitly, this bound holds if $i\neq j$, and it also holds if $i=j\geq 2$ and $y_{i-1}=y_i$. Recalling that all the statements in the above arguments hold at the fixed time $\tau_1$ and translating back the conclusion established for the rescaled matrix $X^\eps$  in terms of the original matrix $X$, this leads us to the statement in~\autoref{lem:Xch-bounds-symmetry}. 

%------------------------------------------------------------------------------------------------------------------------------------- 

\subsection{Dominant matrix element}
\label{sec:proof-p0-dominates}

\subsubsection{Consequence of the flow evolution for the maximal index.} 

We now give a proof of \autoref{lem:p0-dominates}. In the argument above, we have exhausted the useful bounds that can be extracted from the symmetry of~$YX$, and it is time to move on to the differential equation $\del_\tau X=YX$ itself. We claim that the diagonal entry~$X^\eps_{p_\eps p_\eps}$ that is dominant at some time (cf.~the notation~\eqref{Xch-pdef}) {remains dominant} for some interval of time afterwards.
We find it convenient to use the notation  $k \preceq l$ when the indices satisfy $y_k \leq y_l$, and the equivalent notation $l \succeq k$ is also used. 

\begin{claim}[One-sided persistence of the maximal index]
\label{lem:Xch-ineq-keep}
Under the assumptions in \autoref{lem:p0-dominates}, for any time $T\in [\tau_0, +\infty)$ there exists $\delta>0$ so that 
\[
\max_{k \preceq p_\eps(T)} X^\eps_{kk}(\tau) = X^\eps_{p_\eps(T)p_\eps(T)}(\tau), 
\qquad
\tau\in[T,T+\delta), 
\]
in which the maximum is taken over indices $k \preceq p_\eps(T)$, that is, by definition, indices satisfying $y_k \leq y_{p_\eps(T)}$. 
\end{claim}

\begin{proof} {\bf 1.} We need to be somewhat careful about the time variables $T$ and~$\tau$ and, in order to avoid confusion, we define $q=p_\eps(T)\in\{1,\dots,r\}$, which is thus an index that does not vary with the ``main'' time variable~$\tau$. We also fix an index $k \preceq q$ and wish to show that the inequality $X^\eps_{kk}\leq X^\eps_{qq}$ holds in a future neighborhood of~$T$. The inequality holds at~$T$ by definition of $q=p_\eps(T)$.

If the \textsl{strict} inequality $X^\eps_{kk}<X^\eps_{qq}$ holds at~$T$ then obviously by continuity it holds in a neighborhood of~$T$ as desired. We thus only need to consider the \textsl{equality} case, namely let us assume 
\bel{equaA1-XX} 
X^\eps_{kk} = X^\eps_{qq} = \gamma_\eps 
\qquad \text{ at the time } \tau=T.
\ee
In view of the bound \eqref{equa--513b} in \autoref{lem:Xch-bounds-symmetry} (which we derived from symmetry), all diagonal terms $X_{ii}$ except top-of-black indices ones are ``small'', and this equality can only hold for top-of-black indices, namely only if   
$k=1$ or if $y_{k-1} \neq y_k$. Consequently, in view of partial ordering assumption and our condition $y_k \leq y_{p_\eps(T)}$, we deduce the strict inequality $y_k-y_q<0$. 

\vskip.15cm

{\bf 2.} Next, our main observation is that the $\tau$~derivative of $\log(X^\eps_{kk}/X^\eps_{qq})$ at~$T$ is close to $y_k-y_q<0$, hence is negative:
\bel{equa-remains-smaller} 
\text{ $X^\eps_{kk}$ remains smaller than~$X^\eps_{qq}$ on an interval $(T,T+\delta)$.}
\ee
To see this, we derive the evolution equation satisfied by a diagonal entry~$X^\eps_{jj}$: 
\bel{Xchjj-evol}
\aligned
\del_\tau(\log X^\eps_{jj})
& = - 2 j M_1 \del_\tau \log\eps + \sum_{1\leq i\leq r} Y_j{}^i (X_{ij}/X_{jj})
\\
& = - 2 j M_1 \del_\tau \log\eps + y_j + \sum_{j+1\leq i\leq r} \eps^{(i-j)M_1} Y^\infty_j{}^i X^\eps_{ij}/X^\eps_{jj}
+ \sum_{1\leq i\leq r} \Ocal_Y(1) \eps^{1+M_1(i-j)} X^\eps_{ij}/X^\eps_{jj}
\\
& = - 2 j M_1 \del_\tau \log\eps + y_j + \Ocal_Y(1) \eps^{M_1} (\gamma_\eps / X^\eps_{jj})^{1/2} ,
\endaligned
\ee
where we split $Y=Y^\infty+(Y-Y^\infty)$ and then used $|X^\eps_{ij}/X^\eps_{jj}|\leq (X^\eps_{ii}/X^\eps_{jj})^{1/2}$. Subtracting the equation with $j=q$ from the one with $j=k$, and using the equality condition~\eqref{equaA1-XX} in order to simplify the term~$\Ocal_Y(1) \eps^{M_1} (\gamma_\eps / X^\eps_{jj})^{1/2}$, we arrive at 
\bel{equa--531} 
\del_\tau\log(X^\eps_{kk}/X^\eps_{qq})
= y_k - y_q + 2 (k-q) M_1 |\del_\tau \log\eps| + \Ocal_Y(1) \eps^{M_1}
 \qquad \text{ at the time } \tau = T.
\ee
The bounds $|\del_\tau\log\eps|\leq \theta \leq y_q-y_k$ and $2(k-q)M_1\leq 2(r-1)M_1<1$ imply that \eqref{equa--531} is negative for sufficiently small~$\eps \leq \eps^\infty$. As stated earlier, $\eps^\infty$ may depend upon $Y^\infty$ and $\theta$. 
Hence, on some time interval $(T,T+\delta)$ the function $\log(X^\eps_{kk}/X^\eps_{qq})$ is less than its value at~$T$, which is zero (again thanks to \eqref{equaA1-XX}). We have thus derived~\eqref{equa-remains-smaller}. 
\end{proof}

From \autoref{lem:Xch-ineq-keep} we then deduce that the ``maximal index'' can only jump {\sl toward an index $k$ with a larger speed $y_k$.}

\begin{claim}[The ``maximal index'' is asymptotically constant] 
\label{cor:Xch-p-decreases}
Under the assumptions in \autoref{lem:p0-dominates}, the index $p_\eps$ defined in \eqref{Xch-pdef} is constant for all sufficiently late times.
\end{claim}

\begin{proof} \autoref{lem:Xch-ineq-keep} shows that, at any time $\tau\in[T,T+\delta)$, the maximum of~$X^\eps_{kk}$ over $1\leq k\leq r$ is the same as the maximum over $k \succeq p_\eps(T)$. 
Thus, the index $p_\eps(\tau)$ of the first largest entry of~$X^\eps$ cannot be greater than~$p_\eps(T)$ for the ordering $\preceq$. This establishes that $p_\eps$ is a \textsl{monotonically decreasing} function of time {\bf 
for the ordering relation $\preceq$.}
Hence, $p_\eps$~must then have a limit and be equal to it in a neighborhood of infinity.
\end{proof}

%-------------------------------------------- 

\subsubsection{Estimate of all of the components.}

Now that we know that $p_\eps$ is constant for all sufficiently late times, we return to the evolution equation \eqref{Xchjj-evol} and obtain the following result, allows us to complete the proof of~\autoref{lem:p0-dominates}. 

\begin{claim}[Estimates on all entries of $X^\eps$]
\label{lem:Xch-entries}
Under the assumptions in \autoref{lem:p0-dominates}, there exists $T_\eps\in [\tau_0, +\infty)$ such that $p_\eps$ is constant on $[T_\eps,+\infty)$ and the component $X^\eps_{p_\eps p_\eps}$ dominates all of the other components in the sense that 
\[
X^\eps_{jk} (\tau)/ \gamma_\eps(\tau) = \delta_j^{p_\eps} \delta_k^{p_\eps} + \Ocal_Y(1) \eps^{M_0} , \qquad \tau \in [T_\eps,+\infty), \qquad 1\leq j,k\leq r.
\]
\end{claim} 

\begin{proof} The estimate in \autoref{lem:Xch-bounds-symmetry} (all except `top-of-block') provides us with the desired property except for the diagonal entries $j=k$ with $y_{k-1} \neq y_k$ (or $j=k=1$). To study the latter we distinguish between two cases. 

\vskip.3cm

{\bf 1.} Among these diagonal entries~$X^\eps_{kk}$ we first treat the case of `small speeds', corresponding to $y_{p_\eps} > y_k$. We shall prove a uniform bound on the ratio
\be
f = (X^\eps_{kk})^{1/2} \gamma_\eps^{-1/2} \eps^{-M_1}.
\ee
Based on~\eqref{Xchjj-evol}, we have (taking into account that $\gamma_\eps=X^\eps_{p_\eps p_\eps}$ with $p_\eps$~constant)
\bel{equa-533}
\aligned
\del_\tau\log f
& = \frac{y_k - y_{p_\eps}}{2} + (1+k-p_\eps) M_1 |\del_\tau\log\eps| + \aleph_1 \eps^{M_1} + \aleph_2 \eps^{M_1} \gamma_\eps^{1/2} (X^\eps_{kk})^{-1/2}
\\
& \leq - \theta M_1 + \aleph_1 \eps^{M_1} + \aleph_2 / f ,
\endaligned
\ee
where $\aleph_1=\Ocal_Y(1)$ and $\aleph_2=\Ocal_Y(1)$ and we used that $y_{p_\eps}-y_k\geq \theta$ and $(1+k-p_\eps)M_1\leq (1/2) -M_1$ and $|\del_\tau\log\eps|\leq\theta$.
This bound can be integrated to obtain
\be
f(\tau)
\leq
f(\tau_0) \, e^{-\int_{\tau_0}^\tau (\theta  M_1 - \aleph_1 \eps^{M_1})d\tau'}
+ \int_{\tau_0}^\tau \aleph_2 \, e^{-\int_{\tau'}^\tau (\theta M_1 - \aleph_1 \eps^{M_1})d\tau''} d\tau'.
\ee
Since $\aleph_1=\Ocal_Y(1)$ has a uniform bound depending only on~$Y^\infty$, one has $\aleph_1 \eps^{M_1}\leq \theta M_1/2$ provided $\eps(\tau_0)$ was chosen to be sufficiently small.
Thus, we find 
\be
f(\tau)
\leq \frac{\sup_{[\tau_0,\tau]} \aleph_2}{\theta M_1/2}
+ f(\tau_0) \, e^{-(\tau-\tau_0) \theta M_1/2}, 
\ee
namely $f(\tau)
\leq \Ocal_Y(1) + f(\tau_0) \, e^{-(\tau-\tau_0) \theta M_1/2}$
and 
\bel{equa-key-size-epsilon}
X^\eps_{kk} 
\leq \gamma_\eps \eps^{2M_1} \Bigl( \Ocal_Y(1) + f(\tau_0) \, e^{-(\tau-\tau_0) \theta M_1/2} \Bigr).
\ee
We conclude that $X^\eps_{kk}=\Ocal_Y(1)\eps^{2M_1} \gamma_\eps$, since  $\abs{\log \eps(\tau)} \lesssim \theta \, \tau$ thanks to our assumption \eqref{equa-hypo-eps}.

%--------------------------------------- 

\vskip.15cm

{\bf 2.} Next, we treat the case of `large speeds', corresponding to $y_k > y_{p_\eps}$  
in view  of~\eqref{p1dp1dp}. Here, the idea is to put a lower bound on $X^\eps_{kk}/\gamma_\eps \in [0, 1]$ that diverges unless the ratio remains small for all times, which is precisely what we want to prove. We use the same equation
\eqref{equa-533} 
as in the previous case. and, with some constants $C_1, C_2$ (still to be chosen), we compute 
\bel{Xch-sqrt-diffeq}
\aligned
& \del_\tau\biggl(\exp\bigl((- \theta M_1 + C_1\eps^{M_1})\tau\bigr) \, \bigl(f - 2 C_2\bigr)\biggr)
\\
& \geq \exp\bigl((-\theta M_1+C_1\eps^{M_1})\tau\bigr) \, \biggl(
(\aleph_1 + C_1) \eps^{M_1} f
+ \aleph_2 \eps^{M_1}
+ 2 (\theta M_1 + C_1\eps^{M_1}) C_2\eps^{M_1}
\\
& \hskip5.cm 
+ M_1 \eps^{M_1} \bigl( - f C_1 \tau + 2 C_2\eps^{M_1} C_1 + 2 C_2 \tau\bigr) |\del_\tau\log\eps|
\biggr)
\\
& \geq \exp\bigl((- \theta M_1 + C_1\eps^{M_1})\tau\bigr) \, \biggl(
(\aleph_1 + C_1) \eps^{M_1} f
+ \aleph_2 \eps^{M_1}
+2 \bigl(\theta M_1-C_1\eps^{M_1}\bigr) C_2\eps^{M_1}
\biggr).
\endaligned
\ee 
Then we pick up some sufficiently large (and $\eps$-independent) $C_1,C_2>0$ in order to ensure
\be
C_1 > - \aleph_1 , \qquad 
\theta M_1 - 2C_1\eps^{M_1} > \theta M_1/2, 
\qquad 
\aleph_2 < C_2 \theta M_1/2.
\ee 
Indeed, we first guarantee the first inequality by taking $C_1$ sufficiently large. Then for all sufficiently large times, $\eps$ is small enough so that the second inequality holds.  Finally we pick up a sufficiently large $C_2$ in order to have the third inequality. 

We have the following alternative. If the function $f - 2 C_2$ is negative for all times, then we have
$f \leq 2 C_2$ which is the desired bound on the ratio $(X^\eps_{kk})/ \gamma_\eps \leq (2 \, C_2)^2\eps^{-2 M_1}$. Otherwise, if $f - 2 C_2$ remains positive from a time $\tau_1 \geq \tau_0$, then the right-hand side of \eqref{Xch-sqrt-diffeq} is negative and 
we deduce a lower bound for a constant $C_3>0$ depending on the initial conditions: 
\be
f (\tau) - 2 C_2 \geq  \exp\bigl((\theta M_1 - C_1\eps^{M_1})(\tau-\tau_1) \bigr) \, (f (\tau_1) - 2 C_2 )>0, 
\ee 
in which the right-hand side tends to infinity. But this second case is impossible since $X^\eps_{kk} / \gamma_\eps \leq 1$. 
We conclude that $X^\eps_{kk}=\Ocal_Y(1)\eps^{2M_1} \gamma_\eps$ and this completes the proof of~\autoref{lem:Xch-entries}. 
\end{proof}
 
%---------------------------------------- 

\subsubsection{Completing the argument.} 

We place ourselves at sufficiently late times so that $p_\eps(\tau)$ is constant (independent of $\eps$ and $\tau)$, still denoted by $p_\eps$. The evolution equation of this largest entry $X^\eps_{p_\eps p_\eps}=\gamma_\eps$, based on the evolution equation~\eqref{Xchjj-evol} simplifies and fixes its asymptotics as $\tau\to+\infty$: 
\bel{equa-concl-p}
\del_\tau(\log\gamma_\eps) = y_{p_\eps} - 2 p_\eps M_1 \del_\tau \log\eps  + \Ocal_Y(1)\eps^{M_1}, 
\qquad
\ee
The maxima $\gamma_\eps$ and $\gamma_{\eps'}$ for different values of~$\eps$ are within a (constant in time) factor $(\eps/\eps')^{\pm 2rM_1}$ of each other, hence they share the same asymptotic exponential bounds as $\tau\to+\infty$. These asymptotic behaviors are only compatible if $y_{p_\eps}-y_{p_{\eps'}}= \Ocal_Y(1)\eps^{M_1}+ \Ocal_Y(1)\eps'^{M_1}$, which for $\eps,\eps'>0$ sufficiently small imposes that $y_{p_\eps}=y_{p_{\eps'}}$. Since $p_\eps$ and $p_{\eps'}$ are top-of-block indices in the sense of~\eqref{p1dp1dp}, and they are in the same block (namely, $y_{p_\eps}=y_{p_{\eps'}}$), they must be equal. It remains to summarize what we found for $X^\eps$ together with the result of \autoref{lem:Xch-entries} and express these results in terms of the original matrix flow~$X$ (after ``undoing'' \eqref{A--2} and taking exponential factors in $\eps$ into account), we conclude that both conditions in \autoref{lem:p0-dominates} hold.

%-------------------------------------------------------------------------------------------------------------------------------------------

\subsection{Dominant projection mapping} 
\label{sec:proof-dominant-projection}

\subsubsection{Precise bounds on all entries.}

This section provides a proof of \autoref{lem:dominant-projection}, and we begin with a preliminary result that refines some bounds of \autoref{lem:p0-dominates} on ratios~$X_{ij}/X_{pp}$. Throughout a time $\tau_1$ is fixed and we do not need the flow structure. 

\begin{claim}\label{lem:XijXpp-limit}
For $1\leq i\leq r$ and $p\leq j\leq r$, the ratio $X_{ij}/X_{pp}$ remains close to a finite limit $Z_i^\infty$ in the sense that 
\bel{equa-claim43} 
 X_{ij}/X_{pp} = Z_i^\infty + \Ocal_{Y, \theta}(1) \, \eps^{\min(M_0, 1-2rM_1)}, 
\ee
and, moreover, $Z^\infty$ is determined from $Y^\infty$ and $Z_i^\infty$ vanishes if $j\geq p+1$.
\end{claim}

\begin{proof}
For $i+j\geq 2p$ with $(i,j)\neq (p,p)$, \autoref{lem:p0-dominates} implies that, at sufficiently late times,  the ratio obeys
\[
X_{ij} / X_{pp} = \Ocal_Y(1) \eps^{M_0+M_1(i+j-2p)}. 
\]
In this range we simply take $Z_i = 0$ and we do have \eqref{equa-claim43}. Incidentally, this completes the proof for $p=1$, so we henceforth assume that $p\geq 2$ (in which case we also know that $y_{p-1}>y_p$).

For the remaining components, we proceed by a backward induction on $i+j<2p$ (with the restriction $j\geq p$ throughout), namely we prove the statement for a pair $(i,j)$ with $1\leq i\leq r$, $p\leq j\leq r$, assuming that the statement holds for any pair $(i',j')$ with $i'+j'>i+j$. Let us write the symmetry of $YX$, and specifically the equality of the $ij$ and $ji$ components, divided by~$X_{pp}$.  We split $Y=Y^\infty+ \Ocal_Y(1)\eps$ and easily bound the $\Ocal_Y(1)\eps$ part, and use triangularity of~$Y^\infty$ to get
\[
0 = (y_i-y_j) \frac{X_{ij}}{X_{pp}}
+ \sum_{i+1\leq k\leq r} Y^\infty_i{}^k \frac{X_{kj}}{X_{pp}}
- \sum_{j+1\leq k\leq r} Y^\infty_j{}^k \frac{X_{ki}}{X_{pp}} + \Ocal_Y(1)\eps^{1-2rM_1}.
\]
The conditions $i+j<2p$ and $j\geq p$ imply that $i<2p-j\leq p\leq j$, hence $(y_i-y_j) \neq 0$. 
Observe that the imply constants now depend upon $1/\theta$ since we need to divide by $|y_i-y_j| \geq \theta$. 
The equation we found can thus be solved for~$X_{ij}/X_{pp}$ and this allows us to define $Z_i^\infty$. By the induction hypothesis, all terms in the remaining sums are already close to certain constants (which vanish unless $j=p$). We deduce that $X_{ij}/X_{pp}$ is close to a cconstructed limit $Z_i^\infty$. 
\end{proof}

%-------------------------------------------- 

\subsubsection{Projected matrix and logarithmic derivative.}

As mentioned earlier, our argument apply at any fixed time~$\tau_1$. 
We seek to prove that the projection~$\Xnew$ (cf.~\eqref{equa-proj-matrix}) of the matrix~$X$ is symmetric, positive-definite, and is such that $(\del_\tau \Xnew)^{-1}\Xnew$ 
is close to a regular triangular $(r-1)\times (r-1)$ matrix whose diagonal entries are $y_1,\dots,y_{p-1},y_{p+1},\dots,y_r$.

\vskip.15cm

{\bf 1.} The matrix~$\Xnew$ is defined as $PXP^T$ where $P$~is the $(r-1)\times r$ projector matrix of rank~$r-1$,
\be
\Xnew \coloneqq PXP^T, \qquad
P \coloneqq\begin{pmatrix}
  \id_{p-1} & \nu & 0\\
  0 & \xi & \id_{r-p}
\end{pmatrix},
\qquad
\aligned
\nu_i & = - X_{ip} / X_{pp}, \quad 1\leq i\leq p-1,\\
\xi_i & = - X_{ip} / X_{pp}, \quad p+1\leq i\leq r.
\endaligned
\ee
We find it most convenient to label rows of~$P$ by indices $1\leq i\leq r$ with $i\neq p$, and likewise label rows and columns of~$\Xnew$ by $i=1,\dots,p-1,p+1,\dots,r$. We compute the $i,j\neq p$ entry using $P_i{}^k=\delta_i{}^k - \delta_p^k X_{ip} / X_{pp}$:
\[
\Xnew{}_{ij}
= (P X P^T)_{ij}
= \sum_{1\leq k,l\leq r} P_i{}^k X_{kl} P_j{}^l
= \sum_{1\leq k,l\leq r} \Bigl(\delta_i{}^k - \delta_p^k \frac{X_{ip}}{X_{pp}}\Bigr) X_{kl} \Bigl(\delta_j{}^l - \delta_p^l \frac{X_{jp}}{X_{pp}}\Bigr)
= X_{ij} - \frac{X_{ip} X_{pj}}{X_{pp}}.
\]
Since $P$~has full rank $r-1$ and $X$ is positive definite, the symmetric matrix $\Xnew=PX P^T$ is positive definite too.

\vskip.15cm

{\bf 2.} Next, we determine the matrix $(\del_\tau \Xnew)\Xnew{}^{-1}$. For this, we begin with a preliminary calculation using $\del_\tau X=YX$: for $1\leq i,j\leq r$ with $j\neq p$,
\[
\del_\tau X_{ij} - \bigl(\del_\tau X_{ip}\bigr) X_{pj} / X_{pp}
= \sum_{1\leq k\leq r} Y_i{}^k X_{kj}
- \sum_{1\leq k\leq r} Y_i{}^k X_{kp} X_{pj} / X_{pp}
= \sum_{k\neq p} Y_i{}^k \Xnew{}_{kj}.
\]
This lets us work out components of $\del_\tau \Xnew$, and of the matrix $\Ynew=(\del_\tau \Xnew)\Xnew{}^{-1}$: for $1\leq i,j\leq r$ with $i,j\neq p$,
\be
\aligned
\del_\tau \Xnew{}_{ij}
& = \bigl( \del_\tau X_{ij} - (\del_\tau X_{ip}) X_{pj} /  X_{pp} \bigr)
- \bigl( \del_\tau X_{pj} - (\del_\tau X_{pp}) X_{pj} /  X_{pp} \bigr) X_{ip} /  X_{pp}
\\
&
= \sum_{k\neq p} \bigl( Y_i{}^k - Y_p{}^k X_{ip} /  X_{pp} \bigr) \Xnew{}_{kj},
\endaligned
\ee
while 
\be
\Ynew{}_i{}^k = Y_i{}^k - Y_p{}^k X_{ip} /  X_{pp}.
\ee

%-------------------------------------------- 

\subsubsection{Completing the proof of \autoref{lem:dominant-projection}.}

In order to conclude the proof, we show that the projected matrices are close to the above matrices. 

\vskip.15cm

{\bf 1.}  
In the expression of~$\Ynew$, we split $Y=Y^\infty+ \Ocal_Y(1)\eps$ and use the coarse bounds of \autoref{lem:p0-dominates} to obtain
\bel{AikYinfty}
\Ynew{}_i{}^k = Y^\infty_i{}^k - Y^\infty_p{}^k X_{ip} /  X_{pp} + \Ocal_Y(1)\eps^{M_1}, \qquad
1\leq i,k\leq r, \quad i,k\neq p.
\ee
We have seen (cf.~\autoref{lem:XijXpp-limit}) that the ratios $X_{ip}/X_{pp}$ remain close to well-defined reference matrices determined from the matrix $Y^\infty$. Hence, $\Ynew$~also remain close to~$\Ynew^\infty$.

The limit of the second term vanishes unless $i\leq p\leq k$. Indeed, for $i>p$ one has $X_{ip}/X_{pp}\to 0$, while for $k<p$ one has $Y^\infty_p{}^k=0$. Therefore, $\Ynew^\infty$~is upper-triangular. Its diagonal component does not receive any contribution from the second term (for $i\neq p$), hence
\be
\Ynew^\infty{}_i{}^i = Y^\infty_i{}^i = y_i, \qquad 1\leq i\leq r, \quad i\neq p.
\ee
In particular these components $y_1,\dots,y_{p-1},y_{p+1},\dots,y_r$ are partial ordered.
 
 \vskip.15cm

{\bf 2.}  Next, we turn to upper-diagonal components. Observe that since row/column indices of~$\Ynew^\infty$ do not take the value~$p$, the upper-diagonal components are $\Ynew^\infty{}_{i-1}{}^i$ for $2\leq i\leq p-1$ and $p+2\leq i\leq r$, but also $\Ynew^\infty{}_{p-1}{}^{p+1}$. For the first type of upper-diagonal component, the second term in~\eqref{AikYinfty} would only contribute if $i-1\leq p\leq i$, which is impossible since neither $i$ nor $i-1$ can be equal to~$p$.  Thus, we find 
\bel{Ainftyim1i}
\Ynew^\infty{}_{i-1}{}^i = Y^\infty_{i-1}{}^i, \qquad i = 2,\dots,p-1,p+2,\dots,r,
\ee
as stated in the lemma.  In contrast, $\Ynew^\infty{}_{p-1}{}^{p+1}$ can receive a non-trivial contribution, which we will not need to determine.

We must finally check that $\Ynew^\infty{}$~is regular, namely (by the criterion of \autoref{prop:regular-triangular}) whenever consecutive diagonal entries~$\Ynew^\infty{}_i{}^i$ are equal, the corresponding upper-diagonal entry is non-zero. Importantly, \autoref{lem:p0-dominates} states that $y_{p-1}>y_p$, so that the entries $y_{p-1}>y_{p+1}$ cannot coincide, so regularity does not require any condition on~$\Ynew^\infty{}_{p-1}{}^{p+1}$. Pairs of consecutive equal diagonal entries of~$\Ynew^\infty$ are thus always of the form $y_{i-1}=y_i$ (with $2\leq i\leq p-1$ or $p+2\leq i\leq r$), namely they coincide with those pairs for~$Y^\infty$. The corresponding upper-diagonal entry of~$\Ynew^\infty$ is the same as that of~$Y^\infty$ by~\eqref{Ainftyim1i}, which is non-zero since $Y^\infty$~is regular.

To summarize, $(\del_\tau \Xnew)\Xnew{}^{-1}$ remains close to a `limit'' $\Ynew^\infty$ which is a regular upper-triangular matrix with partial ordered diagonal entries. This completes the proof of \autoref{lem:dominant-projection}, which was the last missing piece needed for the proof of \autoref{thm:rrflow}. 

%==================================================================================== 

\section{Completion of the proof of the asymptotic hierarchy theorem} 
\label{sec-proof-equival}

\subsection{Outline of the proof}
\label{sec-preuve-prop55}

\subsubsection{Strategy.}

We are now in a position to give a proof of \autoref{thm:reg-sing-equiv}. We rely on the \textsl{convergence statement} implied by~\autoref{thm:rrflow} with a choice of a fixed (and sufficiently small) $\eps$, and letting it to tend to zero only at the end of the argument. We postpone to the following section the derivation of \textsl{quantitative estimates} which will be stated and proven by applying~\autoref{thm:rrflow} with a time-dependent function $\eps=\eps(\tau)$. 

Recall that in~\autoref{sect-23-24} we easily showed the converse statement, namely that a \STabLe\ flow enjoying the hierarchy of a regular singularity defines a Lorentzian manifold with a regular singularity. We now prove the direct statement. We fix a Lorentzian manifold with a regular singularity in the sense of \autoref{def:reg-sing}, together with a reference frame~$\ehat$ that obeys the local genericity condition~\eqref{ehat-generic-condition}. Our aim is to show that the corresponding \STabLe\ flow enjoys a hierarchy in the sense of \autoref{definition-regular-sing-flow}. Throughout, we work at a fixed spatial point~$p$, henceforth omitted from the notation, and we sometimes abuse language, for instance by speaking of vectors rather than vector fields.

The most technical aspect of the proof is establishing that the Iwasawa construction yields a frame~$\ve$ that \textsl{does converge} to a limit.  We begin by setting up, on the singularity, a (unique, time-independent) frame~$\ve^\infty$ that is suitably triangular with respect to the given frame~$\ehat$ and in which the crush tensor $\kappa$ is represented by a triangular matrix. Next, the time-dependent frame~$\ve$ of interest is defined by a Gram-Schmidt orthogonalization of~$\ve^\infty$, which we perform in a stepwise manner by a projection orthogonal to successively larger subspaces $\Span\{\ve^\infty_1,\dots,\ve^\infty_k\}$. At each step of this construction, we prove the convergence toward the frame~$\ve^\infty$ as the singularity is approached. This latter property relies on the convergence result implied by~\autoref{thm:rrflow} about flows of positive-definite matrices, in order to show that each orthogonal projection only affects the vectors in such a way that decays near the singularity.
 
%---------------------------------------------

\subsubsection{Adapted time function.}

At each given (and fixed once and for all) point~$p\in\Mcal$, we rely on the time variable~$\tau = \tau(t,p)$ that is defined in terms of our tensorial objects (the \STabLe\ variables being not available yet) by 
\bel{equa-tversustau}
\tau \coloneqq \int^t (\omega \vol_g^{-1}) \vL\,dt, \qquad \quad
\del_\tau = (\vol_g \omega^{-1}) \vL^{-1}\del_t,
\ee
where $\omega\coloneqq\vol_{\ve^\infty}=\ve^{\infty\,*1}\wedge\dots\wedge\ve^{\infty\,*n}$ denotes the volume form of the reference frame $\ve^\infty$. Since the lapse has the same sign everywhere, $\tau$~is a monotonic function of~$t$. In terms of this time variable, the existence of a limit for the rescaled extrinsic curvature and the condition that the mean curvature tends to infinity (cf.~\autoref{def:reg-sing}) now read:  
\be
(\del_\tau g)^\sharp = - 2 (\omega^{-1} \vol_g) \vK^\sharp \to - 2 \omega^{-1} \kappa, 
\quad 
\qquad
\Tr_g(\vK) = H \to + \infty, \qquad
\tau\to\taumax,
\ee
where $\taumax$ is the value of~$\tau$ corresponding to $t=\tmax$.

We claim that $\taumax=+\infty$. As we pointed out in \autoref{rem:crushing}, regular singularities are crushing in the sense that the scalar $\vol_g\omega^{-1}$ tends to zero on the singularity (since, by assumption, the scalar $H\vol_g\omega^{-1}$ has a finite limit $\Tr(\kappa)\omega^{-1}$ on the singularity, while $H\to+\infty$). We also observe that the derivative of the volume factor is bounded, specifically
\[
\del_\tau \log(\vol_g\omega^{-1}) = \frac{1}{2} \Tr\bigl((\del_\tau g)^\sharp\bigr)
= - H \vol_g \omega^{-1} \to - \omega^{-1} \Tr(\kappa), \qquad \tau\to\taumax.
\]
Hence, if $\taumax$ were finite we would learn that $-\log(\vol_g\omega^{-1})$ is globally Lipschitz continuous therefore bounded at~$\taumax$, contradicting the crushing property $-\log(\vol_g\omega^{-1})\to+\infty$ at the singularity. 

%-------------------------------------------- 

\subsubsection{Our formulation.}

To summarize, by introducing the time function $\tau\in[\tau_0,+\taumax)$, we have formulated the problem as the study of a {flow of metrics} $g=g(\tau)$ such that $(\del_\tau g)^\sharp$ tends to a (regular by assumption) limit at $\taumax=+\infty$. The following frames will play a role in our analysis 
and we will prove the (time-dependent) frame $\ve_j$ converges to the (fixed) frame $\ve^\infty_j$: 
\be
\aligned
& \text{On the singularity:}
\, && \text{ reference frame } \ehat_j, & 
\, &&& \text{ limiting \STabLe\ frame } \ve^\infty_j, 
\\
& \text{On hypersurfaces:}
\, && \text{ reference frame } \ehat_j,  & 
\,  &&& \text{  \STabLe\ frame } \ve_j, 
\quad \qquad  & \text{ partial frames } \ve^{(m)}_j. 
\endaligned 
\ee

%-------------------------------------------------------------------------------------------------------------------------------------------

\subsection{Existence of the hierarchy for regular singularities} 
\label{sec-preuve-prop55-construct}

\subsubsection{Taking the primary ordered flag into account.}

Our first task is to construct the limiting frame, that is, a frame denoted by~$\ve^\infty$ defined on the singularity and constructed (essentially) by ``intersecting'' the flag associated with the density~$\kappa$ in~\eqref{complete-flag} and the flag of vector spaces $\Span\{\ehat_1,\dots,\ehat_i\}$ associated with the reference frame~$\ehat$. More precisely, the genericity condition~\eqref{ehat-generic-condition} defines direct sum decompositions of the tangent bundle into $\Span\{\ehat_1,\dots,\ehat_i\}$ and~$\Vcal_\kappa^{n-i}$ (for $0\leq i\leq n$) and, in order to define $\ve^\infty_{i+1}$, we decompose $\ehat_{i+1}$ according to this direct sum and keep only the $\Vcal_\kappa^{n-i}$ part. In other words, by shifting indices $\ve^\infty_j$ is uniquely defined by
\bel{eq510}
\ve^\infty_j - \ehat_j \in \Span\bigl\{\ehat_1,\dots,\ehat_{j-1}\bigr\}, \qquad
\ve^\infty_j\in \Vcal_\kappa^{n-j+1}, \qquad 1\leq j\leq n.
\ee
Since $\ve^\infty$ is obtained from~$\ehat$ by a triangular linear transformation with $1$~on the diagonal, it is a frame and their volume forms coincide. Moreover, we introduce a notation for the co-frame $\ve^{\infty\,*}$ dual to~$\ve^\infty$ and the volume form, namely 
\[
\ve^{\infty\,*j} \ve^\infty_i \coloneqq \delta_i^j, 
\qquad
\omega \coloneqq \vol_{\ve^\infty} = \ve^{\infty\,*1}\wedge\dots\wedge\ve^{\infty\,*n} = \vol_{\ehat}.
\]
Observe also that for any $m=1,\dots,n$ the vectors $\ve^\infty_{n-m+1},\dots,\ve^\infty_n$ are linearly independent vectors in the $m$-dimensional kernel $\Vcal_\kappa^m$ hence form a basis of that space.

At this stage, the frame~$\ve^\infty$ (constant in time) can be thought simply as an ``improved replacement'' for the reference frame~$\ehat$ in the following sense. 
\bei 

\item On the one hand, by the first condition in~\eqref{eq510}, the Iwasawa condition stating that $\ve_k-\ehat_k$ is a linear combination of $\ehat_j$, $1\leq j<k$, is equivalent to the same condition with~$\ve^\infty$, namely $\ve_k-\ve^\infty_k$ is a linear combination of $\ve^\infty_j$, $1\leq j<k$.

\item On the other hand, the major advantage of~$\ve^\infty$ as compared to~$\ehat$ is that $\kappa$ enjoys a \emph{triangular representation} in this basis. Indeed, the second condition in~\eqref{eq510} states that
\[
\ve^\infty_j\in \Vcal_\kappa^{n-j+1} = \ker\biggl( \prod_{j\leq i\leq n} \omega^{-1} (\kappa-\kappa_i) \biggr), \qquad
\text{hence}\quad
\omega^{-1} (\kappa-\kappa_j) \ve^\infty_j \in \Vcal_\kappa^{n-j},
\]
and this last space is spanned by $\ve^\infty_{j+1},\dots,\ve^\infty_n$. Indeed, $\kappa$ is triangular with diagonal entries~$\kappa_j$, as expected.
\eei

%-------------------------------------------- 

\subsubsection{Taking the secondary ordered flag into account.}

A second flag was introduced in~\eqref{secondary-kernels} and appeared in the second condition in~\eqref{ehat-generic-condition} when defining the notion of a generic frame. We now claim that, thanks to this genericity property, the $(j-1,j)$ components of~$\kappa$ in the frame~$\ve^\infty$ are \textsl{non-vanishing.} By construction, $\ve^\infty_{j-1}\in\Span\{\ehat_1,\dots,\ehat_{j-1}\}$, so the genericity condition implies in particular that $\ve^\infty_{j-1}$ does not belong to the kernel~$\Wcal_\kappa^{n-j+1}$ defined in~\eqref{secondary-kernels}, namely
\[
\omega^{-1} (\kappa-\kappa_{j-1})
\biggl(\prod_{j+1\leq k\leq n} \omega^{-1} (\kappa-\kappa_k) \biggr)
\ve^\infty_{j-1}
\neq 0.
\]
Equivalently, $\omega^{-1}(\kappa-\kappa_{j-1})\ve^\infty_{j-1}$ does not belong to the kernel of $\prod_{j+1\leq k\leq n} \omega^{-1} (\kappa-\kappa_k)$, which is the space $\Vcal_\kappa^{n-j}$ spanned by $\ve^\infty_{j+1},\dots,\ve^\infty_n$. On the other hand, we know that $\omega^{-1}(\kappa-\kappa_{j-1})\ve^\infty_{j-1}$ belongs to the span of $\ve^\infty_j,\dots,\ve^\infty_n$ (since  $\kappa$ is triangular with diagonal entries~$\kappa_j$), so altogether we arrive at the non-vanishing condition
\bel{kappa-reg}
\omega^{-1} \ve^{\infty\,*j}\bigl(\kappa(\ve^\infty_{j-1})\bigr) \neq 0, \qquad
2\leq j\leq n.
\ee

%-------------------------------------------- 

\subsubsection{Partial projections of the time-dependent frame.}

Our next aim is proving that the \STabLe\ frame $\ve$ converges to the limit frame $\ve^\infty$ we just constructed, and to achieve this result we find it convenient to introduce a collection of ``partial frames''. Recall that the \STabLe\  frame $\ve$ is obtained from the reference frame~$\ehat$ (or equivalently from~$\ve^\infty$) by the Gram-Schmidt orthogonalization procedure, namely $\ve_k$ ($1\leq k\leq n$) is the unique vector orthogonal to all~$\ve_i$, $1\leq i<k$ (or equivalently all~$\ve^\infty_i$, $1\leq i<k$) and such that $\ve_k-\ve^\infty_k\in\Span\{\ve^\infty_1,\dots,\ve^\infty_{k-1}\}$. We generalize here this idea and introduce families of vectors~$\ve^{(m)}_k$ obtained by ``partial projection'', as follows. For $1\leq m\leq k\leq n$ we define~$\ve^{(m)}_k$ as the (time-dependent) result of projecting~$\ve^\infty_k$ orthogonally to $\Span\{\ve^\infty_1,\dots,\ve^\infty_{m-1}\}$, namely
\bel{vemk-def}
\ve^{(m)}_k - \ve^\infty_k \in \Span\{\ve^\infty_1,\dots,\ve^\infty_{m-1}\}, \qquad
g(\ve^{(m)}_k, \ve^\infty_i) = 0, \qquad 1\leq i < m, \qquad \text{ when } 1\leq m\leq k\leq n, 
\ee
and, by extending this definition, we also set  
\be
\ve^{(m)}_k=0 \quad \text{ when $k<m$,}
\ee
 since in this case $\ve^\infty_k$~belongs to the space we are projecting out. 
 
 These collections of vectors are thus constructed by successive projections orthogonal to spaces that are nested into one another. Therefore, $\ve^{(m+1)}_i$~is the projection of~$\ve^{(m)}_i$ orthogonal to the direction~$\ve_m$ (namely the direction orthogonal to the smaller subspace $\Span\{\ve^\infty_1,\dots,\ve^\infty_{m-1}\}$ inside the larger one $\Span\{\ve^\infty_1,\dots,\ve^\infty_m\}$). Explicitly, we have 
\bel{vemp1ivemi}
\ve^{(m+1)}_i = \ve^{(m)}_i - \frac{g(\ve^{(m)}_i, \ve_m)}{g(\ve_m, \ve_m)} \ve_m, \qquad m+1 \leq i \leq n.
\ee 
The vectors~$\ve^{(m)}_k$, $1\leq k\leq n$ are obtained by projecting a basis hence they span the space of dimension $n-m+1$ orthogonal to $\Span\{\ve^\infty_1,\dots,\ve^\infty_{m-1}\}$. Since $\ve^{(m)}_k=0$ for $k<m$, the $n-m+1$ other vectors ($\ve^{(m)}_k$, $m\leq k\leq n$) must be linearly independent in order to span a space of that dimension. Therefore, the $(n-m+1)\times(n-m+1)$ matrix $X^{(m)}$ (we find it convenient to number its rows and columns starting at~$m$) defined by 
\be
X^{(m)}_{ij} = g(\ve^{(m)}_i, \ve^{(m)}_j), \qquad m\leq i,j\leq n,
\ee
whose entries are given by scalar products of these vectors, is symmetric and positive definite.

%-------------------------------------------- 

\subsubsection{Evolution of the metric components in the partial frames.}

Next, we introduce the matrices $Y^{(m)}=(\del_\tau X^{(m)})(X^{(m)})^{-1}$ (for $1\leq m\leq n$) and, exchanging the viewpoints, we regard $X^{(m)}$ as the matrix defined by the differential equations
\bel{dtauXm}
\del_\tau X^{(m)}_{ij} = \sum_{m\leq k\leq n} Y^{(m)}_i{}^k X^{(m)}_{kj}, \qquad m\leq i,j\leq n. 
\ee
We now derive a recursive formula for the matrices~$Y^{(m)}$ as stated in \eqref{equa-Yrecur}, below. For $m=1$ we have $X^{(1)}=X$ so that $Y^{(1)}=Y =(\del_\tau X)X^{-1}$, as defined previously in~\eqref{Ydef}. 
Next, for $1\leq m\leq n-1$, we express $X^{(m+1)}$ in terms of~$X^m$ using~\eqref{vemp1ivemi}:
\[
X^{(m+1)}_{ij} = g\Biggl( \ve^{(m)}_i - \frac{g(\ve^{(m)}_i, \ve_m)}{g(\ve_m, \ve_m)} \ve_m, \ \ve^{(m)}_j - \frac{g(\ve^{(m)}_j, \ve_m)}{g(\ve_m, \ve_m)} \ve_m \Biggr)
= X^{(m)}_{ij} - \frac{X^{(m)}_{im} X^{(m)}_{mj}}{X^{(m)}_{mm}}, 
\qquad m+1 \leq i,j \leq n.
\]
Before computing the derivative of $X^{(m+1)}$, we do a preliminary calculation and, using the relation~\eqref{dtauXm} for~$X^{(m)}$, for $m\leq i\leq n$ and $m+1\leq j\leq n$ we have 
\[
\aligned
\del_\tau X^{(m)}_{ij} - \bigl(\del_\tau X^{(m)}_{im}\bigr) X^{(m)}_{mj} \bigm/ X^{(m)}_{mm}
& = \sum_{m\leq k\leq n} Y^{(m)}_i{}^k X^{(m)}_{kj}
- \sum_{m\leq k\leq n} Y^{(m)}_i{}^k X^{(m)}_{km} X^{(m)}_{mj} \bigm/ X^{(m)}_{mm}
\\
&
= \sum_{m+1\leq k\leq n} Y^{(m)}_i{}^k X^{(m+1)}_{kj}.
\endaligned
\]
This allows us to compute the derivative of~$X^{(m+1)}$, and express it in the form~\eqref{dtauXm} in terms of a matrix~$Y^{(m+1)}$, namely we find, for all $m+1\leq i,j\leq n$,
\bel{Ymp1expr}
\aligned
\del_\tau X^{(m+1)}_{ij}
& = \biggl( \del_\tau X^{(m)}_{ij} - \bigl(\del_\tau X^{(m)}_{im}\bigr) X^{(m)}_{mj} \bigm/  X^{(m)}_{mm} \biggr)
- \biggl( \del_\tau X^{(m)}_{mj} - \bigl(\del_\tau X^{(m)}_{mm}\bigr) X^{(m)}_{mj} \bigm/  X^{(m)}_{mm} \biggr) X^{(m)}_{im} \bigm/  X^{(m)}_{mm}
\\
& = \sum_{m+1\leq k\leq n} \biggl( Y^{(m)}_i{}^k - Y^{(m)}_m{}^k X^{(m)}_{im} \bigm/  X^{(m)}_{mm} \biggr) X^{(m+1)}_{kj}, 
\endaligned
\ee
which should be compared with the expression \eqref{dtauXm} (with $m$ now replaced by $m+1)$. Namely, we have reached the following result. 

\begin{lemma}
The evolution of the metric components in the partial frames is given inductively by
\bel{equa-Yrecur}
\aligned
Y^{(m+1)}_i{}^k
\,\, & \!\! =  Y^{(m)}_i{}^k - Y^{(m)}_m{}^k \, {X^{(m)}_{im} \over  X^{(m)}_{mm}}.
\endaligned
\ee
\end{lemma} 

%-------------------------------------------- 

\subsubsection{Convergence of the \STabLe\  frame.}

Our aim is to prove that $\ve^{(k)}_k=\ve_k$ converges to~$\ve^\infty_k$ as $\tau\to+\infty$. We prove by induction on~$m$, $1\leq m\leq n$, that
\bel{vemkubfk}
\aligned
\ve^{(m)}_k & \to \ve^\infty_k, \qquad & \tau\to+\infty, & \qquad m\leq k\leq n,\\
Y^{(m)}_i{}^j & \to Y^\infty_i{}^j, \qquad & \tau\to+\infty, & \qquad m\leq i,j\leq n,
\endaligned
\ee
where $Y^\infty$ denotes the matrix whose entries are components (in the limit frame~$\ve^\infty$) of the limit $-2\omega^{-1}\kappa$ of~$(\del_\tau g)^\sharp$ (as  $\tau\to+\infty$). The genericity condition on~$\ehat$ and our construction of~$\ve^\infty$ ensure, as described in~\eqref{kappa-reg}, that $Y^\infty$~is a stable triangular matrix in the sense of \autoref{def:stable-triangular}. For $m=1$, the vectors $\ve^{(1)}_k=\ve^\infty_k$ are time-independent, and $Y^{(1)}=Y$ is known to converge to~$Y^\infty$.

Proceeding by induction, we assume that~\eqref{vemkubfk} holds for some~$m$. The limit of $Y^{(m)}$ is a truncation to rows/columns $m,\dots,n$ of the stable triangular matrix~$Y^\infty$,
 hence the limit of $Y^{(m)}$ is also a stable triangular matrix. We therefore have a flow of positive-definite matrices $X^{(m)}(\tau)$ whose logarithmic derivative $Y^{(m)}=(\del_\tau X^{(m)})(X^{(m)})^{-1}$ has a stable triangular limit. Therefore, \autoref{thm:rrflow} applies with $r=n-m+1$, and we find that the top-left component of~$X^{(m)}$ \textsl{dominates} all others, namely
\[
X^{(m)}_{ij} / X^{(m)}_{mm} \to \delta_m^i \delta_m^j, \qquad m \leq i,j\leq r.
\]
Combining the convergence of $\ve^{(m)}$ and~$Y^{(m)}$ with the expressions \eqref{vemp1ivemi} and~\eqref{Ymp1expr} of $\ve^{(m+1)}$ and~$Y^{(m+1)}$ yields (as $\tau\to+\infty$, for $m+1 \leq i \leq n$)
\[
\aligned
\ve^{(m+1)}_i & = \ve^{(m)}_i - \bigl(X^{(m)}_{im} \bigm/  X^{(m)}_{mm}\bigr) \, \ve_m
&& \longrightarrow \ve^\infty_i,
\\
Y^{(m+1)}_i{}^k & = Y^{(m)}_i{}^k - \bigl(X^{(m)}_{im} \bigm/  X^{(m)}_{mm}\bigr) \, Y^{(m)}_m{}^k
&& \longrightarrow Y^\infty_i{}^k,
\endaligned
\]
since the ratios $X^{(m)}_{im} /  X^{(m)}_{mm}$ tend to zero\footnote{We proved here that all upper-diagonal components of $Y^{(m+1)}$ have the same limits as those of~$Y^{(m)}$.  This should be compared with the discussion above~\eqref{Ainftyim1i} in the proof of \autoref{lem:dominant-projection}, where we only had enough information to establish that these limits coincide for all except one upper-diagonal component.}. This concludes the induction, so~\eqref{vemkubfk} holds for $1\leq m\leq n$, and (as claimed) $\ve_k=\ve^{(k)}_k\to\ve^\infty_k$ as $\tau\to+\infty$.

%-------------------------------------------------------------------------------------------------------------------------------------------

\subsection{Completing the proof of the asymptotic hierarchy} 
\label{sec-comple-proof}

The proof of \autoref{thm:reg-sing-equiv} can be now completed, as follows. Components of $(\omega^{-1}\vol_g)\vK^\sharp$ in the basis~$\ve_i$ are given in terms of the \STabLe\ variables $(\vS,\va,\vb)$ (as stated below). On the other hand, we have just established that the \STabLe\  frame converges $\ve\to\ve^\infty$ and we know that $\vK^\sharp \vol_g\to\kappa$ in the limit $t\to\tmax$, so these components tend to those of $\omega^{-1}\kappa$ in the limit frame~$\ve^\infty$, which are triangular. Thus, we have
\bel{getbackSlimit}
\aligned
\tfrac{1}{2} \vS_i{}^j = \omega^{-1} \ve^{*j}\bigl(\vol_g\,\vK^\sharp(\ve_i)\bigr)
& \longrightarrow \omega^{-1} \ve^{\infty\,*j}\bigl(\kappa(\ve^\infty_i)\bigr), \qquad
& 1\leq i<j\leq n,
\\
\vb^i = \omega^{-1} \ve^{*i}\bigl(\vol_g\,\vK^\sharp(\ve_i)\bigr)
& \longrightarrow \omega^{-1}\kappa_i,
& 1\leq i\leq n,
\\
\tfrac{1}{2} e^{2\va^j-2\va^i} \vS_j{}^i
= \omega^{-1} \ve^{*j}\bigl(\vol_g\,\vK^\sharp(\ve_i)\bigr)
& \longrightarrow 0,
& 1\leq j<i\leq n.
\endaligned
\ee
Thus, all shear scalars~$\vS_i{}^j$ and metric exponents~$\vb^i$ have finite limits. In addition, we know from~\eqref{kappa-reg} that $\kappa$ has non-zero $(j-1,j)$ entries thus
\[
\lim_{t\to\tmax} \vS_{j-1}{}^j = 2 \omega^{-1} \ve^{\infty\,*j}\bigl(\kappa(\ve^\infty_{j-1})\bigr) \neq 0, \qquad
2\leq j\leq n.
\]
Then, considering the $(i,i-1)$ components of~\eqref{getbackSlimit}, we find that $e^{2\va^{i-1}-2\va^i}$, multiplied by a non-zero coefficient, tends to zero, so the exponential itself tends to zero.
Taking products of these exponentials shows that all $e^{2\va^i-2\va^j}\to 0$ for $i<j$. This concludes the proof of \autoref{thm:reg-sing-equiv}.

%============================================================================ 

\paragraph*{Acknowledgments.}

This research is part of a project initiated 8 years ago when the first author (BLF) was a research fellow at the Princeton Center for Theoretical Science (PCTS), Princeton University, and the second author (PLF) was a visiting research fellow at the Courant Institute for Mathematical Sciences, New York University. Part of this research was done at the Simons Center for Geometry and Physics, Stony Brook University, and at the Institut Mittag-Leffler, Stockholm during the 2019 Fall Semester program on general relativity.
Due to being done some years ago, no assistance from AI was used in this manuscript.


\begin{thebibliography}{99}
  
\bibitem{Beguin} 
\auth{F. B\'eguin,} 
Aperiodic oscillatory asymptotic behavior for some Bianchi spacetimes, 
Class.\ Quantum Grav.\ 27 (2010), 185005, 24 pp. 

\bibitem{Belinski-Henneaux:2017} 
\auth{V.A.~Belinski and M. Henneaux,}
\emph{The cosmological singularity,}
Cambridge Monographs on Mathematical Physics, Cambridge University Press, 2017.

\bibitem{Belinsky-Khalatnikov:1973} 
\auth{V.A.~Belinsky and I.M.~Khalatnikov,}
Effect of scalar and vector fields on the nature of the cosmological singularity,
Sov.\ Phys.\ JETP  \ 36 (1973),  591--597. 

\bibitem{BKL:1970} 
\auth{V.A.~Belinsky, I.M.~Khalatnikov, and E.M.~Lifshitz,}
Oscillatory approach to the singular point in relativistic cosmology,
Adv.\ Phys.\ 19 (1970), 525--573. 

\bibitem{BergerMoncrief:1993}
\auth{B.K. Berger and V. Moncrief,}
Numerical investigation of cosmological singularities,  
Phys. Rev. D 48 (1993), 4676--4687. 
 
\bibitem{BrendleHuisken:2018}
\auth{S. Brendle and G. Huisken,} 
Mean curvature flow with surgery of mean convex surfaces in three-manifolds,
J. Eur. Math. Soc. 20 (2018), 2239--2257.   

\bibitem{Choquet-book} 
\auth{Y. Choquet-Bruhat,}
\emph{General relativity and the Einstein equations,}
Oxford Math. Monographs, Oxford Univ. Press, 2009. 

\bibitem{ColdingMinicozzi}
\auth{T.H. Colding and W.P. Minicozzi II,}
Generic mean curvature flow I: generic singularities, 
Annals of Math. 175 (2012), 755--833.  

\bibitem{Damour-s}
\auth{T. Damour,}
Cosmological singularities, Einstein billiards and Lorentzian Kac-Moody algebras,
J. Hyperbolic Differ.\ Equ.\ 2 (2005), 293--330.

\bibitem{Damour-de-Buyl}
\auth{T. Damour and S. de Buyl,}
Describing general cosmological singularities in Iwasawa variables, 
Phys.\ Rev.\ D 77 (2008), 043520. 

\bibitem{DamourHenneauxNicolai}
\auth{T. Damour, M. Henneaux, and H. Nicolai,} 
Cosmological billiards, 
Class.\ Quantum Grav.\ 20 (2003), R145--R200. 

\bibitem{Eliashberg}
\auth{Y. Eliashberg,}
Classification of overtwisted contact structures on 3-manifolds,
Invent.\ Math.\@ 98 (1989), 623--637.

\bibitem{Garfinkle:2004a}
\auth{D. Garfinkle,}
Numerical simulations of generic singularities, 
Phys.\ Rev.\ Lett.\ 93 (2004), 161101. 

\bibitem{Geiges}
\auth{H. Geiges,}
\textsl{Contact Geometry,}
Handbook of Differential Geometry, Vol. 2 
(F.J.E. Dillen and L.C.A. Verstraelen, eds.), North-Holland, Amsterdam (2006), pp. 315--382. 

\bibitem{HawkingEllis} 
\auth{S.W Hawking. and G.F.R. Ellis,}
\emph{The large scale structure of spacetime},
Cambridge Univ. Press, London, 1973.

\bibitem{HawkingPenrose} 
\auth{S.W Hawking. and R. Penrose,}  
The singularities of gravitational collapse and cosmology, 
Proc.\ Roy.\ Soc.\ A314 (1970), 529--548.   

\bibitem{Kasner:1925}
\auth{E. Kasner,} 
Solutions of the Einstein equations involving functions of only one variable, 
Trans. Amer. Math. Soc. 27 (1925), 155--162.

\bibitem{LeFlochLeFloch-billiard-BKL}
\auth{B. Le Floch and P.G. LeFloch,}
Squeezing properties of Lorentzian polygonal billiards, Preprint 2026.

\bibitem{LeFlochLeFloch-fraction-BKL}
\auth{B. Le Floch and P.G. LeFloch,}
Proof of the Belinski--Khalatnikov--Lifshitz conjecture, Preprint 2026.

\bibitem{LeFlochLeFloch-overview-BKL}
\auth{B. Le Floch and P.G. LeFloch,}
The resolution of the Belinski--Khalatnikov--Lifshitz conjecture, in preparation.

\bibitem{LeFlochLeFloch-stable-BKL}
\auth{B. Le Floch and P.G. LeFloch,}
The \STabLe\ hierarchy of the gravitational field, in preparation.

\bibitem{Lott:2018}
\auth{J. Lott,}
Collapsing in the Einstein flow,
Ann. Henri Poincar\'e 19 (2018), 2245--2296. 

\bibitem{Lott:2020-b}
\auth{J. Lott,}
Kasner-like regions near crushing singularities, 
Class. Quant. Grav. 38 (2021), 055005.  

\bibitem{Martinet}
\auth{J. Martinet,}
Formes de contact sur les variétés de dimension $3$,
Lect.\ Notes in Math 209 (1971), 142--163.

\bibitem{Misner:1969}  
\auth{C.W. Misner,}
{Mixmaster} universe,
Phys.\ Rev.\ Lett.\ 22 (1969), 1071--1074.

\bibitem{Misner:1994}  
\auth{C.W. Misner,}
The Mixmaster cosmological metrics, 
in: ``Deterministic chaos in general relativity'', D. Hobill et al. (Eds), 
Plenum, 1994, pp. 317--328.

\bibitem{Penrose-1965} 
\auth{R. Penrose,}
Gravitational collapse and spacetime singularities, 
Phys.\ Rev.\ Lett.\ 14 (1965), 57--59. 

\bibitem{Penrose-1969} 
\auth{R. Penrose,}
Gravitational collapse: The role of general relativity, 
Riv. Nuovo Cimento 1 (1969), 252–-276. 

\bibitem{Rendall:1995} 
\auth{A.D.~Rendall,}
Crushing singularities in spacetimes with spherical, plane, and hyperbolic symmetry, 
Class.\ Quantum Grav.\ 12 (1995), 1517--1533. 

\bibitem{Rendall:1997} 
\auth{A.D.~Rendall,}
Global dynamics of the Mixmaster model, 
Class. Quantum Grav. 14 (1997), 2341–-2356.

\bibitem{Rendall-book} 
\auth{A.D.~Rendall,}
\textsl{ Partial differential equations in general relativity,}
Oxford Graduate texts in Math., Oxford Univ. Press, 2008. 
 
\bibitem{RendallWeaver}
\auth{A.D.~Rendall and M.~Weaver,}
Manufacture of Gowdy spacetimes with spikes,
Class.\ Quantum Grav.\ 18 (2001), 2959--2975.

\bibitem{Ringstrom:2000}
\auth{H. Ringstr\"om,}
Curvature blow up in Bianchi VIII and IX vacuum spacetimes, 
Class. Quantum Grav. 17 (2000), 713--731.  
 
\bibitem{Ringstrom:2001}
\auth{H. Ringstr\"om,}
The Bianchi IX attractor, 
Ann.\ H.\ Poincar\'e 2 (2001), 405--500. 

\bibitem{WainwrightEllis}
\auth{J. Wainwright and G.F.R. Ellis,}
\emph{Dynamical systems in cosmology,} 
Cambridge Univ. Press, Cambridge, 1997.

\bibitem{Wald}
\auth{R.M. Wald,}
\textsl{General Relativity,}
University of Chicago Press, Chicago, 1984.

\end{thebibliography}
\end{document}